\documentclass[11pt,a4paper]{article}
\newif\ifgeometric
\geometricfalse

\usepackage[T1]{fontenc}
\ifdefined\pdftexversion\usepackage[utf8]{inputenc}\fi
\usepackage{lmodern}
\usepackage[margin=30mm,top=29mm,bottom=29mm,headheight=15pt,headsep=8mm,footskip=13mm]{geometry}
\usepackage{amsmath,amsthm,amssymb,mathtools}
\usepackage{microtype,booktabs,tabularx,enumitem,xcolor,fancyhdr}
\usepackage{titlesec}
\usepackage[unicode,colorlinks=true]{hyperref}
\definecolor{accent}{HTML}{29538B}
\definecolor{ink}{HTML}{182A40}
\definecolor{slate}{HTML}{475B6C}
\hypersetup{bookmarksnumbered=true,allcolors=accent,pdfauthor={Yuxiang Zhao, Tianqi Zhao, Ting Gan},pdfsubject={Termination of linear constraint loops over the integers, rationals and reals},pdfkeywords={Single-path linear-constraint loops, integer termination, undecidability, arithmetical hierarchy, multiphase ranking, constant runtime}}
\makeatletter
\renewcommand{\maketitle}{%
  \thispagestyle{plain}%
  \begingroup\centering
  {\fontsize{19}{22}\selectfont\bfseries\color{ink}\@title\par}
  \vspace{7pt}
  {\large\@author\par}
  \vspace{2pt}
  {\small\textsuperscript{1}\,School of Computer Science, Wuhan University, Wuhan, China\par}
  {\small\textsuperscript{2}\,Zhongguancun Laboratory, Beijing, China\par}
  \vspace{2pt}
  {\small\href{mailto:yuxiangzhao@whu.edu.cn}{\texttt{yuxiangzhao@whu.edu.cn}}%
   \quad\href{mailto:zhaotq@zgclab.edu.cn}{\texttt{zhaotq@zgclab.edu.cn}}%
   \quad\href{mailto:ganting@whu.edu.cn}{\texttt{ganting@whu.edu.cn}}\par}%
  \endgroup}
\makeatother
\titleformat{\section}{\large\bfseries\color{ink}}{\color{accent}\thesection}{.65em}{}
\titleformat{\subsection}{\normalsize\bfseries\color{ink}}{\thesubsection}{.6em}{}
\titlespacing*{\section}{0pt}{2.7ex plus .5ex minus .3ex}{1.1ex}
\titlespacing*{\subsection}{0pt}{2.2ex plus .4ex minus .2ex}{.8ex}
\setlist{itemsep=.25em,topsep=.4em,parsep=0pt,leftmargin=*}
\renewcommand{\arraystretch}{1.15}
\allowdisplaybreaks[1]
\newtheorem{theorem}{Theorem}
\newtheorem{lemma}[theorem]{Lemma}
\newtheorem{proposition}[theorem]{Proposition}
\newtheorem{corollary}[theorem]{Corollary}
\theoremstyle{definition}
\newtheorem{definition}[theorem]{Definition}
\newtheorem{example}[theorem]{Example}

\newcommand{\R}{\mathbb{R}}
\newcommand{\Q}{\mathbb{Q}}
\newcommand{\N}{\mathbb{N}}
\newcommand{\Z}{\mathbb{Z}}
\newcommand{\C}{\mathbb{C}}
\newcommand{\ones}{\mathbf{1}}
\newcommand{\DP}{\mathsf{DP}}
\newcommand{\PSPACE}{\mathsf{PSPACE}}
\newcommand{\NP}{\mathsf{NP}}
\newcommand{\coNP}{\mathsf{coNP}}
\newcommand{\EXPTIME}{\mathsf{EXPTIME}}
\newcommand{\NEXP}{\mathsf{NEXPTIME}}
\newcommand{\coNEXP}{\mathsf{coNEXPTIME}}
\newcommand{\PT}{\mathsf{P}}
\newcommand{\poly}{\operatorname{poly}}
\newcommand{\rank}{\operatorname{rank}}
\newcommand{\im}{\operatorname{im}}
\newcommand{\Span}{\operatorname{span}}
\newcommand{\conv}{\operatorname{conv}}
\newcommand{\rec}{\operatorname{rec}}
\newcommand{\Tr}{\operatorname{Tr}}
\newcommand{\diag}{\operatorname{diag}}
\newcommand{\arxiv}[1]{\href{https://arxiv.org/abs/#1}{arXiv\kern.15em #1}}
\newcommand{\doi}[1]{\href{https://doi.org/#1}{DOI\,\detokenize{#1}}}
\newcommand{\keywords}[1]{\par\smallskip\noindent\textbf{Keywords.} #1}

\newcommand{\MPR}{M$\Phi$RF}

\newcommand{\norm}[1]{\lVert #1\rVert}
\hypersetup{pdftitle={On the Termination of Linear Constraint Loops}}
\DeclareRobustCommand{\shortname}{On the Termination of Linear Constraint Loops}
\title{On the Termination of\\[1pt]Linear Constraint Loops}
\author{Yuxiang Zhao\textsuperscript{1}\qquad
        Tianqi Zhao\textsuperscript{2}\qquad
        Ting Gan\textsuperscript{1}}
\date{}
\begin{document}
\maketitle

\begin{abstract}
We prove that termination of single-path linear-constraint loops
is $\Pi^0_2$-complete over $\Z$ and $\coNP$-complete over both
$\Q$ and $\R$. This settles Open Problem~2 of Ben-Amram, Genaim,
Ouaknine and Worrell. Every state is an allowed start, and a
single conjunction of weak linear inequalities with rational
coefficients specifies all transitions.

Suppose $x'-Mx$ is bounded on the real transition polyhedron for
some integral $M$. Integer termination is $\PSPACE$-complete with
at most one integer successor per state and $\Pi^0_2$-complete
with at most two. Both lower bounds use the same fixed $M$.
One free bit suffices for the second, even without integer cycles.
Over $\Q$ and $\R$ we give short certificates for nontermination
and prove that a finite cover by terminating rational polyhedra
implies termination. Existence of a finite-depth multiphase linear
ranking is $\coNP$-complete in all three domains. Uniform boundedness
of run lengths is $\PSPACE$-complete over $\Z$ and $\coNP$-complete
over $\Q$ and $\R$.
\end{abstract}

\section{Introduction}\label{sec:intro}

We settle the termination problem for single-path linear-constraint
(SLC) loops over the integers, the rationals and the reals. In all
three domains, rational matrices $A,B$ and a rational vector $c$
define the same transition polyhedron
\[
          P=\{(x,x')\in\R^{2n}:Ax+Bx'\ge c\}.
\]
For $K\in\{\Z,\Q,\R\}$ the edges are $P_K=P\cap K^{2n}$.
Every state in $K^n$ is an allowed start. A step may choose
\emph{any} successor satisfying the conjunction, so the loop can
be nondeterministic. Termination means that no infinite sequence
$x_0,x_1,\ldots$ satisfies $(x_t,x_{t+1})\in P_K$ for all $t$.

Ben-Amram, Genaim, Ouaknine and Worrell ask whether termination
is decidable in each domain~\cite[Section~3.2, Open Problem~2]{termSurvey}.
The following theorem gives the exact complexity of all three problems.

\begin{theorem}[Termination of SLC loops]\label{thm:termination}
For a single closed rational transition polyhedron with arbitrary
initial states the following hold.
\begin{enumerate}[label=\textup{(\roman*)}]
\item Over $\Z$, termination is $\Pi^0_2$-complete and nontermination
is $\Sigma^0_2$-complete under computable many-one reductions.
Both lower bounds hold with fixed dimension and a fixed number of
rows, only one matrix entry varying, and at most two integer
successors per state.
\item Over $\Q$ and over $\R$, termination is $\coNP$-complete
and nontermination is $\NP$-complete under polynomial-time many-one
reductions.
\end{enumerate}
\end{theorem}

\paragraph{What the integer result rules out.}
Even in the one-parameter family, neither termination nor
nontermination admits a sound and complete system of effectively
checkable finite certificates. Enumerating certificates would make
the corresponding set computably enumerable, contradicting
Theorem~\ref{thm:termination} and the strictness of the
arithmetical hierarchy~\cite{soare}.

\subsection{One loop, two orders of quantification}

Consider the single equation $3x'=x+1$. The constant execution
at $1/2$ works over both fields. Over $\Z$,
every run terminates, since any infinite run would converge to
$1/2$. Yet for every $N$ the integer states
\[
                  x_j=\frac{1-3^{N-j}}2,\qquad 0\le j\le N,
\]
give a path of length $N$. The initial value changes with $N$.
This example already has at most one successor per state.

Write $F_P(z,N)$ if an integer path of length $N$ starts at $z$.
Each such test is decidable by integer linear feasibility. For
the same loop the order of quantification gives
\begin{align*}
  \text{unbounded lengths of finite paths}
     &\quad\Longleftrightarrow\quad \forall N\,\exists z\ F_P(z,N),\\
  \text{existence of an infinite execution}
     &\quad\Longleftrightarrow\quad \exists z\,\forall N\ F_P(z,N).
\end{align*}
The reverse implication in the second line requires a compactness
theorem, since an integer state can have infinitely many successors.
Wang and Tan established it in a stronger quantitative form
\cite[Theorem~44]{wangtan}. Section~\ref{sec:fixed-compact} gives
a short proof of the qualitative statement used here. The first question is decidable by Section~\ref{sec:inttime}.

A set belongs to $\Sigma^0_2$ if membership can be expressed as
$\exists u\,\forall v\,R(p,u,v)$ for a computable predicate $R$
on natural numbers. The complements form $\Pi^0_2$.
The second line gives the $\Sigma^0_2$ upper bound on integer
nontermination, since an integer vector can be encoded by a natural
number. Our matching lower bound means that every predicate of
this form can be represented by the existence of one infinite run.

\subsection{The scope of the open problem}

\paragraph{One relation and arbitrary starts.}
Braverman~\cite[Section~6]{braverman} already raised the question
in 2006 for a restricted nondeterministic inequality update.
For a loop with an explicit integer affine assignment and linear
guards, Hosseini, Ouaknine and Worrell~\cite{hosseini} proved
termination from all integer starts decidable. A unique integer
successor may be specified implicitly by inequalities.
Theorem~\ref{thm:br-main} gives a $\PSPACE$ algorithm for such
updates with bounded deviations from an integral linear map.

The restriction to a single conjunction is also essential to the
question. With several paths one can give different instructions
different guards. A simulation can then branch directly on whether
a counter is zero~\cite[Theorem~3.7]{termSurvey}. Another extension
allows one irrational coefficient~\cite[Theorem~3.6]{termSurvey}.
Here all coefficients can be taken integral by clearing denominators.
No initial condition is available to select the first instruction
or initialize the counters.

\paragraph{The three domains.}
Karimov, Ouaknine and Worrell~\cite{kow} proved decidability over
the reals. We obtained the upper bounds in Theorem~\ref{thm:termination}
independently of Wang and Tan~\cite[Theorems~1 and~3]{wangtan}.
They proved $\mathsf{EXPSPACE}$-hardness for integer nontermination
even with arbitrarily long finite integer paths and constant executions
on every grid $q^{-1}\Z^n$ for $q\ge2$. The integer part of
Theorem~\ref{thm:termination} answers the decidability question left
open in \cite[Section~11]{wangtan}. The same grid and finite-path
conditions hold throughout our hard family. Our proofs over the fields
also establish a sign stabilization property used for finite covers.

\subsection{How one conjunction tests an unbounded counter}

\paragraph{A zero test takes time.}
Suppose a nonnegative counter $c$ has a nonnegative complement $r$ and
$c+r=n$ at an instruction boundary. A claim that $c=0$ can be
checked by subtracting one from $r$ exactly $n$ times. The difficulty
is that $n$ grows during the computation. A finite graph can offer an
exit at every step, so it must exclude every early exit that could
lead to an infinite run. Starting with position $n^2$ and velocity
$-n$, a clock reaches zero after $n$ unit accelerations. Missing even
one of them forces the position below zero by that time. A separate
quota excludes late exits. Section~\ref{sec:clocks} shows how four
clocks prepare each other using only linear updates.

\paragraph{Recovering a valid start.}
A run could start inside a test or with invalid clock values.
We arrange that every infinite run must visit two control vertices
with all simulation coordinates zero. Even a machine that never
halts can visit both \emph{labels} and restart the simulation, as
Example~\ref{ex:false-return} shows. The numerical condition on
the two visits allows us to extract a genuine computation.
Theorem~\ref{thm:direct-integer} already proves undecidability by
this argument alone. Appendix~\ref{sec:three} gives a second
construction with three clocks and small coefficients.

\paragraph{Why halting alone does not give the classification.}
In the direct reduction every loop admitting an infinite
integer run has an integer cycle. For the stronger lower bound we have to represent
$\exists e\,\forall j$ by a single execution. The construction in
Section~\ref{sec:trials} repeatedly simulates finite prefixes.
One fixed bound on the inputs chosen along the run limits them to
a finite set. The lengths of successful simulations must be unbounded.
Consequently at least one input never halts. Conversely, one such
input suffices to sustain the entire run. The resulting family has
no integer cycles.

\paragraph{What remains decidable.}
Section~\ref{sec:fields} proves Theorem~\ref{thm:termination}
over both fields. Theorem~\ref{thm:results} in Section~\ref{sec:classification}
compares termination, multiphase ranking and uniform boundedness.
After sharp bounds, binary thresholds and initial sets, we study
the effect of one bit of choice in Section~\ref{sec:branching}.
Appendix~\ref{sec:periodic-guards} gives the periodic guard test.

\begin{center}
\small
\renewcommand{\arraystretch}{1.10}
\begin{tabularx}{\linewidth}{@{}l>{\raggedright\arraybackslash}Xl@{}}
\toprule
Question in~\cite{termSurvey} & Answer & Result\\
\midrule
Open Problem 2 & Termination is $\Pi^0_2$-complete over $\Z$ and
$\coNP$-complete over $\Q$ and $\R$. & Theorem~\ref{thm:termination}\\\addlinespace[3pt]
Open Problem 9 & A finite cover by terminating rational SLC loops
implies rational termination. & Corollary~\ref{cor:wellcover}\\\addlinespace[3pt]
Conjecture 5.11 & A cover by $k$ affine rankings gives a multiphase
ranking of depth at most $3^k$ over either field. & Theorem~\ref{thm:cover}\\\addlinespace[3pt]
Open Problem 3 & For a rational polyhedral initial set, existence of a
rational affine ranking on reachable edges is $\Sigma^0_2$-complete. & Theorem~\ref{thm:reach}\\\addlinespace[3pt]
Open Problem 4 & An affine ranking on reachable edges can have
no supporting polyhedral invariant. & Proposition~\ref{prop:rotation}\\
\bottomrule
\end{tabularx}
\end{center}
The last row concerns sufficiency only. Our
\href{https://github.com/NonlinearCraig/OnTheTerminationOfLinearConstraintLoops/tree/main/survey-responses}{companion notes on GitHub}
respond to Open Problems~2--16 of~\cite{termSurvey}, including the
decision question in Open Problem~4.

\clearpage
\section{Undecidability over the integers}\label{sec:integer-termination}
We start with a direct reduction from halting. Given a two-counter
machine, we construct a single polyhedron such that the following
are equivalent.
\begin{enumerate}[label=\textup{(\alph*)}]
\item The machine halts from its designated initial configuration.
\item The polyhedron admits a positive-length integer cycle.
\item The polyhedron admits an infinite integer run from some state.
\end{enumerate}
An integer cycle is a finite witness. The construction in
Section~\ref{sec:integer-complexity} will have to go beyond such
witnesses to reach $\Sigma^0_2$-hardness. Here and throughout,
$\N$ contains zero.

\subsection{From two exact visits to one conjunction}\label{sec:return}
We use edge indicators and a freely initialized budget, as in
Wang and Tan~\cite[Section~8.2]{wangtan}. Two budgets will force
visits to two specified configurations. The main issue is how to
verify a zero test of an unbounded counter between visits.

Use a finite directed graph with numerical state $Y$, common linear
guards, and updates $Y'=LY+d_e$ on its edges. Give each edge one
state coordinate $s_e$. Impose the guards at both endpoints and write
\begin{equation}\label{eq:edgecode}
\begin{gathered}
 s,s'\ge0,\qquad \sum_e s_e=\sum_e s'_e=1,\qquad
 Y'=LY+\sum_e s_ed_e,\\
 \sum_{\operatorname{dst}(e)=u}s_e
       =\sum_{\operatorname{src}(e)=u}s'_e\qquad(\text{each vertex }u).
\end{gathered}
\end{equation}
These are simultaneous linear constraints. Each equality stands for
two weak inequalities. An integer state specifies the edge about to be
taken, and the equations link consecutive edges. Conversely, on any
infinite graph path set $s$ to the indicator of the current edge.
For a finite path one must choose an outgoing edge at the endpoint
as well. Given a source, $Y'$ is unique and the possible $s'$ are
among the outgoing edges at its destination. We use outdegree at most
two, including at every internal vertex.

Let $X$ denote the coordinates that must vanish at two vertices
$P_1=P$ and $P_2=Q$. Here $P$ denotes a vertex locally. Let $W(X)$
be integral and nonnegative on the guarded integer states, with
$W=0$ exactly at $X=0$. Each vertex $P,Q$ has a waiting loop and
there is an edge $Q\to P$. All three preserve $X=0$. Add two
nonnegative integer coordinates with updates
\begin{equation}\label{eq:budgets}
 U'_j=U_j-1+3\mathbf 1_{\operatorname{src}(e)=P_j}-3W(X),
                      \qquad j=1,2 .
\end{equation}
Here $W$ is linear, so the matrix remains common. Call a visit to
$P_j$ \emph{exact} when $X=0$, without any condition on $U$.

\begin{lemma}\label{lem:visits}
On every infinite path there are infinitely many exact visits to
each of the two vertices.
At $X=0$ a wait at $P$ adds $(2,-1)$ to $U$ and a wait at $Q$
adds $(-1,2)$.
\end{lemma}
\begin{proof}
Away from an exact visit to $P_j$, the $j$th budget drops by at
least one. A finite initial value cannot pay for an infinite tail
of such steps. Substitution gives the waiting increments.
\end{proof}

\subsection{Forcing a prescribed number of steps}\label{sec:clocks}
A clock consists of an integer position $x$ and signed velocity $v$.
Each edge assigns each clock an acceleration $a\in\{-2,0,1\}$ and uses
\begin{equation}\label{eq:integer-clock}
 x'=x+2v+a,\qquad v'=v+a,\qquad x\ge |v|.
\end{equation}
The guard means two linear inequalities. From rest at the origin,
$m$ steps with $a=1$ followed by $j$ steps with $a=-2$ give
\[
 H(m,j)=(m^2+2mj-2j^2,m-2j),\qquad 0\le j\le m .
\]
Throughout this preparation $x\ge v^2\ge |v|$, since
$x-v^2=6j(m-j)$ in the second part. From $H(m,m)$, after $k$
steps with $a=1$ one has $((m-k)^2,k-m)$ for $0\le k\le m$.

A \emph{slot} has one compulsory ordinary step, any number of
additional ordinary steps, and a compulsory tail of three steps.
The choice to repeat or enter the tail uses two outgoing edges.
Unspecified additive changes and accelerations are zero.
One nonnegative quota starts at $n\ge4$ and drops by one at every
step of this slot. Clock $A$ starts at $H(n,n)$ and has acceleration
one throughout the slot. Its very next step after the slot must
have acceleration zero.

\begin{lemma}[Length on an infinite continuation]\label{lem:forced}
Every such slot on an infinite path has exactly $n$ steps.
\end{lemma}
\begin{proof}
The quota excludes longer slots, including an infinite repetition.
For the next $n$ edges of the actual path, starting at slot entry,
\begin{equation}\label{eq:deficit}
 x(n)=-\sum_{j=0}^{n-1}(2(n-j)-1)(1-a_j).
\end{equation}
Indeed, iterate~\eqref{eq:integer-clock} from $(n^2,-n)$ and use that the
weights sum to $n^2$. If the slot ends early, the next step contributes
a strictly negative term and all others are nonpositive. This violates
the guard, even if control has already passed several more vertices.
\end{proof}

In the first construction every slot grows the capacity by one.
The roles rotate from $(A,B,C,D)$ to $(B,C,D,A)$ without moving any
coordinate. The entry values and accelerations are
\begin{equation}\label{eq:four}
\begin{array}{c@{\quad}c@{\qquad}c@{\qquad}rrr}
\toprule
\text{role}&\text{entry}&\text{ordinary}&
       \multicolumn{3}{c}{\text{last three}}\\
\midrule
 A&H(n,n)&1&1&1&1\\
 B&H(n+1,1)&-2&-2&-2&-2\\
 C&H(3,0)&1&1&1&-2\\
 D&(0,0)&0&1&1&1\\
\bottomrule
\end{array}
\end{equation}
The two quotas $y_0,y_1$ alternate roles. At entry their values in active
order are $(n,0)$. The other quota gains one per step and one extra
on the last step. Hence its value becomes $n+1$. On the forced
length, the four clocks end at
\[
 (0,0),\quad H(n+1,n+1),\quad H(n+2,1),\quad H(3,0).
\]
These are the required entries after rotation. The old $A$ has
acceleration zero on the first ordinary step in role $D$.
We copy \emph{all} control vertices that use these roles, including
instruction labels, by slot number modulo four. This records quota
parity as well. Control never stores or tests $n$.

\paragraph{Starting and finishing.}
The only departure from $P$ other than waiting begins eight fixed
steps. Clock $A$ takes four $+1$ and four $-2$ steps. Clock $B$
takes two zero, five $+1$ and one $-2$ step. Clock $C$ takes $+1$
only on the last three steps and $D$ stays at rest. The active quota
and all counter complements introduced below gain one on each of
the last four steps. From zero this gives~\eqref{eq:four} with $n=4$.

To finish, use three slots. Keep the accelerations of the current
roles $A,B,C$ in the first, $A,B$ in the second and $A$ in the
third. Set all omitted accelerations to zero. This completes the
three clocks already in preparation or use without starting another.
Transfer the quota as usual except that the last slot only drains it.
The final edge enters $Q$. Both waits and $Q\to P$ use zero
accelerations and zero additive offsets on the remaining base
coordinates. In particular the first step after the last slot still
has the required zero acceleration. No control change consumes
an extra step.

\subsection{Verifying a computation between two visits}\label{sec:direct-integer}
Use a deterministic two-counter machine. Its instructions increment
a counter, or branch on zero and decrement on the nonzero branch.
Each outcome has a specified successor. This includes the convention
of Dudenhefner~\cite[Definition~2 and Theorem~6]{dudenhefner}, with
a jump on successful decrement. Halting is undecidable. Write initial
values by a finite sequence of increments from zero, and replace
halting by clearing both counters, one at a time, before entering a
unique final label. These changes preserve halting. The expansion of
binary initial values here needs only be computable.

A nonnegative counter $c$ has a nonnegative complement $r$.
At instruction entry $c+r=n$ for every pair. One instruction uses
two growing slots, of lengths $n,n+1$. At the end of each slot
add one to every complement, with the exception specified below.
\begin{itemize}
\item For an increment or decrement change $c$ on the very first
step and change $r$ oppositely. A false decrement is blocked at once.
After $j$ instructions, $c\le j$ while $n=4+2j$, so every genuine
increment has room.
\item To claim $c=0$, subtract one from $r$ at each step of the
first slot, omitting its end bonus. Thus $n-c$ must pay $n$ units.
In the second slot add one to $r$ on each step and also pay its
usual bonus, for a total of $n+2$ units restored. In particular
the last step adds two. The counter $c$ stays fixed.
\end{itemize}
A branch is chosen on the first step of the first slot. Give its
interior private vertices. Its last step goes directly to the next
instruction label. Only the final label can start the three finishing
slots. During their first slot drain every complement by one per step.
There are no complement bonuses during finishing. Let $X$ comprise
the four clocks, two quotas and all counter pairs. Use
\[
 W(X)=\sum_{\text{clocks}}x+\sum_{\text{quotas}}y+
                                 \sum_{\text{pairs}}(c+r).
\]
The clock guard makes $W=0$ equivalent to $X=0$.

\begin{lemma}[Exact endpoints]\label{lem:exact-endpoints}
In the graph on $X$, there is a finite path from $(P,0)$ to
$(Q,0)$ if and only if the machine halts.
\end{lemma}
\begin{proof}
A halting computation gives the path by the slot calculations.
Conversely, append the waiting loop at $(Q,0)$ forever in the graph
on $X$. Starting at the first departure from $(P,0)$,
Lemma~\ref{lem:forced} applies successively to every slot up to the
first arrival at the vertex $Q$. Each completed branch is truthful
by the complement calculation. Hence this first arrival follows
the final label. Equivalently, after a first premature exit,
a zero endpoint at time $t<n$ from slot entry is impossible since
$v(t)\le -n+t<0$, and any endpoint at $t\ge n$ is precluded by
\eqref{eq:deficit}. The argument uses the full numerical endpoint.
\end{proof}

\begin{example}[A spurious finite return]\label{ex:false-return}
Start with an increment of $c_0$ and then test it, halting on zero
and otherwise decrementing it and going back to the increment.
This machine never halts. After 21 complete iterations and one more
increment the capacity is 90 and $c_0=1$. Choose the false zero
branch, take the zero exit for each of the two clearing loops, and
finish. Give all nine of these slots just four steps. The following
calculation illustrates what the clock guard still permits.
With physical clock indices $0,1,2,3$ initially in roles $A,B,C,D$,
direct iteration of~\eqref{eq:integer-clock} gives
\[
\begin{array}{r@{\quad}l@{\quad}r@{\quad}r}
\toprule
\text{time}&\text{control}&(x_0,x_1,x_2,x_3)&(v_0,v_1,v_2,v_3)\\
\midrule
4007&\text{before false test}&(9,0,8100,8461)&(3,0,-90,89)\\
4043&Q&(60,60,1952,14595)&(0,0,-86,85)\\
4044&P&(60,60,1780,14765)&(0,0,-86,85)\\
\bottomrule
\end{array}
\]
The two quotas at $Q$ are $(90,4)$, the counters $(1,0)$ and
their complements $(89,91)$. The finite path can be paid for by
sufficiently large initial budgets.
In particular even a visit to $Q$ followed by a return to $P$ need
not certify halting. We can also see the obstruction directly.
At time $4044$ the third physical clock has $(x,v)=(1780,-86)$.
Even if every subsequent acceleration is maximal, after eleven
more steps we have
\[
 x\le1780-2\cdot86\cdot11+11^2=9,\qquad v\le-86+11=-75 .
\]
This contradicts $x\ge |v|$ independently of the budgets.
\end{example}

\begin{theorem}[Direct undecidability]\label{thm:direct-integer}
Integer termination is undecidable with at most two integer
successors per state. In this reduction the machine halts exactly
when the polyhedron has a positive-length integer cycle.
\end{theorem}
\begin{proof}
Apply~\eqref{eq:budgets} and~\eqref{eq:edgecode}. An infinite path
has, by Lemma~\ref{lem:visits}, a segment between the two exact
endpoints in the required order. Lemma~\ref{lem:exact-endpoints}
gives halting, irrespective of where the path started.

Conversely take the halting path without waits. Let $C$ be the sum
of $1+3W$ over its source states, including the departure from $P$.
The outward trip adds $(3-C,-C)$ to the budgets and the return edge
adds $(-1,2)$. Wait $C-2$ times at each endpoint. The total change
is zero, and $C\ge2$. Choose finite initial budgets covering the
largest deficits over the finitely many prefixes. Repeating the
first selector at the end closes a cycle in the full state. The
outdegree bound follows from the construction and~\eqref{eq:edgecode}.
\end{proof}

A three-clock alternative with a different schedule and small
coefficients is given in Appendix~\ref{sec:three}. The direct argument is complete at this point. In particular it is
independent of the compactness result and the hierarchy argument in
the next section.

\section{The exact complexity over the integers}\label{sec:integer-complexity}
The cycle witnesses of Section~\ref{sec:integer-termination} can
be enumerated. For the upper bound we show that an infinite integer run
exists exactly when one start supports paths of every finite length. We then construct a family attaining the resulting
upper bound without any integer cycles.

\subsection{Compactness with a fixed integer start}\label{sec:fixed-compact}
We give a qualitative proof of the case of Wang and Tan's
compactness theorem~\cite[Theorem~44]{wangtan} needed for the upper
bound. We retain their idea of
repairing inequalities by homogeneous paths. Here a subgroup of
$\Z^d$ and Dickson's lemma suffice. We need no effective bound on
the first successor.

\begin{lemma}\label{lem:compact-integer}
Let $A,B,h$ be rational. If paths in $\Z^d$ satisfying
$Ax_t+Bx_{t+1}\ge h$ start at the same $z$ and attain every
finite length, then there is an infinite integer path from $z$.
\end{lemma}
\begin{proof}
Clear denominators. Write $E_t(x)=Ax_t+Bx_{t+1}$, numbering
edges from zero. We show that for all sufficiently large lengths
one can choose the first successor from a fixed finite set.

Call an integer path $r$ homogeneous if $r_0=0$ and $E_t(r)\ge0$
throughout. Put row $i$ in $J$ if some fixed $k_i\ge0$ has the
following property. For every $m>k_i$ there is a homogeneous path
of length $m$ with $E_{k_i}(r)_i>0$. The path may depend on $m$.
Let $I$ contain all other rows. Choose $s\ge2$ with $s\ge k_i+2$
for all $i\in J$.

For every $n\ge s$ there is a homogeneous path $v$ of length $n$
with $v_0=v_1=0$ and $E_t(v)_i>0$ for every $i\in J$ and $s\le t<n$.
Indeed, for each such pair $(i,t)$ take a witness of length
$n-t+k_i$, preceded by $t-k_i$ zero edges. Sum these paths,
using the zero path for an empty sum. Each summand has nonnegative
slacks everywhere and contributes strictly at its chosen pair.

Let $R_j$ be the set of endpoints reachable from zero in $j$
integer steps subject only to the equations $E_t(r)_I=0$.
These are additive subgroups of $\Z^d$, increasing since one can
prepend a zero step. Their union is a subgroup of $\Z^d$, hence
finitely generated. All its generators belong to some common
$R_b$ with $b\ge1$, so $R_{s+b}=R_b$.

For each $i\in I$ and $0\le t<s+b$ there is a length $m>t$ at
which no homogeneous path is strict in row $i$ at time $t$.
The same holds at all greater lengths by truncation. Taking the
maximum of $s+b$ and these finitely many lengths gives $L$ such
that every homogeneous path of length $L$ satisfies the $I$-rows
as equalities on its first $s+b$ edges.

Among all integer paths $u$ of length $L$ from $z$ under the
original inequalities, keep one representative for each minimal
vector of slacks $(E_t(u)-h)_{0\le t<L}$ in coordinatewise order.
These vectors have a fixed finite number of nonnegative integer
entries. There are finitely many minimal vectors by Dickson's lemma,
since from an infinite sequence one can extract an infinite
nondecreasing subsequence successively in each coordinate. Every vector dominates
a minimal one because its lower box is finite.

Now take any integer path $x$ of length $n\ge L$ from $z$. Choose
a representative $u$ with slacks no greater than those of its
prefix. Then $r_t=x_t-u_t$ for $0\le t\le L$ is homogeneous, so
$r_{s+b}\in R_{s+b}=R_b$. Choose an integer path $y$ of length
$b$ from zero to $r_{s+b}$ satisfying the $I$-equations. Splice
\[
 \widetilde x_t=
 \begin{cases}
   u_t &0\le t\le s,\\
   u_t+y_{t-s}&s\le t\le s+b,\\
   x_t &s+b\le t\le n .
 \end{cases}
\]
The formulas agree at both joints. All $I$-rows hold because the
middle segment has the same $I$-slacks as $u$. The only possible
deficits are in $J$ on edges $s,\ldots,s+b-1$. Add a sufficiently
large nonnegative integer multiple of $v$ to repair all of them.
This loses no slack anywhere and keeps the first two states $z,u_1$.

One of the finitely many choices for $u_1$ therefore supports
arbitrarily long continuations, hence every finite length. Reapply
the argument at that state and continue inductively.
\end{proof}

\begin{proposition}[Integer upper bounds]\label{prop:integer-upper}
Integer nontermination belongs to $\Sigma^0_2$, and integer
termination belongs to $\Pi^0_2$.
\end{proposition}
\begin{proof}
By Lemma~\ref{lem:compact-integer}, integer nontermination is
equivalent to $\exists z\in\Z^n\,\forall N\in\N\, F_P(z,N)$.
Encode the vector by a natural number and test $F_P$ by integer
linear feasibility. The complement gives the second assertion.
\end{proof}

\subsection{The lower bound from repeated finite simulations}\label{sec:trials}
\begin{theorem}[One varying coefficient]\label{thm:arith-integer}
There is a family of integer systems $Ax+Bx'\ge c$ with all data
fixed except one matrix entry $p\in\N$ such that nontermination over
$\Z$ is $\Sigma^0_2$-complete as a property of $p$. Every member of
the family has all of the following properties.
\begin{enumerate}[label=\textup{(\alph*)}]
\item Each integer state has at most two integer successors.
\item There are arbitrarily long finite integer paths, two integer
transitions with opposite nonzero displacements, and no integer cycle.
\item For every $q\ge2$ there is a constant run on $q^{-1}\Z^n$.
\end{enumerate}
\end{theorem}

We allow a computation to stop voluntarily after a finite prefix,
then force the numbers of simulated steps in successful trials
to be unbounded along every infinite path.

Fix a universal deterministic register machine $M_*(p,e)$, with
nonnegative registers and the same two instruction types. The set
\begin{equation}\label{eq:source2}
 \{p:\exists e\in\N\ \ M_*(p,e)\text{ runs forever}\}
\end{equation}
is $\Sigma^0_2$-complete. For membership, quantify universally over
finite simulation times after choosing $e$. For hardness, given a
computable predicate $R(u,e,j)$, effectively form the code $p$ of
a program which, on input $e$, inspects $j=0,1,\ldots$ and halts
at the first failure of $R(u,e,j)$. This represents any predicate
$\exists e\,\forall j\,R(u,e,j)$~\cite{soare}.
For clarity, a fixed universal tape machine can be implemented with
a fixed number of these registers. Store the scanned symbol in the
control and the two tape halves as stacks with nonzero digits in a
fixed base, top digit least significant. Push by multiplication by
the base and addition of a digit. Pop by division with remainder,
taking a blank from an empty stack. Repeated decrements, an empty
scratch register and a remainder in finite control perform each
operation. Unary inputs can be written by decrementing the two input
registers. This gives one fixed program for all $p,e$.

\subsection{Switching from growing to equal lengths}\label{sec:constant}
We now need a constant capacity during two identical subroutines.
Let $\delta_1,\delta_2,\delta_3\in\{0,1\}$ be the planned capacity
increments for this slot and the next two. Replace~\eqref{eq:four}
by the following rule, with $A$ and $B$ still taking accelerations
$1$ and $-2$ throughout.
\begin{equation}\label{eq:bridge}
\begin{array}{c@{\qquad}l@{\quad}l}
\toprule
 &\text{entry}&\text{acceleration}\\
\midrule
 A&H(n,n)&1\\
 B&H(n+\delta_1,\delta_1)&-2\\
 C&H(\delta_1+2\delta_2,0)&
        1\text{ except }-2\text{ on the last }\delta_2\text{ steps}\\
 D&(0,0)&
        0\text{ except }1\text{ on the last }\delta_2+2\delta_3\text{ steps}\\
\bottomrule
\end{array}
\end{equation}
The extra quota unit and the usual complement bonus become
$\delta_1$. For $n\ge4$ the first step of $D$ still has acceleration
zero. At the forced end $B$ has taken all $n+\delta_1$ negative
steps counting its preparation. Clock $C$ has taken
$\delta_1+2\delta_2+n-\delta_2=n+\delta_1+\delta_2$ positive steps,
then $\delta_2$ negative steps. Clock $D$ has taken
$\delta_2+2\delta_3$ positive steps from rest. Thus the rule
rotates correctly.

Use $(1,1,1)$ until a designated last growing pair with triples
$(1,1,0)$ and $(1,0,0)$, then $(0,0,0)$ throughout. The pair is
mandatory after clearing. No prediction of a future branch is needed.
At constant capacity the entries are $H(n,n),H(n,0),(0,0),(0,0)$.
One operation now takes two slots of length $n$, with no bonuses.
The zero test subtracts and restores exactly $n$ units. Exchanging
$c,r$ also tests $r=0$ at constant capacity. Finish with three
slots using the same masks $ABC,AB,A$ as before, now applied
to~\eqref{eq:bridge}. In particular $C$ still takes $n$ positive
steps in the first finishing slot.

\subsection{Loading the program with one varying coefficient}\label{sec:loading}
Keep a nonnegative integer $B_*$ constant along the whole run.
Use machine input registers $a$ for the program number and $f$ for
the input, and two additional registers $\alpha,c$ with complements.
Impose the common guard $\alpha\le B_*$. We encode $p$ using a single source inequality and two selector equations,
\begin{equation}\label{eq:single}
        c-a\le p w,\qquad
        w=\sum_g\omega_g s_g,\qquad w'=\sum_g\omega_g s'_g .
\end{equation}
The signed coordinate $w$ is separate from $Y$ in~\eqref{eq:edgecode}.
It is determined solely by the selectors. Here $g$ indexes edges
and $\omega_g\in\{1,-1\}$. Only the source carries the inequality.
Thus exactly one entry of the input matrix depends on $p$.
The next selector already determines $w'$, preserving the branching
bound. In this construction an operation always takes a pair of
slots. Changes to several distinct pairs of counter coordinates
can be made simultaneously.

Begin each trial with the eight preparation steps. The following
operations are all growing pairs.
\begin{enumerate}[label=\textup{(\roman*)}]
\item Choose $e$ by incrementing $f,\alpha$ together $e$ times,
then take one idle operation. Choose $d$ by incrementing $c$ alone
$d$ times, then take another idle operation. Each choice is a loop
with a binary decision to continue or leave.
\item Repeatedly transfer one unit from $c$ to $a$, or claim $c=0$
by a zero test and enter the machine. Set $\omega_g=-1$ only on
the first edge of this particular zero test in each phase copy.
Every other edge, including later tests in the clearing routine,
has sign $+1$.
\item At a machine label either exit the simulation by one idle
operation or take one idle operation to a private instruction vertex
and execute that instruction. A halting label only permits exit.
The private vertex has at most two choices. After $t$ executed
instructions this stage has used $2t+1$ operations.
\item Clear every register, including the auxiliaries, in a fixed
order. For each register use a decrement loop and leave by a zero
test. Then execute the designated last growing pair, an idle operation.
\end{enumerate}
In a trial starting at an exact $P$ on an infinite run, the first
edge of the second idle separator gives $d\le p$. The test that
ends the transfer must be truthful, so $c=0$ and $a=d$ there.
Its first edge requires $-d\le-p$, forcing $d=p$. In fact after
$j\le d$ transfers that edge would require $p\le 2j-d\le d\le p$.
Conversely, with
$d=p$ every transfer satisfies the ordinary inequality and the
special edge satisfies equality. For the rest of this trial $c$ stays zero and
$a\ge0$. The machine only uses its own registers. During all growing
pairs each counter increases at most once per operation, so there is
always room for a genuine increment.

Let $r_*$ be the total fixed number of registers, including scratch
registers for the next stage. If their sum before clearing is $s$,
then $s\le2e+p+t$. The capacity on entering the constant part is
\begin{equation}\label{eq:capacity}
 n=4+2\bigl(e+1+p+1+p+1+2t+1+s+r_*+1\bigr).
\end{equation}
Indeed clearing takes $s+r_*$ operations. Thus at fixed $p,e$ we
have $n=\Theta(1+t)$. At the start of the next stage every counter
is zero and every complement is $n$.

\subsection{Forcing unbounded computation prefixes}\label{sec:pulses}
\paragraph{Two runs of equal length.}
At constant capacity let $D_0$ be one idle operation. To execute
$D_{k+1}$, start a fresh scratch counter at zero. Increment it and
execute $D_k$, repeating until its complement is zero. Verify that
exit by testing the complement. Then decrement the counter to zero
and verify this exit by testing the counter. Use separate registers
at the three levels, distinct from $a,c,\alpha$, and private copies
of the control for each call site and each of the two runs. A
premature exit fails its test and continuing past a boundary would
make a coordinate negative. Induction shows that a completed call
on an infinite path restores all pairs and takes exactly $L_k$
operations for $D_k$, where
\[
 L_0=1,\qquad L_{k+1}=nL_k+2n+2.
\]
Execute $D_3$ twice in immediate succession. Each run takes
\begin{equation}\label{eq:pulse}
 T(n)=2nL_3=2n(3n^3+4n^2+4n+2)
\end{equation}
edges. Finish with three slots of length $n$ using the clock masks
specified above. In the first slot subtract one from every register
complement at every step. Pay no complement bonuses in these three
slots. Transfer the active quota to the other quota without a bonus
in each of the first two slots and drain it in the third.
On an infinite continuation from an exact $P$, the clocks, quotas,
registers and complements are therefore all zero on arrival at $Q$.
This is the only route from the trial to $Q$.

\paragraph{Charging for repeated trials.}
Retain~\eqref{eq:budgets} with $W$ as before, using all the register
pairs. The coordinates $B_*,w$ and the next two coordinates are
excluded from $X$. Add a signed velocity $b$ and a nonnegative
position $Z$. On every edge impose
\begin{equation}\label{eq:trial-speed}
 Z'=Z+b,\qquad b'=b+\epsilon_g,\qquad
 \epsilon_g=
 \begin{cases}
  1&\text{during the first }D_3,\\
  -1&\text{during the second }D_3\text{ or on }Q\to P,\\
  0&\text{otherwise}.
 \end{cases}
\end{equation}
Both runs include every edge of every slot. Position reads the old
velocity. Consider rounds starting at an exact $P$
on an infinite continuation, or rounds built with the prescribed
lengths and truthful tests. Count through the next return edge,
including waits at either end. If the initial velocity is
$b_i$ and the length is $\ell_i$, the exact changes are
\begin{equation}\label{eq:area}
 b_{i+1}=b_i-1,\qquad
 Z_{i+1}-Z_i=b_i\ell_i+T(n_i)^2 .
\end{equation}
Indeed the excess velocities read during the two runs are
$0,\ldots,T-1$ and $T,\ldots,1$. Everywhere else in the round the
excess is zero. Thus the loss of $Z$ on any prefix of the round
is at most $|b_i|\ell_i$.

\begin{lemma}[Correctness of the repeated simulations]\label{lem:trials}
The resulting polyhedron admits an infinite integer path exactly
for the parameters in~\eqref{eq:source2}.
\end{lemma}
\begin{proof}
Suppose every input $e$ halts for this $p$. On an infinite path
Lemma~\ref{lem:visits} forces infinitely many exact visits to both
vertices. Starting at an exact $P$, each departure must reach $Q$
and then return. Lemma~\ref{lem:forced} and the tests imply that
each trial is a genuine prefix followed by clearing, two calls
and finishing. In particular its first arrival at $Q$ is exact,
and the next return preserves $X=0$. Since $B_*$ is fixed throughout
this path, the input $e$ may change between rounds but always lies in
the same finite set $\{0,\ldots,B_*\}$. Its members have a common
finite bound on their halting times. Equations~\eqref{eq:capacity}
and~\eqref{eq:pulse} give a common bound $T_*$ for the two runs.
The velocity never exceeds $b_i+T_*$ in round $i$, even with
arbitrarily long waits. By~\eqref{eq:area} it eventually stays
below zero, contradicting $Z\ge0$.

Conversely, fix $e$ for which the machine never halts. Take
$B_*=e$ and start at an exact $P$ with $b_1=0$. In round
$i=1,2,\ldots$ always choose this $e$, load $p$ and simulate
exactly $i$ instructions. We check that \emph{one} choice of finite
initial reserves suffices at every intermediate step.

Set $C=20+6e+6p+2r_*$ and $K=19(28+3r_*)C^6$.
With $t=i$ and $s\le2e+p+i$, equation~\eqref{eq:capacity}
gives $i\le n_i\le Ci$. Write $n=n_i$. Since $n\ge4$,
\eqref{eq:pulse} yields $6n^4\le T(n)\le9n^4$.
Counting preparation, growing slots, the two calls, finishing
and return, the number of nonwaiting steps is
\[
  9+\sum_{j=4}^{n-1}j+2T(n)+3n\le 19n^4 .
\]
Each clock position is at most $2n^2$ by the formula for $H$ and
the discharge calculation. The two quotas together have at most
$n$ units, and each register pair has at most $n$. Hence
$W\le(9+r_*)n^2$. Each budget loses at most $1+3W$ in a step,
so the sum of its losses on nonwaiting steps is at most
$19(28+3r_*)n^6\le Ki^6$. This also bounds the nonwaiting length.

Wait $2Ki^6$ times at $P$ before departure and as many times at
$Q$ before returning. By Lemma~\ref{lem:visits} each budget gains
$4Ki^6$ at one endpoint and spends $2Ki^6$ at the other.
Its net gain is at least $Ki^6$, and its loss on any prefix is at
most $3Ki^6$. Also $\ell_i\le5Ki^6$ and $b_i=1-i$. From
\eqref{eq:pulse} and~\eqref{eq:area},
\[
 \Delta Z_i\ge36i^8-5Ki^7,\qquad
 \text{loss of $Z$ on any prefix of round $i$}\ \le 5Ki^7 .
\]
The planned increments do not depend on the initial budgets or
position. The preceding rounds therefore accumulate at least a positive
constant times $i^7$ in each budget and $i^9$ in position, for all
sufficiently large $i$. These dominate the respective prefix losses.
Take initial values covering the finite deficits of the remaining
prefixes. All numerical and control constraints now hold on one
infinite path.
\end{proof}

\begin{proof}[Completion of the proof of Theorem~\ref{thm:arith-integer}]
The graph, the list of registers and the phase copies are fixed.
All numerical updates except the selector definitions have a common
linear part and edge-dependent constants. Equations~\eqref{eq:edgecode}
and~\eqref{eq:single} give a single closed polyhedron, with only the
coefficient of $w$ in the source inequality varying. Every choice
uses at most two outgoing edges. By Lemma~\ref{lem:trials} the
nontermination parameters form a $\Sigma^0_2$-hard set. Taking
complements gives the corresponding $\Pi^0_2$ lower bound.

To obtain the additional properties simultaneously, before encoding
add one isolated vertex $R$ with two loops. Use the ordinary base
updates with zero offsets, $\epsilon_g=0$ and $\omega_g=1$ there.
For $d=(2,-1)$ the two budget changes on these loops are
$-d-3W(1,1)$ and $-2d-3W(1,1)$. This leaves the common linear part
unchanged. An integer path in this component cannot be infinite
since $U_1$ drops by at least two on every edge. Thus every infinite
integer path lies in the original component, where
Lemma~\ref{lem:visits} applies.

With $X=0$, $w=1$, $B_*=b=Z=0$ and sufficient budgets, a wait at
$P$ and the first loop at $R$ give two integer edges with opposite
full displacements. Each keeps its own selector fixed. No affine function can
decrease strictly on both edges. Arbitrarily many finite waits at
$P$ give unbounded path lengths. For $q\ge2$ write
$q=2u+3v$ with $u,v\in\N$. Give the wait at $P$ and the two loops
at $R$ the constant selector weights
\[
        (u+2v)/q,\qquad u/q,\qquad v/q
\]
respectively, setting all other selectors to zero. With $w=1$ and
all remaining numerical coordinates zero, the changes cancel and
every row holds. This gives the required constant path.
Finally, the isolated component has no integer cycle because
$U_1$ decreases at every step there. Repeating an integer cycle
in the main component would force infinitely many exact
visits by Lemma~\ref{lem:visits}. From an exact visit to $P$ onward,
every completed round lowers the velocity on return by one.
This is impossible on a path with only finitely many states.
\end{proof}

\begin{proof}[Proof of Theorem~\ref{thm:termination}\textup{(i)}]
Proposition~\ref{prop:integer-upper} gives the upper bounds and
Theorem~\ref{thm:arith-integer} gives the matching lower bounds.
\end{proof}

\section{Termination over the rationals and the reals}\label{sec:fields}
The hard family in Theorem~\ref{thm:arith-integer} always has a
rational fixed point. Its integer behavior can therefore change
without changing the answer over either field. We now classify
the two field problems and a related question about denominators.

Let $G_q=q^{-1}\Z$ for positive integers $q$. A common-grid run lies
in $G_q^n$ for one $q$ throughout. A rational run may use unbounded
denominators.

\subsection{A common lower bound for all three notions of infinite run}\label{sec:boolean}
We give a reduction from nonnegative integer \textsc{Subset Sum}.
On yes instances the relation has an infinite integer run. On no
instances even real path lengths have a common finite bound. Given $a_1,\ldots,a_s,B$, set $w_i=8^i$ for $1\le i\le s$. Use state $X=(h,u,v,q)$ with coordinates $u_i$ and $v_{ij}$ for $i>j$. Let $E$ be the cone
\begin{align*}
 &h\ge0,\quad 0\le u_i\le h,\quad
 0\le v_{ij}\le u_i,\quad v_{ij}\le u_j,\quad v_{ij}\ge u_i+u_j-h,\\
 &q=\sum_iw_i u_i,\qquad\sum_i a_i u_i=Bh .
\end{align*}
Define $\mathcal H\subseteq E\times E$ by the additional equations
\[
 h'=h+q,\qquad
 q'=q+\sum_iw_i^2u_i+2\sum_{i>j}w_iw_jv_{ij}.
\]
Take $R=\mathcal H\cap\{h\ge1\}$. All coefficients have polynomial bit length. The slice of $E$ at $h=1$ is compact and the only point at $h=0$ is the origin.

\begin{lemma}[Strict increase away from Boolean points]\label{lem:bool}
Along each edge with $h>0$, put $p_i=u_i/h$, $s_{ij}=v_{ij}/h$, $z=q/h$ and $z'=q'/h'$. Then
\[
 z'-z\ \ge\ \frac{5}{7(1+z)}\sum_i w_i^2p_i(1-p_i).
\]
\end{lemma}
\begin{proof}
Put $e_i=p_i(1-p_i)$. The upper deviation of $s_{ij}$ from $p_i p_j$
is at most $\min(p_i,p_j)-p_i p_j\le e_i$. The lower deviation is at
most $\min(p_i p_j,(1-p_i)(1-p_j))\le e_i$. Hence
\[
 (1+z)(z'-z)\ge\sum_i w_i e_i\Bigl(w_i-2\sum_{j<i}w_j\Bigr)
 \ge\tfrac57\sum_i w_i^2 e_i .\qedhere
\]
\end{proof}

\begin{proposition}[A gap in path lengths]\label{prop:gap-hardness}
If the subset sum instance is positive, $R$ has an infinite integer
path. Otherwise there is a uniform upper bound on real path lengths.
\end{proposition}
\begin{proof}
A solution gives $X_0$ with $h=1$, selection bits $u_i$ and
$v_{ij}=u_i u_j$. Set $\gamma=1+q(X_0)$. Then
$(X_0,\gamma X_0)\in R$ since $q'=q+q^2$ at this Boolean point.
Homogeneity gives the integral path $X_j=\gamma^j X_0$.
Without a solution the normalized slice at $h=1$ has no Boolean
point. If the slice is empty then $R$ is empty. Otherwise the lower
bound on the drift in Lemma~\ref{lem:bool} has a strictly positive
minimum on this compact slice. Since $0\le z\le\sum_iw_i$,
all path lengths are bounded.
\end{proof}

\subsection{Short certificates and stabilization of signs}

\begin{theorem}[Infinite executions]\label{thm:infrun}
Existence of an infinite real, rational or common-grid run is
$\NP$-complete in each case, for weak or mixed weak and strict rows.
Over either field, for every finite family of rational affine transition
tests, existence of an infinite run implies existence of an infinite run
in that field on which all these tests have eventually constant signs,
counting zero separately.
\end{theorem}
\begin{proof}
Proposition~\ref{prop:gap-hardness} proves all three lower bounds.
Appendix~\ref{sec:infinite} proves the upper bounds and the sign
statement. We indicate the role of the domain here. Over the reals
one can pass to regular executions by the method of Karimov,
Ouaknine and Worrell~\cite{kow}. A rational realization can be
obstructed if a required positive rate has a faster algebraic
conjugate. The proof separates the part constrained by a recurrence
from the part that can be rounded freely. It tracks the signs of
all the given tests along the same execution. The weak-row
construction already supplies hardness for the version allowing
strict rows.
\end{proof}

\begin{proof}[Proof of Theorem~\ref{thm:termination}\textup{(ii)}]
Take complements in the two field cases of
Theorem~\ref{thm:infrun}. Together with part~\textup{(i)} this
completes the classification of termination.
\end{proof}

The common-grid case asks whether some denominator works for the entire run.
Fixing the denominator at one gives exactly the integer problem.
The family of Theorem~\ref{thm:arith-integer} shows that even knowing
the answer at every $q\ge2$ does not settle the question at one.

\begin{corollary}[Finite covers by terminating relations]\label{cor:wellcover}
Let $K=\Q$ or $\R$. Suppose $P_K\subseteq\bigcup_{i=1}^s U_i$,
where each $U_i$ is defined by a finite Boolean combination of
rational affine tests on transitions. If $P_K$ has an infinite run,
some $P_K\cap U_i$ has an infinite run. In particular, a finite
one-step cover by terminating rational linear constraint loops
implies termination of $P_K$.
\end{corollary}
\begin{proof}
Apply Theorem~\ref{thm:infrun} to all atomic tests defining the
$U_i$. On a common tail the truth of membership in each $U_i$ is
fixed. An index covering the first edge of this tail covers the
entire tail.
\end{proof}
The run may depend on the tests. For a finite cover by terminating
rational polyhedra this answers Open Problem~9 of~\cite{termSurvey}.
When each member of a cover admits an affine ranking,
Theorem~\ref{thm:cover} below also bounds the number of phases needed.

\section{Ranking depth and uniform bounds on runtime}\label{sec:classification}
A bound on the number of steps proves termination. A ranking
function proves it by measuring progress along each step. In
view of Theorem~\ref{thm:termination}, a decidable
sufficient test must miss some terminating integer loops.
We now determine the complexity of the two tests themselves.

\begin{definition}
Write $\Delta f(x,x')=f(x)-f(x')$. A multiphase-linear ranking function (\MPR{}) of depth $d\ge1$ is a tuple of rational affine functions $f_1,\ldots,f_d$ such that for every transition some $i\le d$ satisfies
\[
 f_i(x)\ge0,\qquad f_j(x)\le0\quad(j<i),\qquad
 \Delta f_j(x,x')\ge1\quad(j\le i).
\]
Shorter tuples can be padded at the end. The finiteness problem has no depth input. The threshold problem supplies a bound on the tuple length.
\end{definition}

Write $D_K(P)$ for the least positive depth over $K$, or $\infty$
if no finite tuple exists. Write $T_K(P)$ for the supremum of the
lengths of finite paths, counting edges. An empty relation has
$D=1$ and $T=0$. We call $T<\infty$ \emph{constant runtime}.
For $x\ge1$, $x'=x-1$, all executions are finite but $T=\infty$
and $D=1$. In the example $3x'=x+1$ of Section~\ref{sec:intro},
the integer edges $2\to1$ and $-1\to0$ have opposite displacements.
The first ranking component must decrease on every edge. Thus
$D_\Z=T_\Z=\infty$ even though this loop terminates over $\Z$.

\begin{corollary}[Termination without finite depth]\label{cor:int-gap}
Deciding integer termination together with $D_\Z=\infty$ is
$\Pi^0_2$-complete. Hardness holds under all the restrictions in
Theorem~\ref{thm:arith-integer}.
\end{corollary}
\begin{proof}
The two opposite displacements in that theorem exclude every first
component, so on that family the question coincides with termination.
For the upper bound one can enumerate finite rational tuples and
check each for a violating integer edge by Presburger arithmetic.
Hence $D_\Z=\infty$ belongs to $\Pi^0_1$, and conjunction with
termination preserves $\Pi^0_2$ membership. We prove the stronger
decidability result for the depth test in Theorem~\ref{thm:integer}.
\end{proof}

\subsection{The six decision problems}

The input has $m$ rows and binary encoding length $L$. Where
specified, $k$ is an additional binary input. We use $\DP$ for
intersections of an $\NP$ language and a $\coNP$ language.

\begin{theorem}[Complexity and finite bounds]\label{thm:results}
The table gives the classification under computable many-one
reductions for the $\Pi^0_2$ entries and polynomial-time many-one
reductions elsewhere.
\begin{center}
\normalfont\small\renewcommand{\arraystretch}{1.12}
\begin{tabular*}{\linewidth}{@{\extracolsep{\fill}}lll@{}}
\toprule
Question & Integer states & Rational and real states\\
\midrule
Termination & $\Pi^0_2$-complete & $\coNP$-complete\\
Termination and $D=\infty$ & $\Pi^0_2$-complete & $\DP$-complete\\
\midrule
$D<\infty$ & $\coNP$-complete & $\coNP$-complete\\
$T<\infty$ & $\PSPACE$-complete & $\coNP$-complete\\
\midrule
$D\le k$ & $\EXPTIME$-complete & $\EXPTIME$-complete\\
$T\le k$ & $\coNEXP$-complete & $\EXPTIME$-complete\\
\bottomrule
\end{tabular*}
\end{center}
In fixed dimension the two finiteness tests over either field and
the integer depth finiteness test are in $\PT$. The two field
finiteness tests are also in $\PT$ for explicit affine updates
in any dimension. Integer runtime finiteness remains
$\PSPACE$-complete in some fixed dimension. In all three domains,
finite $D,T$ are at most $2^{\poly(L)}$, with worst cases
$2^{\Theta_n(L)}$ for every fixed $n\ge2$.
\end{theorem}

For bounded $P$, the integer tests in the first two rows and the
binary integer runtime test are $\PSPACE$-complete
(Theorem~\ref{thm:inttime} and Corollaries~\ref{cor:boundedgap}
and~\ref{cor:bounded}). Boundedness leaves only finitely many
integer states incident to edges, so in this case termination is
equivalent to constant runtime.

\subsection{How the remaining results fit together}
\paragraph{From local decreases to phases.}
The displacement criterion of~\cite{bdg} turns a cover by $k$
affine rankings into a multiphase ranking of depth at most $3^k$
in Section~\ref{sec:cover}, settling Conjecture~5.11
of~\cite{termSurvey} over the fields. Corollary~\ref{cor:wellcover}
allows a more general cover and concludes termination. These
conclusions differ already for $x\ge y\ge1$, $x'=2x$, $y'=3y$,
which terminates without a finite ranking~\cite[Example~4.2]{termSurvey}.
Section~\ref{sec:gaps} classifies all ten differences between five
termination conditions.

\paragraph{Bounding finite proofs and finite paths.}
Bounded depth admits linear programming and an integer-hull
transfer~\cite{bg}. We encode the multipliers in a polynomial,
evaluating at zero for depth and at one for runtime. A local test
inspired by polynomial positivity~\cite{emt,dong} handles a matrix
equation with a signed objective and bounds every required degree.
This answers the depth question of~\cite[Section~4.2.4]{termSurvey}
and extends the real-spectrum runtime setting of~\cite{frohn}.
Sections~\ref{sec:inttime} and~\ref{sec:gaps} and
Appendix~\ref{sec:infinite} include the arguments we use from the
unpublished manuscripts~\cite{cycles,denom,escape}.

\paragraph{Changing the input.}
Binary thresholds lead to value iteration and tiling
\cite{balaji,kcg,moore,gi}. For deterministic affine updates we
relate them to signs of determinants and finite Markov orbits.
Prescribing initial states instead leads to the reachable-edge
problem of~\cite{lasso}. Section~\ref{sec:init} answers Open
Problem~3 and the sufficiency part of Open Problem~4
in~\cite{termSurvey}. Even when a linear ranking exists, no finite
union of convex sets may support one.

\section{Polynomial identities and ranking covers}\label{sec:paths}
\subsection{Displacements and ordinary paths}
Over either field put $C=A+B$, $y=x'-x$, and $R=\{(x,y):Cx+By\ge c\}$.
The displacement obstruction of~\cite[Lemma~5.5]{bdg} is the chain
\begin{equation}\label{eq:disp}
        Cx+By_0\ge c,\qquad Cy_{i-1}+By_i\ge0
                   \quad(1\le i\le d).
\end{equation}
For a vector polynomial $Y$, write $Y\succeq_{\rm coeff}0$ if all coefficients of all entries are nonnegative.

\begin{proposition}\label{prop:path}
For $d\ge1$, a ranking of depth at most $d$ exists if and only if~\eqref{eq:disp} is infeasible. Equivalently, there is $Y$ of degree at most $d$ with
\begin{equation}\label{eq:rank}
 (C^\top+zB^\top)Y(z)=0,\qquad Y\succeq_{\rm coeff}0,\qquad c^\top Y(0)>0.
\end{equation}
A uniform runtime bound $d\ge0$ holds if and only if a polynomial of degree at most $d$ satisfies
\begin{equation}\label{eq:time}
 (A^\top+zB^\top)Y(z)=0,\qquad Y\succeq_{\rm coeff}0,\qquad c^\top Y(1)>0 .
\end{equation}
\end{proposition}
\begin{proof}
Here is an operation we will use twice. With $c_0=1$, $c_j\ge0$ for
$1\le j\le h\le d$, replace
\[
 x\ \longmapsto\ x+\sum_{j=1}^h c_j y_{j-1},\qquad
 y_i\ \longmapsto\ \sum_{j=0}^h c_j y_{i+j}\quad(0\le i\le d-h).
\]
The first inequality gains a sum of homogeneous inequalities and all others
remain homogeneous combinations. If a tuple exists, its first gradient $a$
satisfies $a^\top y_0\le-1$ and $a^\top y_j\le0$ for $j>0$ by recession.
Use $h=1$ and large $c_1$. The shorter chain now satisfies the extra guard
$f_1(x)\le-1$ and its homogeneous copies. The remaining tuple ranks this
restriction. Iterating leaves an edge ranked by zero functions.

Conversely, apply Farkas' lemma to~\eqref{eq:disp} with multipliers
$\lambda_0,\ldots,\lambda_d$. Cancellation in $x,y_0,\ldots,y_d$ gives
exactly the coefficients of~\eqref{eq:rank} for $Y=\sum_i\lambda_i z^i$.
Normalize $c^\top\lambda_0=1$ and set
\[
 f_i(x)=-\lambda_{i-1}^\top Bx+1-c^\top\lambda_i\quad(1\le i\le d).
\]
Multiplying the edge inequality by the successive blocks gives
$\Delta f_1\ge1$, $f_{i-1}(x)+\Delta f_i\ge1$ for $i>1$, and
$f_d(x)\ge1$. Choose the first nonnegative component.
For $d+1$ ordinary edges the blocks use $A$ in place of $C$ and
all right sides are $c$, giving~\eqref{eq:time}. Fixed-length feasibility
and normalized certificates are rational by linear programming.
\end{proof}

\subsection{Finite covers by linear ranking functions}\label{sec:cover}

A proof by cases may choose a different affine function at every edge,
with no prescribed order among the cases. For an affine $f$ write
\[
 T_f=\{(x,x'):f(x)\ge0,\ \Delta f(x,x')\ge1\}.
\]
Write $P_K=P\cap K^{2n}$ and let $P_K^+$ consist of endpoint pairs of
nonempty finite paths. A finite cover of $P_K^+$ by relations $T_f$ is
a linear-ranking-function based disjunctive transition invariant
(LRF-DTI) in the sense of~\cite[Definition~5.4]{termSurvey}.
\begin{theorem}[One-step covers]\label{thm:cover}
For $K=\Q$ or $\R$ the following conditions are equivalent.
\begin{enumerate}[label=\textup{(\roman*)}]
\item $P_K\subseteq\bigcup_{i=1}^k T_{g_i}$ for finitely many affine functions.
\item $P_K$ has a finite-depth \MPR{}.
\item $P_K^+$ admits an LRF-DTI.
\end{enumerate}
For $k\ge1$ in \textup{(i)}, depth at most $3^k$ suffices in
\textup{(ii)}. This holds even if the covering functions have real
coefficients. The tuple in \textup{(ii)} can be taken rational.
\end{theorem}
Only the first edge carries the constant $c$. This is why the next
lemma fixes the first coefficient.

\begin{lemma}[Signs on a shorter sequence]\label{lem:filter}
Let $m\ge2$ and let $s_0,\ldots,s_{3m-3}$ be real.
There are coefficients $c_0=1$, $c_j\ge0$ for $1\le j\le2m-2$
such that
\[
                 t_i=\sum_{j=0}^{2m-2}c_j s_{i+j}\qquad(0\le i<m)
\]
consists of a prefix of one strict sign followed by zeros. Either part
may be empty. The coefficients can be chosen rational for rational data.
\end{lemma}
\begin{proof}
Let $w_j=(s_j,\ldots,s_{j+m-1})$ for $0\le j\le2m-2$.
If their cone meets either strict constant-sign orthant, add a small
positive multiple of $w_0$ and normalize its coefficient to one.
Otherwise, separating from each orthant gives nonzero polynomials $a,b$
of degree $<m$ with nonnegative coefficients and
$a(S)s\ge0\ge b(S)s$ through index $2m-2$, where $S$ is forward shift.
Applying the other operator to each inequality gives $(ab)(S)s=0$
through index $m-1$. Write $ab=z^\ell p$ with $p(0)>0$. Then
$v=p(S)s$ vanishes on $[\ell,\ell+m-1]$. Use
\[
 c(z)=\frac{p(z)}{p(0)}\sum_{j=0}^{\ell}M^j z^j .
\]
If $q<\ell$ is the last nonzero index before that block, the leading
term at $i\le q$ has sign $v_q$ and later outputs vanish. If no $q$
exists all outputs vanish. A large integer $M$ suffices. The separating
vectors or strict combinations can be rational for rational input by LP.
\end{proof}

\begin{proof}[Proof of Theorem~\ref{thm:cover}]
If $D_K>3^k$, start with $3^k+1$ displacements in~\eqref{eq:disp}.
For each covering gradient $a_i$, apply Lemma~\ref{lem:filter} to
$(a_i^\top y_j)_j$ and use its coefficients in the chain operation.
Earlier sign properties persist since a zero has only zeros after it
and $c_0=1$. Each round sends $3m-2$ entries to $m$, leaving two,
$z_0,z_1$, and a source $x_*$. Thus $(x_*+t z_0,z_0+t z_1)\in R$
for $t\ge0$. If $a_i^\top z_0<0$, the function is negative at the
source for large $t$. Otherwise $a_i^\top z_1\ge0$ and it cannot
decrease. One $t$ defeats the entire cover. Even with real gradients,
the uncovered real edge gives a rational one by density and closedness
of the finite union.

Conversely, choose a phase on each edge of a nonempty path. The component of
least chosen index decreases on every edge. It is nonnegative at a
source where chosen, hence at the start. This covers $P_K^+$, which contains $P_K$.
\end{proof}

\begin{corollary}\label{cor:covercomplex}
Deciding whether a finite one-step cover by linear ranking functions
exists, or whether an LRF-DTI exists, is $\coNP$-complete over either
field. Both problems are in $\PT$ in fixed dimension and for
explicit deterministic affine updates.
\end{corollary}
\begin{proof}
Apply Theorems~\ref{thm:results} and~\ref{thm:cover}.
\end{proof}

The field assumption matters. Over the integers $0\le x\le1$,
$x'=1-x$ has a two-cycle. Its two edges are covered by
$T_x$ and $T_{-x}$, as in~\cite[Section~5.9]{termSurvey}.
Over the fields the fixed point $1/2$ rules out such a cover.

\section{A criterion for an unspecified degree}\label{sec:criterion}
Clear denominators in each input row by a positive multiplier $d_i$.
Replacing $Y_i$ by $Y_i/d_i$ preserves both identities, objectives,
support and degree. Write the resulting pencil as $L_0+zL_1$. Temporarily fix a nonempty support $J$ of polynomial entries, deleting the other columns and the corresponding entries of $c$. Put $s=|J|$. Under the change of variables
\begin{equation}\label{eq:bern}
 t=\frac{z}{1+z},\qquad L(t)=(1-t)L_0+tL_1,\qquad
 F(t)=(1-t)^dY\left(\frac{t}{1-t}\right),
\end{equation}
the identity becomes $LF=0$. The coefficients of $F$ in the degree-$d$ Bernstein basis $B_{d,i}(t)=\binom di t^i(1-t)^{d-i}$ are the coefficients of $Y$ divided by the corresponding binomial coefficients. Hence each supported coordinate is strictly positive throughout $(0,1)$. The objectives become $c^\top F(0)>0$ and $c^\top F(1/2)>0$ respectively.

\subsection{Removing accidental rank drops}
Select $r$ original rows of $L$ forming a basis over $\Q(t)$ and stack them as $D(t)$. Here $r$ is the generic row rank. If $r=s$ no certificate exists on this support. Otherwise set
\[
 a=\det(DD^\top),\qquad
 N=aI-D^\top\operatorname{adj}(DD^\top)D .
\]
When $r=0$, take $a=1$, $N=I$. Let $g$ be a greatest common divisor of the entries of $N$, and write $K=N/g$, $h=a/g$, $Q=hI-K$.

\begin{lemma}\label{lem:saturate}
We may choose signs so that $h$ is a polynomial positive on the entire real line. At every real $t$,
\[
 LK=0,\quad \im K(t)=\ker Q(t),\quad \rank Q(t)=r .
\]
The values at $t$ of polynomial solutions of $LF=0$ over $\R$ are exactly $\im K(t)$.
\end{lemma}
\begin{proof}
At generic points $N/a$ is the orthogonal projector onto the kernel. Thus $\operatorname{tr}N=(s-r)a$ and $K^2=hK$ as identities. The trace gives $g\mid a$. At a real zero of $h$, symmetry and $K^2=0$ would make every entry of $K$ vanish, contradicting coprimality over $\Q$ by the univariate B\'ezout identity. Choose the sign of $g$ so $h>0$. The projector $K/h$ has trace $s-r$ everywhere. The identity $KF=hF$ holds generically for every polynomial solution, hence everywhere. Conversely $K(t)v/h(t_0)$ realizes any $v\in\im K(t_0)$ at $t_0$.
\end{proof}

\begin{example}[Two distinct boundary errors]\label{ex:errors}
For $x'=x-1$ represented by opposite rows, the runtime pencil is $(1-z,z-1)$ with $c=(1,-1)^\top$. At $z=1$ its pointwise kernel contains $(2,1)^\top$. Polynomial solutions have equal entries, so the objective vanishes. The extended projector removes this spurious direction.

A second obstruction persists at constant rank. For $x'=x+1,\ x'\ge0$ order the rows as $x'-x\ge1,\ x'\ge0,\ x-x'\ge-1$. Then the transformed ranking pencil is $(t,1,-t)$ with $c=(1,0,-1)^\top$. The vector $e_1$ is an extendible kernel value at zero. However every nonnegative kernel vector for $t>0$ satisfies $v_1-v_3=-v_2/t\le0$. A test at zero alone gives the wrong answer.
\end{example}

\subsection{Local feasibility and the objective}
Set
\[
 P_t=\{v\in\R^s:v\ge0,\ Q(t)v=0,\ \ones^\top v=1\},
 \qquad \phi(t)=\max_{v\in P_t}c^\top v .
\]
An empty fiber fails an objective test. A fiber that stays empty just to the right of zero fails the limit test.

\begin{theorem}[Polynomial kernel criterion]\label{thm:local}
Assume $r<s$. There is a certificate of some finite degree with support exactly $J$ if and only if both of the following conditions hold.
\begin{enumerate}[label=\textup{(\Roman*)}]
\item Every $P_t$ for $0<t<1$ contains a vector positive in every coordinate.
\item In the ranking problem $\lim_{t\downarrow0}\phi(t)>0$. In the runtime problem $\phi(1/2)>0$.
\end{enumerate}
If the input rows have integer entries of bit length at most $b$ after positive row scaling, the degree may be chosen at most $2^{\poly(n,b,\log(m+1))}$. For fixed $n$ it may be chosen at most $2^{O_n(b+\log(m+1))}$.
\end{theorem}
\begin{proof}[Necessity]
Normalize $F$ by its coordinate sum. Lemma~\ref{lem:saturate} gives (I).
At the required point the sum is nonzero and the normalized objective
is positive. The limit in (II) exists since the optimum is bounded and
piecewise rational by LP bases.
\end{proof}

\subsection{From local solutions to one polynomial}\label{sec:patch}
Let $H$ denote a bound of the form in Theorem~\ref{thm:local}.
It can absorb a fixed number of products and powers of degree $\poly(n)$.
Write $\eta(t)=\max_{v\in P_t}\min_i v_i$.

\begin{lemma}[Uniform estimates]\label{lem:height}
After a common integral normalization, $K,h,Q$ have degree $O(n)$ and
height at most $H$. For each fixed basis of either linear program,
the basic coordinates and objective value are rational functions of
$t$ wherever the basis is nonsingular. On nonempty fibers the optima
$\phi$ and $\eta$ are piecewise rational. Each numerator and denominator
has degree $\poly(n)$ and height at most $H$. The same bounds hold
for the individual feasibility, comparison and derivative tests.
\end{lemma}
\begin{proof}
Gram entries sum at most $m$ products. An order-$l$ determinant of entries
of degree $d$ and height $B$ has height at most $l!(d+1)^l B^l$.
Cancelling a primitive factor costs only a polynomial power by expanding
over its roots and using the root bound. For $\eta$ write
$v=w+\eta\ones$, $w,\eta\ge0$. Both LPs use at most $r+1\le n+1$
independent equations. Cramer's rule, substitution in the remaining
rows, cross multiplication and differentiation give the claimed bounds.
Partition the parameter interval at the zeros of the nonzero basis
determinants, feasibility tests and pairwise comparisons. On each
open piece with nonempty fibers a single optimal basis suffices for
each program. At a cut point use a basis valid there.
\end{proof}

Basis changes can occur in the interior. For $0<t<1$, the pencil
$L(t)=(1-t,-t)$ has $P_t=\{(t,1-t)\}$, so $\eta(t)=\min(t,1-t)$.
For $L(t)=(1-t,-t,-(1-t))$, the endpoints of $P_t$ are
$(t,1-t,0)$ and $(1/2,0,1/2)$. With $c=(2,-1,-2)^\top$ this gives
$\phi(t)=\max(3t-1,0)$.

Two consequences will be used throughout. All nonzero tests have stable
sign on open endpoint intervals of length $H^{-1}$ by factoring out their
first power in $t$ or $1-t$. Also a continuous positive optimum on a
closed interior interval with rational endpoints of height $\le H$ is
at least $H^{-1}$ after enlargement. Indeed, after cancellation it suffices
to check piece boundaries, critical points and constant pieces. At a test
root $\alpha$, a nonzero polynomial value has modulus at least $H^{-1}$ by
taking the integral resultant with the primitive minimal polynomial and
bounding all other factors by the root bound. Denominators are at most
$H$. The same argument bounds $\min_{[0,1]}h$ from below~\cite{bpr}.

\paragraph{Endpoints.}
Assume (I)--(II). Near zero take fixed optimal bases $v_+,v_c$ for
$\eta,\phi$. Use $v_c+t v_+$ for ranking and $v_+$ for runtime.
The vector is bounded, strictly positive for small $t>0$ and in the
kernel. Clear the at most two basis determinants, cancelling powers of
$t$ first and taking the denominator positive at zero. The result $p^0$
satisfies $Lp^0=0$ identically and preserves the strict ranking objective.
Use $v_+$ alone near one to get $p^1$. In the respective local variable
each entry has the form $\sum_{j=a}^D c_j t^j$, $c_a>0$, for a common
$D=\poly(n)$ also covering $K$. The height bounds let us choose
$\rho=2^{-j}<1/10$, $2^j\le H$, with
\begin{equation}\label{eq:endtol}
 \sum_{j>a}|c_j/c_a|(3\rho)^{j-a}\le 1/2
\end{equation}
for every entry at either end.

\paragraph{One grid.}
On $[\rho,1-\rho]$ we have $\eta\ge H^{-1}$. Indeed $\eta$ is continuous
by compactness for the upper limit and by projecting a positive optimizer
with $K/h$ and renormalizing for the lower limit. Use a uniform dyadic
grid on $[0,1]$ containing $\rho$. At nodes $u\le\rho$ set $p_u=p^0$,
and at $u\ge1-\rho$ use $p^1$. At every other node choose an optimizer
$v(u)$ of $\eta(u)$ and set $p_u(t)=K(t)v(u)$, so $p_u(u)=h(u)v(u)$.
For runtime at $1/2$ use a $\phi$-optimizer mixed with a small
positive fraction of $v(1/2)$ so that both
coordinates and objective have margin $H^{-1}$. This is possible by the
height bound and $|c^\top v|\le\|c\|_\infty$.

Choose the mesh at most $\rho/2$ and sufficiently small that each interior
node polynomial keeps half its margin up to either neighbor. Derivatives
are bounded by $H$, so inverse mesh at most an enlarged $H$ suffices.
Interpolate linearly in $u$ between adjacent polynomials.
For local distance $t\in[\rho/2,3\rho]$ from either endpoint,
\eqref{eq:endtol} bounds its endpoint entry below by
$c_a(\rho/2)^a/2\ge H^{-1}$ after enlargement. Thus
\begin{equation}\label{eq:family}
 Lp_u=0,\quad p_u(t)=\sum_{i=0}^D B_{D,i}(t)b_i(u),\qquad
 p_u(u)\ge H^{-1}\ones\quad(\rho/2\le u\le1-\rho/2).
\end{equation}
Here $b_i$ and their Lipschitz constants are bounded by $H$ by change
of basis and the mesh bound.

\begin{lemma}[Averaging]\label{lem:bern}\label{sec:average}
For sufficiently large $N\le H$ after enlargement,
$F_N(t)=\sum_{k=0}^N B_{N,k}(t)p_{k/N}(t)$ has nonnegative Bernstein
coefficients in degree $M=N+D$, full support and the required objective.
\end{lemma}
\begin{proof}
For $\xi=l/M$ the product rule gives
\begin{equation}\label{eq:hyp}
 \beta_l=\sum_i\frac{\binom Di\binom N{l-i}}{\binom Ml}
                  b_i((l-i)/N),\qquad
 \|\beta_l-p_\xi(\xi)\|_\infty\le HD/N+HD(D-1)/M ,
\end{equation}
summing over valid indices. Replacing the argument by $\xi$ costs
$HD/N$. The weights count successes in $D$ draws without replacement
from $M$ objects with $l$ successes. Sampling with replacement gives
$B_{D,i}(\xi)$ and differs only on a collision, of probability at most
$\binom D2/M$. This proves the estimate and strict positivity in the
middle band for large $N$.

For $\xi<\rho/2$ take $D/N<\rho/2$. All terms then use $p^0$, so each
entry is just its elevated coefficient $\sum_{j=a}^D c_j(l)_j/(M)_j$
with falling factorials. It is zero for $l<a$. Otherwise the absolute
tail relative to the leading term is at most
$\sum_{j>a}|c_j/c_a|\xi^{j-a}\le1/2$. Reflect at the other end.
Finally $F_N(0)=p^0(0)$ and the runtime objective at $1/2$ has error
at most $\|c\|_1 H/(2\sqrt N)$ by binomial variance and Lipschitz
continuity. All required choices are polynomial in the previous $H$.
\end{proof}

\begin{proof}[Sufficiency in Theorem~\ref{thm:local}]
Each summand is in the kernel. Inverting~\eqref{eq:bern} gives coefficients
$\binom Ml\beta_l$. Rational feasibility at this degree preserves the
objective and positive coefficient sum in each coordinate.
\end{proof}

\subsection{Deciding without enumerating supports}\label{sec:decision}
\begin{theorem}\label{thm:upper}
Finite depth and constant runtime over either field belong to $\coNP$, and to $\PT$ in fixed dimension
or for explicit deterministic affine updates.
\end{theorem}
\begin{proof}
Start with all columns and recompute the projector after each deletion.
Empty support or full column rank rejects. By separation, failure of (I)
has a witness
\begin{equation}\label{eq:sep}
 0<t<1,\qquad d\ge0,\quad\ones^\top d=1,\quad K(t)^\top d=0 .
\end{equation}
A certificate padded with zeros belongs at $t$ to $\im K(t)$, so its
entries with $d_i>0$ vanish there. Every nonzero entry is positive
throughout the interior. Thus any index with $d_i>0$ can be deleted. If (I) holds, (II) decides by
Theorem~\ref{thm:local}. Failure of (II) excludes even smaller supports
by normalization, independently of (I).

A negative certificate gives at most $m$ deletions. A basic solution
of~\eqref{eq:sep} uses minors of order at most $m$ with polynomial
degree and bit size. Thus $t$ may be a test root or a rational sample
between consecutive roots, with polynomial encoding by pairwise root
separation~\cite{bpr}. Verify in one algebraic extension per step.
Projectors use polynomial matrix operations and univariate gcds.

For runtime check the final LP at $1/2$. For ranking the determinant
bounds give a polynomial-bit dyadic point in the initial sign interval
for all rank, feasibility and comparison tests. Solve there, rejecting
infeasibility, and select an optimal vertex by successive minimizations.
Extend its positive columns to a basis on independent rows. The fixed
signs keep this basis optimal down to zero, where the lowest powers
give the objective limit. The verifier never needs a proof of (I).

For fixed $n$ enumerate the $m^{O(n)}$ bases for $\eta$ and check
positivity at roots and between them, solving~\eqref{eq:sep} at a
failure~\cite{adler}. For $x'=Tx+b$ the opposite update rows survive
every deletion since their pair has a constant positive dependence.
Off the roots of $\det(zI-T)$ for runtime or $\det(zI-(T-I))$ for
ranking, choose positive guard weights, solve for signed update weights
and add a common offset in each pair. This gives (I) at a full-rank
point. Only the at most $n$ positive roots need algebraic LP tests.
\end{proof}

\section{Integer rankings and uniform runtime}\label{sec:hard}
\subsection{Lower bounds from a cone of transitions}

\begin{lemma}[Paths in a cone]\label{lem:cone}
Let $\mathcal H$ be a rational polyhedral cone of pairs $(X,Y)$ with a coordinate $h$ satisfying $h(Y)\ge h(X)\ge0$, and let $R=\mathcal H\cap\{h(X)\ge1\}$ be nonempty. For $P=\{(X,X'):(X,X'-X)\in R\}$ we have
\[
              D_{\Q}(P)=D_{\R}(P)=D_{\Z}(P)=T_{\Q}(R).
\]
\end{lemma}
\begin{proof}
Since $\rec R=\mathcal H$, a displacement chain consists of an $R$-edge
followed by cone edges. Monotonicity of $h$ makes this exactly an $R$-path.
For integer depth, clear denominators of the whole path by a common positive
factor. The first edge becomes integral, and every later integral cone
edge is a recession direction of the integer hull by addition and
interpolation. The displacement change is unimodular. Apply
Proposition~\ref{prop:path} to the hull and the depth-preserving
transfer~\cite[Corollary~5.4]{bg}. Restriction gives the reverse bound.
\end{proof}

\begin{theorem}\label{thm:lower}
Finite depth in all three domains and constant runtime over either field
are $\coNP$-hard.
\end{theorem}
\begin{proof}
Use $R$ from Proposition~\ref{prop:gap-hardness}. A yes instance has
an infinite integral path. On a no instance all real lengths are
bounded. This proves the runtime lower bounds directly.
The cone in Section~\ref{sec:boolean} satisfies
$h'=h+q\ge h\ge0$. Apply Lemma~\ref{lem:cone} to turn finiteness
of the runtime of $R$ into finiteness of the depth of the
displacement loop $P$ in all three domains. If $R$ is empty,
the empty loop also has finite depth.
\end{proof}

\subsection{One small set of generators}\label{sec:integer}
Write $P_I=\conv(P\cap\Z^{2n})$. The integer depth equals the field depth
of $P_I$ by~\cite[Corollary~5.4]{bg}.

\begin{lemma}\label{lem:small}
For nonempty $P_I$ we have $P_I=\conv V+\rec P$ for finitely many integer
edges of polynomial bit length, or $O_n(L)$ bits for fixed $n$.
For each nonempty member of $\{P_I,P\}$ one can retain at most $2n+1$ point generators
and the recession cone without changing depth.
\end{lemma}
\begin{proof}
Take small rational point generators and integral rays for $P$, including
both signs of lineality, by minor bounds~\cite{schrijver}. In an integer
edge use at most $2n$ rays by conic Carath\'eodory. Subtract integer
parts of their coefficients. The remaining integer edge lies in a box
of the stated bit size. Take all such points as $V$. Conversely,
interpolating between floors and ceilings adds every nonnegative real
combination of these rays to the hull.

In~\eqref{eq:disp} only the first edge uses the bounded part, hence at
most $2n+1$ points. For finite depth $d>1$ retain those of a chain with
parameter $d-1$. For infinite depth a fixed list works for unbounded
lengths by finiteness. Restriction cannot increase depth, and at depth
one any point suffices.
\end{proof}

\begin{theorem}\label{thm:integer}
The unrestricted-depth problem over $\Z$ belongs to $\coNP$. For fixed dimension it belongs to $\PT$, and the degree bounds of Theorem~\ref{thm:local} give the depth bounds of Theorem~\ref{thm:results} also over $\Z$.
\end{theorem}
\begin{proof}
To certify infinite depth guess the integer edges $p_i$ of
Lemma~\ref{lem:small} and use Theorem~\ref{thm:upper} on the small relation
\[
 \beta\ge0,\quad\ones^\top\beta=1,\quad\beta'=\beta,\qquad
 (x,x')-\sum_i\beta_i p_i\in\rec P .
\]
The auxiliary displacement and its homogeneous successors are zero,
so chains project and lift exactly for the chosen generators.
For the size bound, dualizing the homogenized generators gives rows
by minors of order at most $2n+1$. Row bit lengths and the logarithm
of the number of distinct rows thus obey the same bit estimates.
Apply Theorem~\ref{thm:local}. In fixed dimension compute the integer
hull inside the box~\cite{how}, add back $\rec P$ if nonempty and use
the fixed-dimensional test.
\end{proof}

\subsection{Uniform runtime over the integers}\label{sec:inttime}

Convexifying single edges can introduce arbitrarily long paths that have no integral realization. We instead retain a finite alphabet of right-hand sides. The main point is to bound the arithmetic information needed to join consecutive edges, even if their coordinates are unbounded.

\begin{theorem}[Integer finiteness]\label{thm:inttime}
Deciding $T_{\Z}<\infty$ is $\PSPACE$-complete. Hardness holds for some fixed state dimension and fixed number of inequalities, even for bounded transition polyhedra. If finite, $T_{\Z}\le2^{\poly(L)}$, and for fixed $n$ the bound is $2^{O_n(L)}$.
\end{theorem}

\subsubsection{Bounded slacks in a long path}
Clear row denominators and put $M(z)=A+zB$. Let $J$ be the union of
supports of $Y\succeq_{\rm coeff}0$ with $Y^\top M=0$. Membership of
$i$ is just~\eqref{eq:time} with $c=e_i$, decidable in polynomial space.
Adding witnesses realizes the union.

\begin{lemma}[Central slacks]\label{lem:slacks}
There are integers $D_0,U_0\le 2^{\poly(L)}$, bounded by $2^{O_n(L)}$ for fixed $n$, with the following properties.
\begin{enumerate}[label=\textup{(\alph*)}]
\item After discarding $D_0$ edges at each end of any path, every remaining slack on $J$ lies in $[0,U_0]$.
\item For any fixed length, every integer path satisfying just the inequalities on $J$ can be changed to an integer path of that length satisfying all rows.
\end{enumerate}
\end{lemma}
\begin{proof}
If $J\ne\varnothing$, (I) holds there. At $1/2$ let
$\epsilon=\eta(1/2)/2>0$ as in Section~\ref{sec:patch}. By
Lemma~\ref{lem:height} this rational has polynomial bit length, or
$O_n(L)$ at fixed $n$. For each $i\in J$ the runtime objective
$e_i-\epsilon\ones$ passes (II). By Theorem~\ref{thm:local} take a witness
$\sum_{a=0}^{D_0}\lambda_a z^a$ of total mass one, padding with zeros.
Some $(\lambda_b)_i\ge\epsilon/(D_0+1)$. In any window the slacks
$s_j=Ax_j+Bx_{j+1}-c$ satisfy
\[
 0\le\sum_a\lambda_a^\top s_{j+a}=-\sum_a\lambda_a^\top c
 \le\|c\|_\infty .
\]
Align $b$ with each retained edge, giving
$U_0=\lceil(D_0+1)\|c\|_\infty/\epsilon\rceil$.

For (b) stack all homogeneous constraints as $Gx\ge0$. For an occurrence
outside $J$, $Gx\ge e_{\rm occurrence}$ is feasible. Otherwise Farkas
multipliers packed as in Proposition~\ref{prop:path} put the row in $J$.
Sum such rational paths, clear denominators and add a sufficiently
large integral multiple to the given path. This also handles empty $J$.
\end{proof}

\subsubsection{One modulus for every finite prefix}
Keep only rows in $J$, set $s=|J|$ and write $\sigma$ for forward shift.
We first factor $M$ over $\Q[z]$. The same factorization will separate
the recurrence part of an infinite execution in Appendix~\ref{sec:infinite}.

\begin{lemma}[A polynomial row basis]\label{lem:rowbasis}
For an integral $s\times n$ pencil $M$ of generic rank $r$ one can compute matrices
\[
 E=UM,\qquad M=VE,\qquad
 E\in\Z[z]^{r\times n},\quad U\in\Z[z]^{r\times s},
 \quad V\in\Q[z]^{s\times r},
\]
where $E$ has independent rows over $\Q(z)$, $\deg E,\deg V\le1$ and $\deg U\le n$. The computation is polynomial time. Coefficients have polynomial bit length and $O_n(L)$ bits for fixed $n$.
\end{lemma}
\begin{proof}
Let $W_d$ be the constant rows $fM$ attainable with $\deg f\le d$.
Splitting off $f(0)$ gives
\[
 W_{-1}=0,\qquad W_d=\{aA:a\in\Q^{1\times s},\ aB\in W_{d-1}\}.
\]
These nested spaces stabilize by $d=n$ since equality persists. Begin
$E$ with a basis of $W_n$ and append rows of $M$ whose slopes form a
basis of the row space of $B$ modulo $W_n$. Independence of the leading
vectors implies polynomial row independence. Subtracting combinations
of the appended rows and $z$ times constant rows cancels each original
slope, leaving a constant in $W_n$. This gives $V$ and also $UV=I$.

For $U$ solve directly for degree-$n$ multipliers annihilating all
positive powers of $fM$. There are at most $n(n+1)$ equations. Clearing
a pivot determinant gives integral nullspace generators with at most
$n(n+1)+1$ entries each. Select independent constant images and solve
for $V$ in dimension at most $n$. Minor bounds give both bit estimates.
\end{proof}

\begin{lemma}[Finite integer lifting]\label{lem:modulus}
Let $P_0=I_s-VU$ for the matrices of Lemma~\ref{lem:rowbasis}. Choose any nonzero maximal minor of $E$ and let $C$ be the positive gcd of its coefficients. For rank zero take $C=1$. Suppose an infinite word $b_j\in\Z^s$ satisfies
\begin{equation}\label{eq:res}
 P_0(\sigma)b=0,\qquad
 A r_j+B r_{j+1}\equiv b_j\pmod C\quad(j\ge0)
\end{equation}
for some sequence of residues $r_j\in(\Z/C\Z)^n$. Then for each $\ell$ there are integer $x_0,\ldots,x_\ell$ with $Ax_j+Bx_{j+1}=b_j$ for $0\le j<\ell$. Conversely any finite integer realization satisfies the residue tests and every identity whose window fits. The modulus has polynomial bit length and $O_n(L)$ bits in fixed dimension.
\end{lemma}
\begin{proof}
Necessity follows from $P_0M=0$. The determinant bound gives the size of
$C$, and at rank zero $b=0$. Otherwise write $\det E_I=Cp$ for the
chosen column set $I$. The primitive polynomial $p$ maps integer inputs
onto every finite output block under $\sigma$. Indeed its first $a$
shifts $p,zp,\ldots,z^{a-1}p$ remain independent modulo every prime,
so the image has index one by Smith normal form.

Lift residues arbitrarily to $\widehat r$ and put
$d=(b-M(\sigma)\widehat r)/C$. This word is integral and $d=VU d$,
with polynomial operators evaluated at $\sigma$. Choose integral $w$
with $p w=Ud$ through time $\ell$, and set
$y_I=\operatorname{adj}(E_I)w$, $y_{\bar I}=0$. Then $Ey=C Ud$
through $\ell$, so $My=VEy=Cd$ through $\ell-1$ since $\deg V\le1$.
Thus $\widehat r+y$ realizes the requested prefix.
\end{proof}

\begin{proof}[Upper bound in Theorem~\ref{thm:inttime}]
For $J=\varnothing$, Lemma~\ref{lem:slacks}(b) gives every length.
Otherwise take the alphabet
$\mathcal B=(c+[0,U_0]^s)\cap\Z^s\cap\im[\,A\ B\,]$.
At most $2n$ coordinate projections distinguish points in that image,
so $|\mathcal B|\le(U_0+1)^{2n}$. With $a=n+1\ge\deg P_0$ take vertices
\[
 (r_j,b_j,\ldots,b_{j+a-1})\in(\Z/C\Z)^n\times\mathcal B^a,
 \qquad S=C^n(U_0+1)^{2na}.
\]
An edge shifts the window, guesses the new letter and residue, and
checks~\eqref{eq:res} at $j$. A path of length $2D_0+a+S$ gives after
trimming $S+1$ vertices, hence a cycle. Conversely repeat a cycle,
lift any finite prefix by Lemma~\ref{lem:modulus} and restore omitted
rows by Lemma~\ref{lem:slacks}. This proves the cutoff. A vertex and a
counter to $S$ use polynomial space, even with a larger effective
upper bound on $U_0$. Guess a nonempty return walk and use
$\mathsf{NPSPACE}=\PSPACE$ and closure under complement.
\end{proof}

For example $2x+2x'=1$ fails modulo two. Conversely $4x'-x=1$
lifts backwards to every finite length but all real orbits converge
to $1/3$. A cycle need not give one infinite integer execution.

\begin{proof}[Hardness in Theorem~\ref{thm:inttime}]
Use the bounded simulation of~\cite[Theorem~4]{cycles}. Fix a deterministic
polynomial-space decider for a $\PSPACE$-complete language. Encode the
two sides of the tape in base $b$ with blank zero, nearest digit lowest,
$0\le L,R<b^s$ for a sufficient polynomial space bound $s$. Retain control
$q$, scanned digit $a$ and a counter $0\le h\le H=1+|Q|b^{2s+1}$. Each
ordinary step requires positive count and decrements it. Acceptance resets
to the full input configuration with count $H$. Rejection has no successor.

Impose the boxes, divisions and selector encoding at both endpoints.
Use $L=bL_0+\ell$, $R=bR_0+r$, $L_0,R_0\ge0$ and digits in $[0,b-1]$. A right move writing $c$ uses
$L'=bL+c$, $R'=R_0$, $a'=r$, and a left move is symmetric. A stationary
move keeps both sides and sets $a'=c$. Encode $(q,a,\ell,r)$ by one selector per possible
tuple, each in $[0,1]$, summing to one and reproducing the tuple by
weighted sum. For each instruction row $f\le0$ impose
$f\le B_f(1-\delta)$ with its source selector $\delta$ and a box bound
$B_f$ on violations. Use an inconsistent active row for rejection and
replace strict integral bounds by weak ones. Integer selectors and
quotients are unique, so the fixed-size system is bounded and deterministic
on integers with polynomial-bit data.

An infinite path must reset and thereafter simulate the actual computation.
Conversely acceptance repeats since a halting computation cannot repeat
a configuration and $H$ suffices. On a finite graph this is unbounded
runtime. Complementing gives the claim.
\end{proof}

\section{Sharp bounds and the joint spectrum}\label{sec:sharp}
\begin{theorem}\label{thm:sharp}
For rational $a\ge1$, $b\ge0$, consider
\begin{equation}\label{eq:pairs}
 y\ge1,\quad 0\le x\le by,\qquad (x',y')=(ax-y,ay).
\end{equation}
Over either field $D=\lfloor(a-1)b\rfloor+1$ and $T=\lfloor ab\rfloor+1$.
For $a=2$, $b=M$ a positive integer, all three domains have
$(D,T)=(M+1,2M+1)$.
\end{theorem}
\begin{proof}
Each step subtracts $1/a$ from $x/y$. Starting at $(b,1)$ is optimal,
including the last step with legal source. The displacement update uses
$g=a-1$ in place of $a$. For $g>0$ the $k$ homogeneous sources
of~\eqref{eq:disp} have ratios $x/y-j/g$, $1\le j\le k$, feasible
exactly when $k\le gb$. For $g=0$ even the first displacement $(-y,0)$
fails. At $(a,b)=(2,M)$ the optimal path is integral and the graph is
integral since the guard is the segment with endpoints $(0,1),(M,1)$
plus the cone on those points. Apply integer-hull transfer.

An explicit optimal tuple is
\[
             f_j=(M+1)x-M(M+1-j)y,\qquad 1\le j\le M+1.
\]
The last entry is nonnegative. The first nonnegative entry and every earlier entry are at most $My$, since adjacent entries differ by $My$ and $f_1\le My$. Hence each of their differences is $(M+1)y-f_j\ge y\ge1$.
\end{proof}

\paragraph{Dual witnesses of minimum degree.}
Write $g=1$ for~\eqref{eq:rank} and $g=2$ for~\eqref{eq:time}. Put $N=gM+1$. In the order $x\ge0,\ My-x\ge0,\ y\ge1$ let the guard multipliers be $L_x,U_x,V_y$. Use signed multipliers $D_x,D_y$ for $x'-2x+y=0,\ y'-2y=0$. The two kernel equations are
\[
 L_x-U_x+(z-g)D_x=0,\qquad
 MU_x+V_y+D_x+(z-g)D_y=0 .
\]
They have the solution
\begin{align*}
 L_x&=(z/g)^N,\quad U_x=1,\quad V_y=1/g,\\
 D_x&=-\sum_{j=0}^{N-1}\frac{z^j}{g^{j+1}},\qquad
 D_y=\sum_{j=0}^{N-2}\frac{(N-1-j)z^j}{g^{j+2}} .
\end{align*}
Both identities telescope, using $M+1/g=N/g$. Assign $-D_x$ to the negative $x$-row and $D_y$ to the positive $y$-row. In each case the objective value is $1/g>0$ and the witness has
degree $N=gM+1$. This is the minimum possible degree by
Theorem~\ref{thm:sharp} and Proposition~\ref{prop:path}.
Positive rescaling can increase the objective value arbitrarily.

Taking $M=2^k$ and adjoining fixed zero coordinates gives the lower
bounds of Theorem~\ref{thm:results} in every fixed dimension $n\ge2$.

Write $\overline{\N}_+=\{1,2,\ldots\}\cup\{\infty\}$. We require the transition relation to be nonempty in the domain under consideration. The convention for a loop with no edges is irrelevant to this classification.

\begin{theorem}[Joint spectrum]\label{thm:pairs}
The possible pairs $(D,T)$ are exactly
\[
\begin{array}{ll}
 \{(d,t)\in\overline{\N}_+^2:d\le t\} & \text{over $\Q$ and $\R$},\\[2pt]
 \overline{\N}_+^2 & \text{over $\Z$}.
\end{array}
\]
Every finite pair over the fields is realized by a deterministic linear update in two variables. Every integer pair has a deterministic integer affine realization with an integral transition polyhedron in at most four variables. The encoding length is $O(1+\log(d+1)+\log(t+1))$, omitting infinite parameters.
\end{theorem}

\begin{proof}
Over either field a runtime witness $Y(z)$ gives the depth witness
$Y(1+z)$ by the binomial theorem and~\eqref{eq:rank}--\eqref{eq:time}.
For $1\le d\le t<\infty$, take $b=t-d+1/2$, $a=1+(d-1)/b$ in
Theorem~\ref{thm:sharp}.

\smallskip\noindent\emph{Finite depth.}
Depth one uses $x'=x-1$, $x\ge1$, adding $x\le t$ for finite $t$.
For $d\ge2$ put $M=d-2$ and take
\begin{equation}\label{eq:slack}
 y\ge1,\quad s\ge0,\quad 0\le x\le My+Ks,\qquad
 (x',y',s')=(2x-y,2y,s).
\end{equation}
Use $K=1$ for $t=\infty$. For finite integer runtime $t$ take $K=t+1$
and append
\begin{equation}\label{eq:timer}
                   0\le u\le (t-1)Ks,\qquad u'=u+Ks-1 .
\end{equation}
In both cases the first displacement loses $s$. A chain of parameter
$k\ge1$ requires $0\le x-jy\le My$ for $1\le j\le k$, so $k\le M+1$.
Equality holds at $(M+1,1,1/K)$ with $u=0$ if present, since its timer
displacement stays zero. The guard is integral. Indeed split $x$ into
contributions from $[0,M]$, $[0,M(y-1)]$ and $[0,Ks]$. The first gives
the base segment at $y=1,s=0$, the second its two rays, and the last
gives rays at $s=1$ with $x$ and optional $u$ independently at interval
endpoints. All generators and the update are integral. Thus even the
fractional chain proves $D_\Z=d$ by transfer.

Starting at $(L,1,L2^L)$ gives $x_j=2^j(L-j/2)$, $y_j=2^j$,
legal through $j=L-1$. With a timer take $L=t,u=0$. For integral $s=0$
the timer allows one step, while for $s\ge1$ it allows at most
$1+\lfloor(t-1)Ks/(Ks-1)\rfloor=t$, attained from zero.

\smallskip\noindent\emph{Infinite depth.}
For finite integer runtime $t$, use
\[
 0\le u\le t-1,\quad 0\le v\le1,\qquad
 (u',v')=(u+2v-1,v).
\]
At integer sources $v=0,1$ the motion is by $-1,+1$ respectively, giving $T=t$. Even the first component of a ranking would need its $u$-coefficient to be both at least one and at most minus one. The box and its graph are integral. Finally the identity loop realizes $(\infty,\infty)$ on every domain.
\end{proof}
For instance $d=100,t=1$ forces $u=0$ and $u'=2s-1\ne0$ on integer
edges, yet $s=1/2$ in the hull preserves all $99$ homogeneous sources.

\begin{corollary}[One variable]\label{cor:dimone}
In one state variable a nonempty loop has $D=1$ or $D=\infty$ in all three domains. Thus two is the minimum dimension needed for any finite depth greater than one.
\end{corollary}
\begin{proof}
Pass to the integer hull when appropriate. A fixed point rules out any ranking. Otherwise the displacements of a convex relation have one strict sign, say positive after reflection. Every recession displacement is then nonnegative. If the chain for depth one exists, its homogeneous edge is $(y_0,y_1)$ with $y_0>0$, $y_1\ge0$. Multiplying this edge successively by powers of $y_1/y_0$ extends the chain indefinitely, including the case $y_1=0$. Otherwise depth one suffices. The family in Theorem~\ref{thm:sharp} realizes every larger finite depth.
\end{proof}

\section{Separating termination, depth and runtime}\label{sec:gaps}

Theorem~\ref{thm:termination} classifies termination on each
domain separately. We now ask how the three answers can differ on
one input, and where constant runtime and finite ranking depth fit
among them.

\subsection{Five properties}\label{sec:distinguish}
For closed relations put $D=D_\Q=D_\R$, $T=T_\Q=T_\R$. Let
$\mathcal C_1,\ldots,\mathcal C_5$ mean, in order, constant runtime,
finite depth, real termination, rational termination and termination
on every fixed grid. The last property excludes a common-grid run.

\begin{theorem}[Strict inclusions and differences]\label{thm:gaps}
For free initial states,
\[
     \mathcal C_1\subsetneq\mathcal C_2\subsetneq\mathcal C_3
       \subsetneq\mathcal C_4\subsetneq\mathcal C_5 .
\]
Membership in each class is $\coNP$-complete. For every
$1\le i<j\le5$ the difference $\mathcal C_j\setminus\mathcal C_i$
is $\DP$-complete under polynomial-time many-one reductions.
In particular, deciding termination together with the absence of a
finite-depth \MPR{} is $\DP$-complete over either field.
\end{theorem}

\begin{lemma}[Combining two loops]\label{lem:combine}
There are two polynomial-size constructions on closed rational
relations $P_1,P_2$. For each of the five properties, the synchronous
product $P_1\times P_2$ has the property exactly when at least
one factor does. The second construction
$P_1\oplus P_2$ has the property exactly when both factors do.
\end{lemma}
\begin{proof}
A product combines paths or displacement chains of equal length, and
combines infinite runs using a common multiple for grids. Projection
gives the converse. For $\oplus$ use
\begin{equation}\label{eq:frozensum}
  h_i'=h_i\ge0,\quad h_1+h_2=1,\qquad
  A_i x_i+B_i x_i'\ge h_i c_i\quad(i=1,2).
\end{equation}
Each factor embeds at unit scale with the other block zero. Conversely
a positive scale stays fixed. Dividing its block by that scale projects
a path, taking $G_q$ to $G_p$ for scale $p/q$. It projects a displacement
chain too, since all scale displacements vanish. Apply Proposition~\ref{prop:path}.
\end{proof}

\begin{proof}[Proof of Theorem~\ref{thm:gaps}]
The first inclusion follows from Theorem~\ref{thm:pairs} for nonempty
relations and from $(D,T)=(1,0)$ otherwise. An infinite run
would make the first component permanently negative and then do the
same to each subsequent component. The remaining inclusions follow by
restriction. Here $S_i$ witnesses $\mathcal C_{i+1}\setminus\mathcal C_i$.
\begin{enumerate}[label=$S_{\arabic*}$.,leftmargin=2.6em]
\item $x\ge1$, $x'=x-1$ has depth one and unbounded lengths.
\item $x\ge y\ge1$, $(x',y')=(2x,3y)$~\cite[Example~4.2]{termSurvey} decreases $x/y$
by a factor $2/3$. From $(2^d,1)$ the homogeneous displacement sources
$(2^d,2^j)$, $1\le j\le d$, all satisfy $u\ge v\ge0$.
\item $x\ge1$, $(x',y')=(y,7x-2y)$~\cite{denom} admits
$x_j=\alpha^j$, $\alpha=-1+2\sqrt2$. In any solution a nonzero term
in $(-1-2\sqrt2)^j$ dominates and violates the guard on one parity.
Without it $y_0=\alpha x_0$ precludes rational data.
\item $x\ge1$, $2x'=3x$ runs from one. On a grid $2^j$ must divide
$qx_0$ for every $j$, impossible.
\end{enumerate}
The class bounds follow from Theorems~\ref{thm:upper}, \ref{thm:lower}
and~\ref{thm:infrun}. A difference is in $\DP$ by definition~\cite{py}.
For hardness write $L_A$ for the ordinary relation in
Proposition~\ref{prop:gap-hardness} on instance $A$. It lies in all classes on no
instances and none on yes instances. Thus by Lemma~\ref{lem:combine},
\[
 (L_A\times S_i)\oplus L_B\in\mathcal C_j\setminus\mathcal C_i
 \quad\Longleftrightarrow\quad A\text{ is yes and }B\text{ is no}.
\]
This pair problem is $\DP$-complete by reducing the two $\NP$
predicates separately to \textsc{Subset Sum}.
\end{proof}

\begin{corollary}[A termination promise]\label{cor:promiserank}
For each $K\in\{\Q,\R,\Z\}$, deciding $D_K<\infty$ remains
$\coNP$-complete on inputs promised to terminate over $\R$ and
to have $T_\Z=\infty$.
\end{corollary}
\begin{proof}
Use $(L_A\times S_2)\oplus S_1$. It always terminates over $\R$,
and the embedded countdown gives arbitrarily long integer paths.
For a no instance it has a field tuple, hence an integer tuple.
For a yes instance the field lower bound follows from
Lemma~\ref{lem:combine}. For the integer lower bound, $L_A$ has an
infinite integer run, and $S_2$ has an integral transition polyhedron.
Indeed its guard is $(1,1)$ plus the cone generated by $(1,0),(1,1)$,
and the update is integral. Neither integer hull has a field tuple.
The integer hull of the product is the product of the integer hulls,
by multiplying weights in convex combinations. It therefore has no
field tuple by Lemma~\ref{lem:combine}. Integer-hull transfer rules
out an integer tuple on this product, which embeds in the output at
unit scale.
\end{proof}

\subsection{What a single denominator preserves}\label{sec:smallgrid}
Write $D_{G_q},T_{G_q}$ for the two quantities restricted to states
in $G_q^n$. The distinction between ranking and infinite execution
already appears in $S_4$. Every fixed grid terminates, although
there is a rational infinite execution. For ranking, one suitable
grid suffices to retain the entire depth.

\begin{theorem}[A short denominator for ranking]\label{thm:smallgrid}
There is a positive integer $q$ of polynomial bit length such that
for every positive multiple $q'$ of $q$,
\[
       D_{G_{q'}}=D_\Q,\qquad
       T_{G_{q'}}<\infty\ \Longleftrightarrow\ T_\Q<\infty .
\]
The depth equality includes infinite depth. Exact equality of
\emph{finite} runtimes can require exponentially many denominator bits
even for two variables and one affine update.
\end{theorem}
\begin{proof}
Both quantities are monotone under grid inclusion. For nonempty $P$ take
the at most $2n+1$ generators of Lemma~\ref{lem:small} and clear their
denominators by $q_D$. Ray interpolation puts their hull plus $\rec P$
inside the grid hull. Scaling and integer-hull transfer therefore preserve
the depth, even when infinite.

Suppose $T_\Q=\infty$. For nonempty $J$ trim long paths by
Lemma~\ref{lem:slacks}. The bounded letters $b_j=Ax_j+Bx_{j+1}$ on $J$
satisfy $P_0(\sigma)b=0$ wherever the window fits. Average and pass to
a convergent subsequence. Each fixed shift changes only bounded end
terms divided by the length, so the limit satisfies $b\ge c$, $P_0(1)b=0$.
This LP has a polynomial-bit rational solution by Lemma~\ref{lem:rowbasis}.
Multiply a denominator by $C$ to get $q_T$. The constant word $q_T b$
with zero residues passes~\eqref{eq:res}. Lift each prefix and restore
all rows for right side $q_T c$ by Lemmas~\ref{lem:modulus}
and~\ref{lem:slacks}, then divide by $q_T$. Empty $J$ needs only the
restoration step. Take $q=q_D q_T$, using one for unused factors.

Finally let $N=2^k$ and consider
\[
  1\le t\le N,\qquad 0\le x\le1,\qquad x\ge t-N+1,
               \qquad (t',x')=(t-1,x/2).
\]
The rational maximum is $N$, attained from $(N,1)$. Any path of
that length must start there and end with $x_N=2^{-N}$.
It exists on $G_q$ exactly when $2^N\mid q$. The input has
$O(k)$ bits, and such a $q$ needs at least $2^k+1$ bits.
\end{proof}

\subsection{The first integer grid}\label{sec:scaleone}
Unlike a single grid chosen for the depth witness, a prescribed
grid may exclude every infinite execution. At $q=1$ this issue
survives even after the ranking and runtime questions have been
answered.

\begin{proposition}[Isolation with no finite ranking]\label{prop:isolate}
There is a polynomial-time transformation preserving integer
nontermination whose output satisfies $D_\Z=T_\Z=\infty$ and has
a constant run on every $G_q$ for $q\ge2$.
There is also a boundedness-preserving version with the same
properties except for the requirement $T_\Z=\infty$.
\end{proposition}
\begin{proof}
We strengthen the scale isolation in~\cite[Proposition~1]{escape}.
Use four new state coordinates $t,v,w,u$ and impose
\begin{align*}
 &0\le t=t'\le1,\qquad 0\le v=v',\qquad 0\le w=w',
           \qquad v+w\le1-t,\\
 &Ax+Bx'\ge t c,\qquad 4u'=u+4(1-t-2v-3w).
\end{align*}
At integer scale $t=1$ gives the original loop, which can be lifted
with $u=0$. For $t=0$ the constant $r=1-2v-3w$ is one of
$1,-1,-2$. Every infinite $u$-orbit would converge to $4r/3$,
which is incompatible with integrality. Yet arbitrarily long integer
paths exist at $t=0$ with $x=0$, by taking $v=w=0$, setting the last
$u$ to zero and solving backwards. The two edges at $x=x'=0$,
$t=w=u=0$, $v=0$ or $1$, have opposite unit $u$ displacements
and no other change. No first component can decrease on both.

For every $q\ge2$ choose $p,s\ge0$ integral with $2p+3s=q$
(use $s=0$ or $1$ according to parity). A constant run is given by
$t=u=0$, $x=0$, $v=p/q$, $w=s/q$. For the bounded version add
the source condition $u=0$. Both opposite edges remain, as do
all required infinite runs. If $P$ is nonempty and bounded its
recession cone is zero, so the new relation is bounded. Replace
an empty input first by a bounded singleton transition with no
integer edge. With bounded nonempty $P$, the branch $t=0$ forces
$x=x'=0$ and hence preserves uniqueness of integer successors.
\end{proof}

\begin{corollary}\label{cor:boundedgap}
On bounded transition polyhedra, integer termination without a
finite-depth integer \MPR{} is $\PSPACE$-complete, even with a
fixed number of variables and rows and at most one integer successor
per source.
\end{corollary}
\begin{proof}
For a bounded integer graph, termination is equivalent to finite
runtime. Theorems~\ref{thm:integer} and~\ref{thm:inttime} give
membership. Apply the bounded transformation of
Proposition~\ref{prop:isolate} to the bounded deterministic instances
in the hardness proof of Theorem~\ref{thm:inttime}.
\end{proof}

\section{Binary thresholds for depth and runtime}\label{sec:binary}
Here $k\ge1$ is binary. Unrolling $k+1$ edges or~\eqref{eq:disp} takes
exponential time including LP. For integer depth first enumerate the
integer points in the box of Lemma~\ref{lem:small} and the recession
generators. Each list has size $2^{\poly(L)}$ and small entries.
Enumerating subsets of size at most $2n+1$ of the homogenized generators
gives facets in the span and its equations within the same time bound.
Treat an empty hull separately. This proves the upper bounds below.

\begin{theorem}[Binary thresholds]\label{thm:binary}
Over $\Q$ and $\R$, deciding $T\le k$ is $\EXPTIME$-complete. Over $\Q$, $\R$ and $\Z$, deciding $D\le k$ is $\EXPTIME$-complete. Hardness holds with a fixed number of inequalities and at most nine state variables for runtime or ten for depth. In each case the quantity being tested is promised to be either $k$ or $k+1$. The runtime instances are bounded polyhedra with a one-component ranking.
\end{theorem}

\subsection{A fixed map and a repeated relation}
For the simulation use a fixed map on the nonnegative orthant
\begin{equation}\label{eq:bell}
 F_i(v)=\max_{a\in\mathcal A_i} a^\top v,\qquad
 a\in\Q^r_{\ge0},\quad \ones^\top a\le1,
\end{equation}
with finite nonempty row sets. It preserves the unit cube.
\begin{lemma}[Fixed iteration]\label{lem:fixed}
For one fixed map~\eqref{eq:bell} with $r=4$ and one fixed rational probability vector $\mu$, the following question is $\EXPTIME$-hard. Given $v\in[0,1]^4\cap\Q^4$ and a binary integer $H\ge2$, is
\begin{equation}\label{eq:power}
              (F^H(v))_2 > \mu^\top F^H(v)
\end{equation}
true? Coordinates here are numbered $0,1,2,3$.
\end{lemma}
\begin{proof}
Fix a one-tape deterministic decider for an $\EXPTIME$-complete language
with absorbing halting states and time bound $H=2^{p(|w|)}$ for a fixed
polynomial $p$. We encode one step by affine operations, minima and
maxima~\cite{moore,kcg}. A left stack holds the tape left of the head,
nearest first. A right stack starts with the scanned symbol marked by
the control. Use digits $1,\ldots,m_0$, accepting marks largest, and
code each stack by $\sum_i d_i B^{-i}$ for $B>m_0+1$, starting at $i=1$.
Write $(l,r)$ for the codes. For the least accepting digit $d_*$,
acceptance is $r>\tau$ with fixed rational
\[
 (d_*-1+\theta)/B<\tau<d_*/B,\qquad \theta=m_0/(B-1)<1 .
\]
Let $a$ be the base-$B$ integer for the desired $j$-digit prefix,
padding an exhausted stack with zeros. A match gives
$u=B^jx-a\in[0,\theta]$.
Its indicator on valid codes is
$\max(0,\min(1,1+u/(1-\theta),(1-u)/(1-\theta)))$ by the gaps.
One left digit and two right digits determine the branch. Push and pop
are $(d+x)/B$ and $Bx-d$ with empty pop returning blank and code zero.
Moving right transfers the written symbol to the left stack and marks
the next right symbol. Moving left replaces the old mark by the written
symbol and pushes the marked left pop onto the right. A stationary move
replaces the mark. Clip each affine branch output to $[0,1]$, take its
minimum with both indicators and sum. Exactly one branch contributes.

Homogenize with a copied coordinate $s$ to get $G(l,r,s)$. Each component
is $P_i-Q_i$ for maxima of linear forms. Addition takes pairwise sums,
negation swaps parts and
$\max(P-Q,U-V)=\max(P+V,U+Q)-(Q+V)$.
Put $R_0=\sum_iQ_i$ and $R_i=P_i+\sum_{j\ne i}Q_j$.
Evaluate the four maxima on $\pi y=(y_i-y_0)_{i=1}^3$. Add one common
linear form in $y$ making every coefficient nonnegative, then divide by
an integer $C\ge1$ bounding all row sums. Thus $\pi F=C^{-1}G\pi$.
With $v=(0,l_w,r_w,1)$ and $\mu=(1-\tau,0,0,\tau)$ homogeneity gives
\begin{equation}\label{eq:signal}
 g_j=(F^j(v))_2-\mu^\top F^j(v)=C^{-j}(r_j-\tau).
\end{equation}
Only the linear-bit input codes and binary $H$ vary. This proves the
reduction. With a continuing output state in place of acceptance the same
construction gives $g_j\ge\delta C^{-j}$ at outputs and
$g_j\le-\delta C^{-j}$ otherwise, for a fixed rational $\delta>0$ from
the two gaps around $\tau$.
\end{proof}

\paragraph{Two simultaneous bounds.}
Use coordinates $(x,m)$ with $0\le x\le h\ones$, $m\ge0$,
$\ones^\top m\le h$ at both ends, for any fixed scale $h\ge0$. Define
$Q_h$ by these boxes and
\begin{align}
 x'_i &\ge a^\top x &&(a\in\mathcal A_i), \notag\\
 w_{ia}&\ge0,\qquad \sum_{a\in\mathcal A_i} w_{ia}=m_i,\qquad
 m'=\sum_{i,a} w_{ia}a . \label{eq:mass}
\end{align}
Project out the local weights once, since the rows are fixed. For
$x_0\ge hv$, $m_0=h\nu$ with $\nu$ a probability vector, we have
\begin{equation}\label{eq:sandwich}
 x_j\ge hF^j(v),\qquad m_j^\top v\le h\nu^\top F^j(v).
\end{equation}
Indeed $F$ is monotone and $(m')^\top z\le m^\top F(z)$ for $z\ge0$.
Both bounds are attained together. Take exact iterates from $hv$ and
at time $i<j$ route each row's mass to a maximizer at $F^{j-i-1}(v)$.
Row sums preserve the boxes and rational data give rational paths.

\begin{lemma}[A path of prescribed length]\label{lem:flow}
For $F,v,\mu,H$ as in Lemma~\ref{lem:fixed}, a bounded rational transition polyhedron $P_H$ in $2r+1$ state variables has $T=H-1$ if~\eqref{eq:power} holds and $T=H$ otherwise, over either field.
\end{lemma}
\begin{proof}
Use $Q_1$ with $t'=t+1$. At both endpoints impose $0\le t\le H$ and
\begin{equation}\label{eq:clock}
 x\ge v-t\ones,\quad m\ge\mu-t\ones,\quad
 x_2\le m^\top v+H-t.
\end{equation}
An $H$-edge path forces $t_0=0$, $x_0\ge v$ and $m_0=\mu$.
By~\eqref{eq:sandwich} the final comparison is possible exactly when
$(F^H(v))_2\le\mu^\top F^H(v)$. At earlier integer times it is automatic,
so $H-1$ edges always exist. The clock gives the ranking $H-t$.
\end{proof}

\begin{proof}[Completion of Theorem~\ref{thm:binary}]
Take $k=H-1$. For depth homogenize any nonempty ordinary relation
$Ax+By\ge c$ to $Ax+By\ge ch$, $h'=h\ge0$. Paths starting at scale
at least one correspond in length by division and unit embedding.
Lemma~\ref{lem:cone} gives exactly this runtime as depth, adding one
coordinate to the nine above.
\end{proof}

\subsection{Binary runtime over the integers}\label{sec:tiling}
\paragraph{Enforcing a row at a chosen time.}
For $N+1$ consecutive constrained states use
\begin{equation}\label{eq:quadraticclock}
 h'=h\ge1,\qquad p'=p+h,\qquad q'=q+2p+h,\qquad
 0\le p\le Nh,\quad 0\le q\le Np .
\end{equation}
The bounds force $p_0=q_0=0$, hence $(p_j,q_j)=(jh,j^2h)$. To require
a data row $L\le0$ at time $e$ impose $L\le q-2ep+e^2h$ throughout.
The tolerance is $(j-e)^2 h$. For any finite data path independent of
$h$ meeting the designated tests, one large integer $h$ absorbs all
off-time violations. This works also over the fields.

\begin{theorem}\label{thm:tiling}
Over $\Z$, deciding $T\le k$ for binary $k$ is $\coNEXP$-complete, even with a fixed number of variables and inequalities. Hardness holds for loops with a one-component ranking and the promise $T\in\{k,k+1\}$.
\end{theorem}
\begin{proof}
For membership unroll $k+1$ edges and use $\NP$ feasibility of integer
systems~\cite{pap} in the expanded size. For hardness use the fixed
$\NEXP$-complete square tiling system of~\cite[Theorem~2.2]{gi} with a
designated tile at the four corners. Only the side $W\ge2$ varies.
Put $N=W^2$, $k=N-1$ and number the fixed tile types $0,\ldots,b-1$.
Use $0\le t\le N$, $t'=t+1$ and~\eqref{eq:quadraticclock} with bounds
at both ends. Read two nonnegative integer registers by
\begin{equation}\label{eq:words}
                  A=bA'+d,\qquad C=bC'+e .
\end{equation}
The digits denote the current tile and the one below, respectively.
We order vertical pairs from top to bottom, transposing a bottom-to-top
rule table if necessary. With $z'=z$
impose at both ends
\begin{equation}\label{eq:pin}
        |C-z|\le p,\qquad |A-z|\le q-2Wp+W^2h .
\end{equation}
On a full path this gives $C_0=z=A_W$, with no extra restriction for
large $h$. Uniqueness of remainders implies $e_j=d_{W+j}$ for $j<N-W$.

At sources use unit vectors $u,v$ (integer boxes $[0,1]^b$ and unit sums)
for $d=\sum_i i u_i$, $e=\sum_i i v_i$. Set $t=Wr+c$, $0\le r,c<W$.
For $a=r,c$ define binary first and last flags by
\[
 1-f_a\le a\le(W-1)(1-f_a),\qquad
 (W-1)l_a\le a\le W-2+l_a.
\]
For every forbidden horizontal pair $(i,j)$ and every forbidden vertical pair $(i,j)$, respectively, impose
\[
        u_i+u'_j\le1+l_c,\qquad u_i+v_j\le1+l_r .
\]
For the required corner type $i_*$ impose
$u_{i_*}\ge f_r+l_r+f_c+l_c-1$.
Thus row boundaries and the last row disable the appropriate tests.
At the final target only the local tile choices are relaxed. Among
the local tile variables only $u'$ is needed, with its box constraint.
The clock bounds, the register updates~\eqref{eq:words} on the last edge
and the endpoint conditions~\eqref{eq:pin} all remain in force.
A full path therefore gives a tiling. Conversely encode the tiling
in $A_0=\sum_{j<N}b^j d_j$ and
$C_0=\lfloor A_0/b^W\rfloor$, use successive quotients and choose $h$
as above. The large powers reside only in states.

To ensure $N-1$ edges add a fixed integer $\delta'=\delta\in[0,1]$,
$t\ge\delta$. Relax only the local digit choices (unit sums), position
equation, flag and tile tests by adding $(4N+4)\delta$ to each right
side in $\le$ form, splitting equalities. Keep all boxes, clocks
and~\eqref{eq:words}--\eqref{eq:pin}. A full path forces $\delta=0$.
Otherwise choose $\delta=1$, $t=1,\ldots,N$, $h=1$, $p_0=q_0=0$
and all data zero. This gives $N-1$ edges. The function $N-t$ ranks
every edge. All coefficients have $O(\log W)$ bits and the system
size in rows and variables is fixed. Complementation proves hardness.
\end{proof}

\begin{corollary}[Bounded transition polyhedra]\label{cor:bounded}
On bounded rational transition polyhedra, deciding $T_{\Z}\le k$ for binary $k$ is $\PSPACE$-complete, even in fixed dimension.
\end{corollary}
\begin{proof}
Vertex bounds put all integer endpoints in a computable box with
polynomial-bit coordinates. Guess $k+1$ steps storing two states and
a counter, then complement in polynomial space. Conversely let $S$ be
the number of integer points of that box, computable in binary in polynomial
time. A path of $S+1$ edges repeats a state, hence $T_\Z\le S$ exactly
when runtime is finite. Use $k=S$ on the bounded hard instances of
Theorem~\ref{thm:inttime}.
\end{proof}

\section{Binary thresholds for deterministic affine loops}\label{sec:det}

In this section the loop has a guard $Gx\ge b$ and a single update $x'=Fx+u$.
Initial states are free and $K\in\{\Q,\R\}$. Let $\mathcal T$ and $\mathcal D$ denote
the decisions $T_K\le k$ and $D_K\le k$, respectively, with $k\ge1$ in binary.
\paragraph{A common size bound.}
Write $r=n+1$, $M=\left(\begin{smallmatrix}F&u\\0&1\end{smallmatrix}\right)$
and $W=[G\ {-b}]$. Multiply $M,W$ by positive integers to obtain
integral $\bar M,\bar W$ with absolute row sums bounded by a
polynomial-bit integer $B\ge2$.
For $0\le j\le k$ and guard row $i$ set
\begin{equation}\label{eq:trows}
 v_{ji}=(\bar M^\top)^j\bar W_i^\top,\qquad
 v_{ji}^\top(x,1)^\top\ge0,\qquad b_*=-e_r .
\end{equation}
These inequalities characterize $k+1$ steps. By Farkas, $\mathcal T$
holds exactly when $b_*$ is a nonnegative combination of the $v_{ji}$.
With $J=r\,r!B^{2r}$ we have the following alternatives.
\begin{itemize}
\item A feasible system has a solution $\|x\|_\infty\le J^k$.
\item Otherwise at most $r$ independent columns represent $b_*$ with
total weight at most $J^k$.
\end{itemize}
Indeed, in the first case retain a basis of the variable columns, setting
the rest to zero without changing attainable left sides. The resulting
pointed system has a vertex. In the second case use a basic nonnegative
solution. In either case Cramer's rule uses a nonzero integer denominator
and numerators at most $r!B^{r(k+1)}$.

\begin{theorem}[Equivalence of thresholds]\label{thm:equiv}
The problems $\mathcal T$ and $\mathcal D$ are polynomial-time many-one
equivalent. The reductions can ensure that the target runtime or depth
belongs to $\{k,k+1\}$. For $\mathcal T$ we can further
require a bounded guard and an entrywise nonnegative linear part with row
sums at most one.
\end{theorem}
\begin{proof}
For $\mathcal D$ put $R=F-I$. By~\eqref{eq:disp} failure is feasibility of
\begin{equation}\label{eq:drows}
 Gx\ge b,\qquad GR^{j-1}(Rx+u)\ge0\quad(1\le j\le k).
\end{equation}
This is exactly the condition for $k+1$ steps in
\[
 0\le t\le k,\quad |a-1|\le t,\quad Gy\ge ba,\qquad
 (y',a',t')=(Ry+ua,0,t+1).
\]
Indeed $t_0=0$ forces $a_0=1$ and then $a$ vanishes. From $(0,0,1)$
there are always $k$ steps. Conversely the scale construction of
Section~\ref{sec:binary} takes a nonempty runtime instance to depth
with guard $Gx\ge bh$, $h\ge1$ and update $((I+F)x+hu,2h)$.

To ensure the promise even for empty inputs, first normalize any runtime
instance. Split $N=M/B=N^+-N^-$ into positive and negative parts.
Evolve $z^+,z^-\in[0,1]^r$ by
\[
 \binom{(z^+)'}{(z^-)'}=
 \begin{pmatrix}N^+&N^-\\N^-&N^+\end{pmatrix}
 \binom{z^+}{z^-},\qquad z=z^+-z^- .
\]
The matrix is substochastic and $z'=Nz$. Impose $Wz\ge0$ and
\[
 \begin{gathered}
  0\le t\le k,\quad t'=t+1,\quad
  0\le a,d\le1,\quad a'=a,\quad d'=d/J,\\
  d\ge1-t,\qquad |z_{n+1}-a|\le t,\qquad a\ge d-(k-t).
 \end{gathered}
\]
A full path forces $d_0=1$, $z_{0,r}=a\ge J^{-k}$, so dividing $z_0$
by $a$ recovers~\eqref{eq:trows}. Conversely split $J^{-k}(x,1)^\top$
for the small solution above, with $a=J^{-k}$ and $d_0=1$. The boxes
are preserved, $z_{j,r}=aB^{-j}$, and the last comparison is automatic
before time $k$. Starting at $t=1$ with zero data gives $k$ steps.
Only $J$ is encoded. Composing the two reductions now gives both promises.
\end{proof}

\subsection{A single finite Markov orbit}

\begin{theorem}[Finite Markov orbits]\label{thm:orbit}
Both $\mathcal T$ and $\mathcal D$ are polynomial-time many-one equivalent
to the following decision. Given a strictly positive rational doubly
stochastic matrix $P$, a strictly positive rational probability column
$p$, disjoint pairs of coordinate indices, and a binary $N\ge1$, does
\[
       \conv\{p,Pp,\ldots,P^N p\}
\]
contain a distribution whose two coordinates in each specified pair
are equal? In the reduction to this problem, every matrix entry lies
between $1/(2d)$ and $3/(2d)$, where $d$ is the order of $P$.
\end{theorem}
\begin{proof}
Let $H$ take the specified coordinate differences. By strict separation,
the convex hull misses $\ker H$ exactly when some $x$ satisfies
$x^\top H P^j p\ge1$ for every $0\le j\le N$. Introduce a static $x$
and a register $y'=P^\top y$. With $s'=s$, $t'=t+s$, use the guard
\[
        s\ge1,\quad 0\le t\le Ns,\quad
        \|y-H^\top x\|_\infty\le t,\quad y^\top p\ge1.
\]
A path of $N+1$ steps forces $t_0=0$ and hence $y_0=H^\top x$.
Conversely, for a separator choose $s$ large enough for all later
deviations. Thus intersection is equivalent to $T\le N$.

For the converse list for each $j$ the following $m+2$ vectors, with
$m$ guard rows and the notation of~\eqref{eq:trows}.
\begin{equation}\label{eq:orbitlist}
     (v_{j1},1),\ldots,(v_{jm},1),\quad (0,1),\quad (-J^{-j} b_*,-1).
\end{equation}
Zero belongs to their joint convex hull exactly for a yes instance.
The last coordinate forces weight $1/2$ on the last type, so the
remaining columns represent a positive multiple of $b_*$. Conversely
multiply the bounded Farkas weights by $J^{-k}/2$, place half the mass
on the last vector at $j=k$ and the remainder on $(0,1)$.

Realize this list as $OS^a u$ for $0\le a\le(k+1)(m+2)-1$.
Shift $(v_{j1},\ldots,v_{jm},1,J^{-j})$ through $m+2$ blocks (others
zero), starting in the first at $j=0$. On wrap apply $\bar M^\top$ to
each vector and divide the last scalar by $J$. The observation $O$
reads the column of~\eqref{eq:orbitlist} for the active block.
Append the observation to the state by setting
\[
     A=\begin{pmatrix}S&0\\OS&0\end{pmatrix},\qquad w=\binom{u}{Ou}.
\]
Let $d$ be twice the length of $w$. With $\mathbf1$ of length $d$, set
\[
   P=\frac{\ones\ones^\top}{d}
          +\alpha\begin{pmatrix}A&-A\\-A&A\end{pmatrix},\qquad
   p=\frac{\ones}{d}+\beta\binom{w}{-w}.
\]
Take $\alpha^{-1}=2d(1+\max_{i,l}|A_{il}|)$,
$\beta^{-1}=2d(1+\|w\|_\infty)$. The perturbation has zero row and
column sums, and the bounds give strict positivity. Pair only the appended
coordinates across halves. Their differences at time $a$ are
$2\beta(2\alpha)^a OS^a u$. Positive rescaling preserves zero in a
convex hull by inverse rescaling and normalizing the weights. All data
have polynomial size.
\end{proof}

\subsection{An arithmetic criterion for membership in NP}

We use one auxiliary sign question, denoted by $\mathcal A$. Its input is a
square array $U$ of order $r$. Entry $(i,j)$ is supplied by an integer
matrix $M_{ij}$, two integer vectors and a binary exponent $e_{ij}\ge0$, giving
\[
             U_{ij}=a_{ij}^{\top} M_{ij}^{e_{ij}} b_{ij}.
\]
Dimensions may differ across entries. The question is whether $\det U>0$.
Matrix-power positivity~\cite{gow} is already expressible
with $r=1$ by taking direct sums and, for a weak comparison of integers,
adding a constant.

\begin{theorem}[Arithmetic characterization]\label{thm:arith}
There are polynomial-time many-one reductions from both $\mathcal A$
and its complement to each of $\mathcal T$ and $\mathcal D$. Conversely, after guessing
polynomially many bits, one can check either threshold with nonadaptive
queries to $\mathcal A$ in polynomial time. In particular,
\begin{equation}\label{eq:npequiv}
 \mathcal T\in\NP\quad\Longleftrightarrow\quad
 \mathcal D\in\NP\quad\Longleftrightarrow\quad
 \mathcal A\in\NP\cap\coNP .
\end{equation}
Both thresholds are $\NP$-hard and belong to $\NP^{\mathsf{PosSLP}}$.
\end{theorem}

\begin{proof}[Verification]
By Theorem~\ref{thm:equiv} use~\eqref{eq:trows}. Guess at most $r$
columns by time and row, forming $V$, and a square invertible row
restriction $V_I$. Check its determinant, signs of Cramer ratios for
$V_I y=(b_*)_I$, and consistency by bordering this square system with
the right side and each remaining row and requiring zero determinant.
Each entry is a matrix-power value. Both signs, hence zero, are queried
nonadaptively by keeping or negating a row. Repeated squaring and the
integer determinant recurrence below give the $\mathsf{PosSLP}$ upper
bound~\cite{allender}.
\end{proof}

\begin{lemma}[Equations at prescribed times]\label{lem:pintime}
Consider a finite system of linear equalities and weak inequalities in free
unknowns, in which coefficients may be given as $a^\top M^e b$ as above.
In polynomial time one can construct a deterministic affine loop and a
binary $k\ge1$ whose runtime is $k+1$ if the system is feasible and $k$
otherwise.
\end{lemma}
\begin{proof}
Take $k$ to be the maximum of one and the exponents. Keep each unknown $x$
constant along the path. For each occurrence of $(a^\top M^e b)x$, use a
block $y'=My$ and a constant register $v$. Require $y=bx$ at time zero
and $v=a^\top y$ at time $e$. For a constant term use the literal $1$ in place of $x$ in the
time-zero test.
After replacing products by their registers, impose the original rows at
time zero.

Use~\eqref{eq:quadraticclock} with $N=k$ at sources only, applying
its time-specific rows to each requirement. This gives $k+1$ edges
exactly for feasible data. For $k$ sources take $p_j=(j+1/2)h$,
$q_j=(j+1/2)^2h$ and zero data registers. All tolerances are at least
$h/4$, so large $h$ works. No longer path than $k+1$ is possible.
\end{proof}

\begin{proof}[Completion of Theorem~\ref{thm:arith}]
Newton's identities with $z_0=1$ give $z_r=r!\det U$ via
\[
 z_i=\sum_{j=1}^i(-1)^{j-1}\frac{(i-1)!}{(i-j)!}
                    \operatorname{tr}(U^j)z_{i-j}
                  \qquad(1\le i\le r).
\]
For each pair $(i,j)$ set $Z_0=z_{i-j}I$, $Z_{a+1}=U Z_a$ up to $j$
and use $\operatorname{tr}Z_j$ for the trace product. These are polynomially
many linear equations with polynomial-bit factorial ratios. Appending
$z_r\le0$ or $z_r\ge1$ makes infeasibility equivalent to $\det U>0$
or $\det U\le0$, respectively. Apply Lemma~\ref{lem:pintime} and
Theorem~\ref{thm:equiv}. Both signs having $\NP$ certificates suffices
to verify every guessed query answer, giving~\eqref{eq:npequiv}.
Proposition~\ref{prop:det} below supplies hardness.
\end{proof}

\subsection{Signed square roots and spectral restrictions}
Let $S=\sum_{i=1}^m\sigma_i\sqrt{a_i}$ for positive integers $a_i$ and
signs $\sigma_i=\pm1$, $m\ge1$. We combine a norm bound~\cite{ehs}
with matrix-power approximants~\cite{abdp}.

\begin{theorem}[Signed square roots]\label{thm:sqrt}
Strict comparison of a signed sum of square roots and its complement both
reduce to each threshold. For runtime the guard is bounded and the linear
part is nonnegative, diagonalizable over $\R$, with spectrum in $(0,1]$.
For depth the linear part has positive real spectrum. The one-step
promise holds throughout.
\end{theorem}
\begin{proof}
Put $b=2+\max_i a_i$, $u=mb$. For $S\ne0$ the norm in the field
generated by the roots is a nonzero integer with at most $2^m$ factors
of modulus $\le u$, hence $|S|\ge u^{1-2^m}$. Use the polynomial-bit
$k=b(2^m+2)\lceil\log_2(8u)\rceil$. For each $a=a_i$ set
\[
 A_a=\frac{1}{b+a}\begin{pmatrix}b&a\\1&b\end{pmatrix},
 \qquad (P,Q)^\top=A_a^k(0,1)^\top,
 \qquad L_a=P/Q,\quad U_a=aQ/P .
\]
The eigenvalues $(b\pm\sqrt a)/(b+a)$ are distinct in $(0,1]$.
Writing $r=(b-\sqrt a)/(b+\sqrt a)\le1-1/b$ gives
\[
 L_a=\sqrt a\,\frac{1-r^k}{1+r^k},\qquad
 U_a=\sqrt a\,\frac{1+r^k}{1-r^k}.
\]
Thus $0<L_a<\sqrt a<U_a\le b$ by comparison with exponent one.
Use $z_i=L_{a_i}$ on positive terms and $U_{a_i}$ on negative terms.
The signed estimate $S_-=\sum_i\sigma_i z_i$ satisfies
\[
 0\le S-S_-\le4u e^{-k/b},\qquad
 4u e^{-k/b}+2^{-k}\le(4u+1)(8u)^{-(2^m+2)}<u^{1-2^m}.
\]
Thus $S\le0$ implies $S_-\le0$ and $S>0$ implies $S_->2^{-k}$.

Use $t'=t+1$, $0\le t\le k$ and constant $z_i\in[0,b]$. For each $i$
evolve two columns $y,w\in[0,b]^2$ by $A_{a_i}$. Require
$y=(0,1)^\top$, $w=(0,z_i)^\top$ initially and $w_2=y_1$ for $L$
or $w_1=a_i y_2$ for $U$ at time $k$. These fix the ratios.
Allow absolute errors $bt$ initially and $b^2(k-t)$ finally, sufficient
at all other integer times by the boxes and row sums.

With guard $S_-\le0$ a full path exists exactly for $S\le0$.
For the opposite sign use $d'=d/2$, $1-t\le d\le1$, $d\ge0$,
$S_-\ge d-(k-t)$. Now $d_k=2^{-k}$ on a full path and earlier
comparisons hold for a positive sum. In both cases $t=1$ with zero
data gives $k$ steps. The scale reduction shifts eigenvalues by one
and adds eigenvalue two.
\end{proof}

\begin{proposition}\label{prop:det}
For $\mathcal T$ suppose every nonzero eigenvalue of $F$ is a root of
unity. For $\mathcal D$ impose the same condition on $F-I$. Each restricted
problem is $\NP$-complete. Hardness holds when $F$ is a permutation
matrix for runtime, and when $F-I$ is the direct sum of a permutation
matrix and $\left(\begin{smallmatrix}1&1\\0&1\end{smallmatrix}\right)$ for depth.
\end{proposition}
\begin{proof}
Use the original rational matrices. Let $A=M$ for~\eqref{eq:trows}
or $A=F-I$ for~\eqref{eq:drows}, and let $r$ be its order. Clearing
denominators by positive scaling preserves the signs of the rows
but can destroy the root-of-unity condition. Since the eigenvalues
of $A$ are algebraic integers,
$\det(I-zA)\in\Z[z]$. Its reciprocal has integral coefficients, bounded
at degree $j$ by $\binom{j+r-1}{r-1}$ by expanding the $r$ geometric
series. In
\[
 \sum_{j\ge0}A^j z^j=\operatorname{adj}(I-zA)/\det(I-zA)
\]
the numerator has degree $<r$ and polynomial-bit coefficients with a
common polynomial-bit denominator. Thus all reduced entries encountered
by repeated squaring have polynomial bit length in the input and
$\log(j+2)$. Guess at most $n+1$ inconsistent rows by Helly and use LP.
The spectral condition is testable by removing zero and cyclotomic factors
of orders $d\le2r^2$ since $\varphi(d)\ge\sqrt{d/2}$ by the prime formula.

For hardness take a 3-CNF on $s\ge1$ variables. Use the first $s$ primes
$p_i$ and $N=\prod_i p_i$~\cite{sm}. A bit block of period $p_i$ marks
times with $j\bmod p_i\notin\{0,1\}$. A block per clause marks legal
residues falsifying it, with period the product of at most three distinct
primes. All blocks have polynomial size. By Chinese remaindering a time
$j<N$ with no marks exists exactly for satisfiable formulas.

Concatenate the blocks as $v$. Rotate each block of $x$ cyclically by
one so its current bit is first. Use $t'=t+1$ and
\[
 0\le t\le N-1,\qquad 0\le x\le\ones,\qquad
 |x_i-v_i|\le t\quad\text{for all }i,
 \qquad\sum_{\text{block fronts }i}x_i\ge1 .
\]
A path of $N$ edges forces $t_0=0,x_0=v$ and exists exactly when every
time is marked. Thus $T\le N-1$ means satisfiability. From $t=1$ and
all ones we always have $N-1$ steps. The update has permutation linear
part. Homogenization adds $(t,h)\mapsto(t+h,h)$ in the displacement
relation, giving the claimed form of $F-I$.
\end{proof}

\section{Ranking from prescribed initial states}\label{sec:init}

Let $I\subseteq\R^n$ be a closed rational polyhedron. Define
\[
 E_K(P,I)=\{(x_j,x_{j+1}): j\ge0,\ x_0\in I\cap K^n,\ 
              (x_i,x_{i+1})\in P\cap K^{2n}\ (0\le i\le j)\}.
\]
Write $D_K(P,I)$ for the minimum depth on this set, with rational affine
components as in Section~\ref{sec:classification}. Write $T_K(P,I)$ for the supremum
of path lengths from $I$. Only $x_0$ is constrained by $I$. For instance,
$x'=-2x$, $|x|\le2$ and $I=\{1\}$ give $1\to-2\to4$. No slope
can decrease on both edges. Imposing $I$ at every step would discard
the second edge. If $I$ is inductive the free-start test on
$P\cap(I\times\R^n)$ does suffice.

\begin{theorem}[Reachable transitions]\label{thm:reach}
For each $K\in\{\Q,\R,\Z\}$ both decisions below are
$\Sigma^0_2$-complete under computable many-one reductions.
\begin{enumerate}[label=\textup{(\roman*)}]
\item deciding $D_K(P,I)\le d$ for any fixed $d\ge1$, or for an input depth,
\item deciding $D_K(P,I)<\infty$.
\end{enumerate}
Checking a supplied tuple on $E_K(P,I)$ is $\Pi^0_1$-complete.
Hardness holds with a single rational transition polyhedron, at most
fourteen variables, a fixed number of rows, and one coordinate initially
zero. Every run from the prescribed initial states terminates in the
constructed instances. Their minimum depths are either one or infinity.
\end{theorem}
\begin{proof}[Upper bounds]
For fixed rational tuple and time $j$, a violating last edge in a
path of length $j+1$ is decidable by linear arithmetic, using Boolean
cases and strict rows over the fields and Presburger arithmetic over
$\Z$. Thus verification universally quantifies over times and synthesis
first existentially quantifies over tuple codes~\cite{soare}. This also
gives $D_\Q(P,I)=D_\R(P,I)$.
\end{proof}

\begin{example}[A different ranking for each horizon]\label{ex:prefix}
Over either field take $s\ge4$, $0\le p\le s$, $q,c\ge0$ at both endpoints.
Start with $p=0$, $q=1$ and impose
\[
 s'=s,\quad p'=s-p,\quad q'=q/2,\qquad
 c-c'\ge-1,\quad c-c'\ge3-(s-p).
\]
The minimum drops alternate between $-1$ and $3$. Every run terminates
and $c+2^{N+1}q$ ranks its first $N$ edges. Yet taking both drops at
arbitrarily large $s$ forces the first component's $p$-coefficient to
vanish. Taking $c_0$ large permits arbitrarily late edges of either
parity. The $q$-drop tends to zero, forcing incompatible inequalities
$-a_c\ge1$ and $3a_c\ge1$ on the clock coefficient.
\end{example}

\subsection{A signal obtained by finite executions}
Use~\eqref{eq:signal} with the continuing output machine. Now reverse
the two roles in~\eqref{eq:sandwich}.

\begin{lemma}[Maximum at a specified time]\label{lem:signal}
There is a rational polyhedral relation $Q_h$ on eight data coordinates
$y=(x,m)$, homogeneous in $(y,y',h)$ for $h\ge0$, with
$0\le x\le h\ones$, $m\ge0$, $\ones^\top m\le h$. From
$y_0=h(v,e_2)$ the maximum of
\[
              \ell(y)=v^\top m-\mu^\top x
\]
after exactly $j$ steps is $h g_j$. For rational $h$ the maximum is attained
by a rational path. The maximizing choices may depend on $j$.
\end{lemma}
\begin{proof}
Use $Q_h$ from~\eqref{eq:mass}. With $\nu=e_2$, the two bounds
in~\eqref{eq:sandwich} give $\ell(y_j)\le h g_j$ with simultaneous
equality. The boxes also give $|\ell(y)|\le h$.
\end{proof}

\subsection{Turning finitely many outputs into a ranking}

We now let a computation determine when the clock can increase.
Choose an integer $L\ge2$ with $L^2>C$. In addition to $y$ use five scalar
coordinates $h,s,p,q,c$. The first two are constant. At both endpoints
impose the data boxes from Lemma~\ref{lem:signal} and
\[
         h\ge0,\quad s\ge2h,\quad 0\le p\le s,\quad q\ge0,\quad c\ge0.
\]
Initially require
\begin{equation}\label{eq:reachinit}
               y=h(v,e_2),\qquad p=0,\qquad q=h .
\end{equation}
Every edge satisfies
\begin{equation}\label{eq:alternation}
 h'=h,\qquad s'=s,\qquad p'=s-p,\qquad Lq'=q,\qquad
                   -p\ones\le y'-y\le p\ones .
\end{equation}
Write each remaining homogeneous row of $Q_h$ as $A_i y+B_i y'\le d_i h$.
Replace it by
\[
        A_i y+B_i y'\le d_i h+M_i(s-p),\qquad
        M_i=1+\|A_i\|_1+\|B_i\|_1+|d_i| .
\]
Finally impose both clock inequalities
\begin{equation}\label{eq:charges}
        c-c'\ge 1-\ell(y), \qquad c-c'\ge1+h-(s-p).
\end{equation}
Starting from~\eqref{eq:reachinit}, the boxes make the relaxed $Q_h$
rows automatic at $p=0$ and the change bound automatic at $p=s$.
Since $|\ell(y)|\le h$ and $s\ge2h$, the stronger of the two
inequalities in~\eqref{eq:charges} gives the following lower bounds.
\begin{center}
\small
\begin{tabular*}{\linewidth}{@{\extracolsep{\fill}}llll@{}}
\toprule
Edge index & Source & Data evolution & Lower bound on $c-c'$\\
\midrule
$2j$   & $p=0$, $q=hL^{-2j}$     & $y'=y$ & $1-\ell(y)$\\
$2j+1$ & $p=s$, $q=hL^{-2j-1}$ & $(y,y')\in Q_h$ & $1+h$\\
\bottomrule
\end{tabular*}
\end{center}
For a feasible edge with the source and all target coordinates
except $c'$ fixed, these bounds are attained over $\Q$ and $\R$.
Over $\Z$ the minimum drop on an even edge is
$\lceil 1-\ell(y)\rceil$. On an odd edge $1+h$ is already integral.
Indeed $c-c'\le c$ by nonnegativity of $c'$, and feasibility puts
the appropriate minimum within this upper bound. Each pair costs at
least two units of $c$, so every execution has at most
$2\lfloor c_0/2\rfloor+1$ edges.

\paragraph{Choosing the scale before the clock.}
Fix a rational $Q_1$ path of length $j$ starting at $(v,e_2)$.
Insert the frozen even edges, including the one at index $2j$.
Choose a positive integer $h$ clearing the denominators of all
unit-scale data, all their $\ell$ values and every $L^{-i}$ for
$0\le i\le 2j+1$. Scale the data by $h$, set $s=2h$ and take
$q_i=hL^{-i}$. Homogeneity preserves the data constraints, and all
displayed drops are now integral. Choose $c_0$ at least the maximum
of their partial sums, including the empty sum. Taking equality in
the table realizes the entire prefix with $c_i\ge0$.
The same construction works for every positive multiple of $h$,
with $c_0$ chosen anew. A fixed scale need not permit an extension.
For example, if $h=L^2D$ with $L\nmid D$, then $q_2=D$ and the next
equation $Lq_3=D$ has no integer solution for any $c_0$.

\begin{lemma}[The first component]\label{lem:first}
If the machine outputs only finitely often, a single rational affine
function ranks all reachable edges. If it outputs infinitely often, no
affine function, even with real coefficients, decreases by one on all
reachable edges. Both statements hold on all three state domains.
\end{lemma}
\begin{proof}
For finitely many outputs choose an integer $B\ge0$ with
$B(1-L^{-1})\ge\sup_j L^{2j}\max(g_j,0)$. Then $c+Bq$ is nonnegative
and ranks all edges. On even edges its $q$-drop compensates for
$\ell(y)\le h g_j$ by Lemma~\ref{lem:signal}. Odd edges suffice on $c$
alone.

For a first component write the relevant coefficients as $a_c,a_p,a_q$.
At $h=0$, $y=q=0$, and two unit drops give $a_c\pm a_p s\ge1$ for
arbitrary integral $s\ge0$. Thus $a_p=0$, $a_c\ge1$. At an output time $j$ take a rational maximizing path at unit
scale from Lemma~\ref{lem:signal}. Choose $h$ and then $c_0$ as above,
so the final even drop is exactly $1-hg_j$ in every domain.
Only $c,q,p$ move on this edge, so the decrease equals
\begin{equation}\label{eq:badedge}
       a_c+h\bigl(a_q(1-L^{-1})L^{-2j}-a_c g_j\bigr).
\end{equation}
For infinitely many outputs the parenthesis is eventually negative
along them since $g_j\ge\delta C^{-j}$ and $L^2>C$. Fix such a $j$.
A sufficiently large multiple of the scale chosen for this $j$
makes~\eqref{eq:badedge} less than one, contradicting unit decrease
even on an integer edge.
\end{proof}

\begin{proof}[Completion of Theorem~\ref{thm:reach}]
For $\exists u\,\forall v\,R(w,u,v)$ with decidable $R$, at stage $t$
compute the least $u\le t$ passing all $v\le t$, using $t+1$ on failure.
A fixed universal machine with the program and $w$ as data outputs once
per change. A least witness eventually stabilizes the value. Otherwise
each candidate is eventually excluded. Lemma~\ref{lem:first} therefore
proves synthesis hardness at every depth. For verification let a universal
machine output on halting. The supplied $c$ works exactly for no outputs,
since one output realizes $1-hg_j<1$ even integrally.

To require just one initial equality add $b\ge0$ initially zero. Bound
the absolute residual of each equality in~\eqref{eq:reachinit} by $b$
at each endpoint. After time zero $b$ can be arbitrarily large, preserving
all projected paths. Positive rankings ignore $b$. To force $a_p=0$ use
edges 1 and 2 at zero scale with $b$ constant from time 1. For
\eqref{eq:badedge} choose $j\ge1$ and again keep $b$ constant from time 1
on the finite prefix. Verification of $c$ is unchanged. This uses
$8+5+1=14$ coordinates.
\end{proof}

\begin{corollary}[Size of the coefficients]\label{cor:noheight}
There is no computable bound in the input length on the minimum bit size
of a rational one-component ranking when one exists, even on the family
of Theorem~\ref{thm:reach}.
\end{corollary}
\begin{corollary}[Limits of effective certificate search]\label{cor:effective}
For each $K\in\{\Q,\R,\Z\}$ no effectively enumerable family of
certificates with a decidable, sound checker is complete for the
existence of a one-component rational affine ranking on $E_K(P,I)$.
This holds even on the terminating instances of the reduction in
Theorem~\ref{thm:reach}.
\end{corollary}
\begin{proof}[Proof of both corollaries]
A computable bound permits a finite list of candidates. Searching in
parallel for a bad prefix for each would enumerate negative instances.
Enumerating complete, effectively checked certificates would enumerate
positive instances. Either contradicts $\Sigma^0_2$-completeness~\cite{soare}.
\end{proof}

\subsection{What can an inductive invariant certify?}\label{sec:support}

An inductive invariant $J$ contains the initial states and is closed under
successors. It supports a ranking if all edges from $J$ are ranked. The
next example adapts the rotation obstruction of~\cite{monniaux}.

\begin{proposition}[A ranking with no finite union of convex sets as support]\label{prop:rotation}
Over $\Q$ and $\R$ there is a single three-variable loop with a linear
ranking on its reachable edges for which no finite union of convex sets
is an inductive invariant supporting a ranking of any finite depth.
Over $\Q$ convexity only requires closure under rational convex combinations.
\end{proposition}
\begin{proof}
Use $z=(z_1,z_2)^\top$ and a clock $c$, with initial set
$I=\{(e_1,c):c\ge0\}$, where $e_1=(1,0)^\top$. Set
\[
 R=\frac15\begin{pmatrix}3&-4\\4&3\end{pmatrix},\qquad
 z'=Rz,\qquad c,c'\ge0,\qquad c-c'\ge \pm z_i\quad(i=1,2).
\]
Both signs are imposed for each $i$. Orthogonality preserves
$\|z\|_2^2=1$ from $I$. On this invariant $f(z,c)=2c$ ranks every
edge, since $c\ge0$ and $\Delta f\ge 2\|z\|_\infty\ge\sqrt2$.
If $J$ has $m$ convex pieces, put
$\rho=\max_{1\le r\le m}\|(I_2+R^r)/2\|_2$. No positive power of $R$
fixes a nonzero vector, since otherwise the rational trace $6/5$ would
be an algebraic integer. Equality in the triangle inequality on the
compact unit circle now gives $\rho<1$.

From $(z,c)\in J$ with $\|z\|_2\le1$, $c\ge m$, unit drops give
$m+1$ states $(R^i z,c-i)$ in $J$. Two share a piece. Their midpoint
has clock at least $c-m$ and norm at most $\rho\|z\|_2$. Starting at
$(e_1,km+1)$ and repeating $k$ times gives a state with $c\ge1$ and
norm at most $\rho^k$. A legal drop $\|z\|_\infty$ makes the decrease of
$a^\top z+bc+d$ at most $(2\|a\|_2+|b|)\rho^k<1$ for large $k$.
All midpoints and drops preserve rationality.
\end{proof}
This settles the sufficiency question. Deciding whether some polyhedral
support and ranking exist together remains separate~\cite{termSurvey}.

\subsection{Bounded initial sets and deterministic orbits}

\begin{proposition}[A finite test when reachable states stay locally bounded]
\label{prop:compact}
Suppose $I$ is bounded and the set of successors of every bounded set
under $P$ is bounded. This holds for affine updates and for bounded $P$.
For each domain a finite reachable ranking exists exactly when
$T_K(P,I)<\infty$ and zero lies outside the convex hull of the reachable
displacements $x'-x$. Whenever a ranking exists, one component suffices.
On this class existence is computably enumerable.
\end{proposition}
\begin{proof}
Each fixed-time reachable set is bounded. Arbitrarily long paths give
an infinite path by diagonal extraction and closedness over $\R$ or
$\Z$, contradicting a ranking. Over $\Q$ use real extraction and the
field equality from Theorem~\ref{thm:reach}.

At finite runtime, projecting the finitely many unrollings gives a
finite union of compact rational displacement polytopes over $\R$,
their rational points over $\Q$, or a finite set over $\Z$. Membership
of zero in the hull agrees over the fields by rational feasibility.
The first decrease excludes zero. Conversely strict separation gives
a rational form with unit decrease after scaling. Shift it up on the
bounded sources. An empty edge set is immediate. Searching for an
infeasible length and then testing the hull proves enumerability.
\end{proof}

\begin{corollary}[One deterministic start]\label{cor:singleton}
For a deterministic affine loop over either field with one specified
rational start, existence of a reachable ranking is computably Turing
equivalent to Positivity for integer linear recurrence sequences~\cite{survey}.
The same holds over $\Z$ for integral affine updates and one integer start.
\end{corollary}
\begin{proof}
Interleave the $m$ guard sequences of the unguarded orbit in one
integer matrix-power sequence. Place the augmented input in block one
of $m$ blocks with the others zero, shift cyclically and apply the
augmented update on wrap. Concatenate the guard rows for output.
Clearing denominators separately in input, update and rows scales
each value positively. If all terms are nonnegative, or $m=0$, the
run is infinite. Otherwise iterate to first failure and apply
Proposition~\ref{prop:compact}. Conversely for $u_j=a^\top M^j v$
start at $(v,0)$ with guard $a^\top x\ge0$ and update $(Mx,t+1)$.
First failure at $J$ gives ranking $J-t$, and without failure the
run is infinite. This last direction reduces the complement of
Positivity in polynomial time, even at depth one.
\end{proof}

\clearpage
\begingroup
\titlespacing*{\paragraph}{0pt}{1.65ex plus .45ex minus .15ex}{.7em}
\setlength{\parskip}{.10em}
\section{One or two integer successors}\label{sec:branching}
The reduction in Theorem~\ref{thm:arith-integer} uses at most two
integer successors per state. Can we remove the last choice?
To compare the two cases, keep a feature of that reduction.
For some integral matrix $M$, the set of deviations
\begin{equation}\label{eq:br-bd}
       \{x'-Mx:(x,x')\in P\}\quad\text{is bounded}.
\end{equation}
The bound is over the entire real polyhedron and may depend on the
instance. The input need only specify $P=\{(x,x'):Ax+Bx'\ge c\}$.
Call $P$ \emph{integer-functional} if each integer source has at most
one integer successor. Its real fibre may contain other points.

\begin{theorem}[One bit of choice]\label{thm:br-main}
Under \eqref{eq:br-bd}, termination from all integer starts has the
following complexity.
\begin{center}
\normalfont\small
\begin{tabular}{@{}ll@{}}
\toprule
Integer successors per state & Integer termination\\
\midrule
At most one & $\PSPACE$-complete\\
At most two & $\Pi^0_2$-complete\\
\bottomrule
\end{tabular}
\end{center}
The first completeness claim uses polynomial-time many-one reductions,
the second computable many-one reductions. Both lower bounds hold in
a common fixed dimension for the same fixed $M$.

In the second family only one source coefficient varies. At every
integer source the real fibre is empty or a segment $a+[0,1]e_\eta$,
where $a$ is integral, $a_\eta=0$ and $e_\eta$ is a fixed coordinate
vector. The target coordinate $\eta'$ occurs only in $0\le\eta'\le1$.
\end{theorem}

Even an integer-functional relation can switch between offsets.
For example, take $0\le a,b\le1$, $a'=b$, $b'=1-a$ and impose
\[
       0\le x'-x\le a,\qquad x'-x\le b,\qquad x'-x\ge a+b-1 .
\]
The integer increment is $ab$, which no affine function agrees
with at all four corners. Condition~\eqref{eq:br-bd} holds with
$M=I$. Here $(a,b)$ determines the offset and cycles through the
corners. We next recover such a finite label from the inequalities.

\subsection{Recovering the offsets}\label{sec:br-labels}
Write $\mathcal L$ for input length. A representation is \emph{short}
if its bit length is polynomial in $\mathcal L$. We will need a
bound independent of the number of inequalities.

\begin{lemma}\label{lem:br-small}
If a finite system of rational linear inequalities in $d$ variables
has an integer solution, it has one of bit length polynomial in
$d$ and the maximum encoding length of a single row.
\end{lemma}
\begin{proof}
Intersect with a closed orthant containing a solution $z$ and clear
denominators row by row. The resulting polyhedron contains no line.
Its vertices and integral generators of its extreme rays have the
stated size by the minor bounds~\cite{schrijver}. Write $z$ as a
convex combination of vertices plus a nonnegative combination of
at most $d$ ray generators by conic Carath\'eodory. Subtract the
integer parts of the ray coefficients times the corresponding
generators. The result is integral and feasible, of norm at most
$d+1$ times the largest vertex or generator norm.
\end{proof}

\paragraph{Finding the matrix.}
An empty relation terminates immediately. Otherwise compute a short
rational basis $(u_i,v_i)$ of $\Span(\rec P)$. Linear programming
finds the rows tight throughout the recession cone. Their common
kernel is its span, by perturbation at a relative interior point.
By polyhedral decomposition, \eqref{eq:br-bd} is equivalent to
$Mu_i=v_i$ for every $i$. If these equations admit an integral
solution, Lemma~\ref{lem:br-small} supplies a short one. Fix one by
bounded enumeration. The successor bounds are also testable in
polynomial space. Seek two or three edges from one integer source,
requiring each pair of integer targets to differ by at least one
in a chosen coordinate and order.

Let $J=A+BM$, $C=\{u:Ju\ge0\}$ and $U=\Span C$. Then
$\rec P=\{(u,Mu):u\in C\}$. Choose a short integral $H_0$ with
kernel $U$. Stack the matrices $H_0M^j$, $0\le j<n$, to form
$H$. By Cayley--Hamilton, $W=\ker H$ is $M$-invariant and $W\subseteq U$.

\begin{lemma}[Common source]\label{lem:br-label}
If $P$ is integer-functional, the label $Hx$ of an integer edge
determines its offset $x'-Mx$ and the next label $Hx'$. On all
infinite runs the labels lie in one effectively computable box
with short integral endpoints.
\end{lemma}
\begin{proof}
Choose an integral $u$ in the relative interior of $C$ by scaling
a rational point. Take $u=0$ for the zero cone. If integer edges
$(x,y),(\tilde x,\tilde y)$ have the same source label, then
$x-\tilde x\in W\subseteq U$. For all sufficiently large integers
$k$, both $ku$ and $ku+x-\tilde x$ lie in $C$. Translating along
the corresponding recession directions gives the common source
$x+ku$ and integer targets
\[
           y+kMu,\qquad \tilde y+kMu+M(x-\tilde x).
\]
They coincide, so the offsets agree. Invariance of $W$ gives
equality of the next labels.

Both $H_0x$ and $\delta=x'-Mx$ vanish on recession directions.
Coordinatewise linear programming bounds them on $P$ by short
constants. Along any infinite run,
\[
 H_0M^j x_t=H_0x_{t+j}
       -\sum_{i=0}^{j-1}H_0M^{j-1-i}\delta_{t+i},\qquad 0\le j<n .
\]
Only powers of exponent below $n$ occur. Their entries are short,
which gives the box after rounding outwards.
\end{proof}

\paragraph{Recovering a period.}
For a label $h$ in the box, seek an integer edge with $Hx=h$ by
deterministic enumeration using Lemma~\ref{lem:br-small}. Return its
offset and next label. Leave the step undefined if no edge exists
or the next label leaves the box. Lemma~\ref{lem:br-label} makes
this a partial function. Every infinite run eventually follows a
cycle of labels. The converse can fail. The loop $x\ge0$, $x'=x-1$
has only one label for $M=1$, yet every integer run terminates.

Guess a starting label and a length $s$ between one and the box
cardinality, at most $2^{\poly(\mathcal L)}$. Check return to that
label. To recover the offset $d_i$ at any phase, replay $i\bmod s$
steps from the saved label and read the next offset. This returns
the same data on every query and uses polynomial space.

To test the proposed cycle, consider the following recurrence.
Each guard has the same left side at all phases.
\begin{equation}\label{eq:br-periodic}
 z_{t+1}=Tz_t+d_{t\bmod s},\qquad Gz_t\ge g_{t\bmod s}.
\end{equation}

\subsection{Testing the guards and proving the bounds}
\begin{proposition}\label{prop:br-periodic}
In \eqref{eq:br-periodic} let $T\in\Z^{n\times n}$ and $G\in\Q^{m\times n}$
be explicit. The period $s\ge1$ is given in binary with
$\lceil\log_2(1+s)\rceil\le\poly(\mathcal L)$.
Suppose the vectors $d_i\in\Z^n$ and $g_i\in\Q^m$ are short and
computable from $i$ and the input in deterministic polynomial space.
Deciding whether some integer $z_0$ makes all guards hold
eventually is in $\PSPACE$.
\end{proposition}

Appendix~\ref{sec:periodic-guards} proves the proposition.
The difficulty is that even writing $T^s$ may require exponential
space. The proof isolates the growing terms of each fixed guard
row and handles them by a single integer translation of the start.
It checks periodicity on a quotient and uses finite differences
for the remaining polynomial terms.

\begin{proof}[Proof of Theorem~\ref{thm:br-main}]
For an integer-functional relation take $T=M$, $G=J$ and
$g_i=c-Bd_i$. An infinite run supplies a cycle and a tail satisfying
\eqref{eq:br-periodic}. Conversely, start the formal recurrence at
any integer $z_0$ that passes the eventual test. In phase $i$,
\[
          Az_t+Bz_{t+1}=Jz_t+Bd_i .
\]
Thus after discarding sufficiently many whole periods, every
remaining edge belongs to $P$. Integrality is automatic. We need
no further check that $Hz_t$ follows the guessed labels, since
any integer point on this tail is an allowed start.
Proposition~\ref{prop:br-periodic} therefore gives
the first upper bound by $\mathsf{NPSPACE}=\PSPACE$~\cite{br-savitch}
and closure under complement. Proposition~\ref{prop:integer-upper}
gives the second.

\paragraph{One successor.}
In the bounded simulation of Theorem~\ref{thm:inttime}, the tape
digits, quotients and selectors at both endpoints are forced on
integer states. The update is integer-functional. Every infinite
run must reset and then simulate the given input. Acceptance
permits repetition. Hence nontermination, and by complementation
termination, is $\PSPACE$-hard in fixed dimension. Boundedness
gives \eqref{eq:br-bd} for any fixed matrix of that dimension.

\paragraph{One free bit.}
Use the graph of Theorem~\ref{thm:arith-integer}. Label the outgoing
edges at each vertex by distinct bits $\lambda(f)$. Add a state
coordinate $\eta$ and impose, in addition to \eqref{eq:edgecode}
and \eqref{eq:single},
\begin{equation}\label{eq:br-select}
 0\le\eta,\eta'\le1,\qquad
 s'_f\le\eta\ \ (\lambda(f)=1),\qquad
 s'_f\le1-\eta\ \ (\lambda(f)=0).
\end{equation}
Fix an integer source with a nonempty real fibre. Its selector
$s$ picks one edge $g$. Adjacency restricts $s'$ to edges leaving
the destination of $g$. By \eqref{eq:br-select}, only the edge $f$
labelled $\eta$ can have positive weight. The unit sum forces that
weight to be one. Hence even over the reals the target selector
is fixed, $Y'=LY+d_g$ and $w'=\omega_f$. These values are integral.
The coordinate $\eta'$ is free throughout its unit interval.

Projection forgets the bit on any infinite integer run. Conversely,
given an infinite run of Theorem~\ref{thm:arith-integer} with edges
$g_0,g_1,\ldots$, set $\eta_t=\lambda(g_{t+1})$. The lifted run
satisfies every new constraint. Thus the same parameter values give
nontermination, and the only varying coefficient is still that of
$w$ in \eqref{eq:single}.

\paragraph{A common matrix.}
On every real edge, $Y'-LY=\sum_gs_gd_g$ is a convex combination
of fixed offsets. The remaining coordinates $s,w,\eta$ are bounded
at both ends, so $M_2=\diag(L,I)$ works for this family. If the
bounded simulation has dimension $d$, take $M=\diag(I_d,M_2)$.
Embed its states as $(x,0)$ and those of the second family as $(0,y)$,
fixing the added coordinates to zero at both endpoints. This gives
\eqref{eq:br-bd} for both families and preserves their integer
runs and the stated fibre description.
\end{proof}

\endgroup
\clearpage
\section{Conclusions and remaining questions}\label{sec:end}

\begin{proof}[Proof of Theorem~\ref{thm:results}]
Theorem~\ref{thm:termination} proves the first row.
Corollary~\ref{cor:int-gap} and Theorem~\ref{thm:gaps} prove
the second. Theorems~\ref{thm:local}, \ref{thm:upper},
\ref{thm:lower}, \ref{thm:integer} and~\ref{thm:inttime} give
the two finiteness rows and upper bounds, with sharpness by
Theorem~\ref{thm:sharp}. Theorems~\ref{thm:binary}
and~\ref{thm:tiling} give the last two rows.
\end{proof}

\paragraph{The termination problem.}
For the three domains in Open Problem~2 of~\cite{termSurvey}, a
single conjunction gives two different kinds of decision problem.
Over either field, every nonterminating loop has a polynomially
checkable witness. Over the integers, neither termination nor
nontermination is computably enumerable. This distinction survives
even when there are at most two integer successors and a single
coefficient carries the input. The family in Theorem~\ref{thm:arith-integer}
has the properties in the first assertion of Proposition~\ref{prop:isolate}.
It has $D_\Z=T_\Z=\infty$ and a constant execution on every grid
$q^{-1}\Z^n$ with $q\ge2$. It also has no integer cycle.
The bounded version of the proposition is separate. For bounded
transition polyhedra, integer termination with $D_\Z=\infty$ is
$\PSPACE$-complete by Corollary~\ref{cor:boundedgap}.

\paragraph{The role of choice.}
For bounded deviations from an integral matrix,
Theorem~\ref{thm:br-main} gives the exact change in complexity
when the number of integer successors increases from at most one
to at most two. Does termination remain decidable with at most
one integer successor if we drop the bounded-deviation hypothesis?
Appendix~\ref{sec:three} bounds coefficients with growing dimension.

\paragraph{An arithmetic question about finite horizons.}
It remains open whether $\mathcal A\in\NP\cap\coNP$.
By Theorems~\ref{thm:arith} and~\ref{thm:sqrt} this would make
both affine comparisons $\NP$-complete and put signed square-root
comparison in $\NP\cap\coNP$.

\paragraph{Strict guards.}
The free-start runtime decisions over $\Q,\R$ extend to mixed strict and weak rows. Introduce a scale coordinate $a'=a\ge1$, multiply every right-hand side by $a$, and add one to the scaled right-hand side in each strict row. For a given nonempty finite path, choose a single $a$ large enough that all its positive strict margins become at least one after scaling. Multiply every state of that path by this $a$. Conversely division by $a$ recovers a path in the original relation. This preserves all finite lengths and affine determinism. It supplies no uniform strict margin along an infinite path. For integer states a strict integral row is simply a weak row with its right-hand side increased by one.

\paragraph{Prescribed initial states.}
We leave Open Problem~1 of~\cite{termSurvey} unanswered.
Given an affine SLC loop over $\Z$, $\Q$ or $\R$, can one decide
whether it terminates from a specified initial state? Can one decide
whether it terminates from every initial state in a given polyhedron?

\paragraph{Formal verification and finite checks.}
All numbered results in this paper have been verified in
\href{https://github.com/NonlinearCraig/OnTheTerminationOfLinearConstraintLoops/blob/main/formal/COVERAGE.md}{Lean~4}.
\enlargethispage{\baselineskip}
New versions of this paper will be posted on GitHub first.
Our proofs and responses to Open Problems~2--16 of~\cite{termSurvey} are available at
\par\smallskip
{\centering\small\url{https://github.com/NonlinearCraig/OnTheTerminationOfLinearConstraintLoops}\par}
\smallskip
\noindent
Separate programs compare the clock constructions with machine
executions and check finite examples for branching, periodic guards,
ranking and runtime, including exact arithmetic queries to Z3~\cite{z3}.
The proofs are independent of these experiments.

\paragraph{Acknowledgments.}
We thank GPT for its help with the proofs.

\clearpage
\begingroup\small
\phantomsection
\endgroup

\clearpage
\appendix

\section{Short certificates for infinite runs}\label{sec:infinite}

We prove Theorem~\ref{thm:infrun} in three steps. First find positive
exponential-polynomial solutions preserving the required support.
Then isolate the part constrained by a recurrence and remove its
contribution at positive roots with a faster conjugate. Finally take
field traces and round the remaining free part. This last step must
respect signs of tests on the same run. The support and phase arguments
build on~\cite{denom}.

\subsection{Nonnegative sequences and growth rates}\label{sec:positive}
Write $S$ for forward shift, $(Su)_j=u_{j+1}$. A real sequence is
\emph{regular} if it is a finite sum of terms $\rho^j p(j)$ with
distinct $\rho>0$ and real vector polynomials $p$. In each nonzero
coordinate the leading pair is the largest $(\rho,\deg p_i)$
in lexicographic order among its nonzero terms. Eventual positivity
is equivalent to positivity of the corresponding leading coefficient.

\begin{lemma}[Regularization with prescribed support]\label{lem:regular}
Let $T(z)$ be a real polynomial matrix with $k$ columns and degree
at most $l\ge1$. Suppose $T(S)u=0$ has a nonnegative solution in
which each coordinate is positive infinitely often. It has a regular
solution positive in every coordinate on a tail, with at most $k$
rates and degrees at most $kl$. Every coordinate with divergent sum
in the original solution can be required to have leading rate at least one.
\end{lemma}

\begin{proof}
We follow the rate change of~\cite{kow}, tracking support and divergence.

\paragraph{A polynomial alternative.}
At $\sigma>0$ write $T(\sigma S)y=0$ on overlapping windows
$X_j=(y_j,\ldots,y_{j+l-1})$ of dimension $D=kl$. Including overlaps
and the desired sign or zero constraints on $y_j$ gives
$UX_j+VX_{j+1}\ge0$. For a coordinate $eX$ required nonnegative, put
$G=U+V$ and test
\begin{equation}\label{eq:polyalt}
 Gb_i+Vb_{i+1}\ge0\quad(0\le i\le D),\qquad b_{D+1}=0,\qquad e b_0\ge1 .
\end{equation}
Success gives $X_j=\sum_{i=0}^D\binom ji b_i$ by forward differences,
with $eX_j\ge1$ since $e b_i\ge0$. Failure implies $\sum_j eX_j<\infty$
on every solution with $\limsup_j\|X_j\|^{1/j}\le1$. Indeed Farkas
gives nonnegative rows $\lambda_i$ with $\lambda_0G=-e$ and
$\lambda_iG=-\lambda_{i-1}V$ for $1\le i\le D$, normalizing the
only nonzero right side. For $f_i=\lambda_i V$, $h_i(j)=f_iX_j$,
\[
 (S-1)h_0\ge eX,\qquad (S-1)h_i\ge h_{i-1}\quad(i>0).
\]
Divergence of the coordinate sum forces every $h_i$ to tend to positive infinity. At the first
dependence $f_a=\sum_{i<a}\alpha_i f_i$ ($1\le a\le D$), set
$H=\sum_{i=0}^a h_i$. On a positive tail,
\[
 (S-1)H\ge\sum_{i<a}h_i\ge H/(1+\textstyle\sum_{i<a}|\alpha_i|).
\]
This forces exponential growth, a contradiction.

\paragraph{Finding a rate.}
First seek existence without degree bounds by induction on $k$, starting
at zero. Put $r=\limsup_j\|u_j\|_1^{1/j}$. Call $s>0$ admissible if
$T(s)v=0$ for some nonzero $v\ge0$.
If $0<r<\infty$, then $r$ is admissible. Otherwise strict separation
of zero from the convex hull of the columns of $T(r)$ gives
$b(z)=aT(rz)=b(1)+(z-1)d(z)$ with $b(1)>0$ entrywise.
For $y_j=r^{-j}u_j$ and $H_j=-(d(S)y)_j$ there are $C>c>0$ with
\[
 H_{j+1}-H_j\ge c\norm{y_j}_1,\qquad
 |H_j|\le C\sum_{i=0}^{l-1}\norm{y_{j+i}}_1 .
\]
A positive $H_j$ yields $H_{j+l}\ge(1+c/C)H_j$ from then on,
contradicting unit root growth. Otherwise $U_j=\sum_{i\ge j}\norm{y_i}_1$
is finite and $cU_j\le-H_j\le C(U_j-U_{j+l})$ forces exponential
decay, also impossible.

If $r=\infty$ or $0$, admissible rates approach that endpoint. Otherwise
separation gives $aT(z)\ge\ones^\top$ near the endpoint. Choose a
fixed feasible LP basis there (split free variables and use stabilization
of rational signs), then clear a denominator by its square to obtain
a polynomial row $b=a(z)T(z)>0$. In $b_i$ the highest exponent $d_i$
at infinity, or lowest at zero, has positive coefficient. Collecting
these terms of $b(S)u=0$ gives, for $W_j=\sum_i u_{j+d_i,i}$,
$b_*=\max(1,\deg b)$ and some $C\ge1$, respectively
\[
  W_j\le C\sum_{v=1}^{b_*}W_{j-v}\quad(j\ge b_*),\qquad
  W_j\le C\sum_{v=1}^{b_*}W_{j+v}\quad(j\ge0).
\]
The first bounds growth exponentially. In the second, from any positive
$W_j$ one can advance at most $b_*$ steps retaining a factor
$1/(Cb_*)$, contradicting zero root growth.

\paragraph{Reducing support.}
For finite $r$ take $\sigma=r$ if positive, otherwise an admissible
$\sigma<1$. Let $J$ consist of the coordinates passing~\eqref{eq:polyalt}
with all signs imposed. It is nonempty by a constant admissible window.
Sum their polynomial witnesses and multiply by $\sigma^j$ to obtain $q$.
It is at least $\sigma^j$ on $J$ and zero on $I=J^c$ since a nonzero
nonnegative polynomial has divergent sum. Applying the failed tests to
$\sigma^{-j}u_j$ gives
\begin{equation}\label{eq:tailweight}
                \sum_{j\ge0}\sigma^{-j}\norm{u_{j,I}}_1<\infty .
\end{equation}
If $r=\infty$, fix an admissible support $J$ occurring at arbitrarily
large rates and put $I=J^c$. Choose the corresponding exponential
solution $q$ last. A divergent coordinate sum implies $r\ge1$.
When $I$ is empty $q$ suffices, taking the rate above one in the infinite
case.

Partition $T=[T_J\ T_I]$. In a polynomial Smith form $U_1 T_J V_1$
let $Q$ consist of the rows of $U_1 T_I$ corresponding to zero rows.
Then $Q(S)u_I=0$. Every regular solution lifts without new rates.
Indeed each nonzero diagonal polynomial acts surjectively on
$\rho^j\R[j]$, since $S-\rho$ is a scaled forward difference and
a factor nonzero at $\rho$ is invertible on each bounded-degree space
by triangularity. Set free entries to zero and undo the unimodular
changes. For $r=\infty$ apply induction to $Q$, lift and add $q$ at a
rate larger than one and all lifted rates.

\paragraph{Keeping lower rates below $\sigma$.}
For finite $r$ put $y=u_I$, $Q(z)=\sum_{i=0}^b Q_i z^i$ with $b\ge1$.
Set
\[
 \beta=1/\sigma,\qquad
 \eta=\begin{cases}1-\beta&\sigma>1,\\1&\sigma\le1,\end{cases}
 \qquad \phi(z)=\frac{z}{\eta+\beta z},\qquad
 \widehat Q(z)=(\eta+\beta z)^b Q(\phi(z)).
\]
Take windows $X_j=(y_j,\ldots,y_{j+b})$, appending
$H_j=\sum_{v<j}y_v$ if $\sigma>1$. Start at $X_0$ and replace each
occurrence of $X_j$ by
\begin{equation}\label{eq:averagefuture}
                    \eta\sum_{a\ge0}\beta^a X_{j+1+a}.
\end{equation}
This converges by~\eqref{eq:tailweight} and geometric summation for
$H_j$. It is a finite conic combination of future windows, convex
when $\sigma>1$. Indeed an integrable average with positive probability
weights lies in the relative interior of the closed hull, since a
supporting hyperplane through it contains every term. This is also
the relative interior of the hull. For a general absolutely convergent
sum use probabilities $2^{-a-1}$ and rescale terms inversely.

At each step choose one finite representation of the entire augmented
window and apply the rule to its terms with the same weights. Step $m$ uses indices at least $m$. For the resulting
block sequences $Z_0,\ldots,Z_b$ and appended $G$, overlap gives
\[
 SZ_i=(\eta+\beta S)Z_{i+1}\ (i<b),\qquad \sum_i Q_i Z_i=0.
\]
Thus $S^i Z_0=(\eta+\beta S)^i Z_i$. Applying $(\eta+\beta S)^b$
to the sum gives $\widehat Q(S)Z_0=0$.
Every coordinate of $Z_0$ is positive from step one by the strictly
positive weights. For $\sigma>1$ we have $G_m\ge H_m$ and, by summing
the increments of $H$,
$\eta(S-1)G=\eta Z_0+\beta SZ_0$. Hence divergent sums stay divergent.
For $\sigma\le1$, \eqref{eq:tailweight} excludes them on $I$.

Apply induction to $\widehat Q$ to obtain a regular solution $f$.
On its finite-dimensional shift space set
$(\Psi f)_j=(\phi(S)^j f)_0$. The denominator is invertible at every
positive rate. Since $S\Psi=\Psi\phi(S)$, we have $Q(S)\Psi f=0$.
For a term $\mu^j j^i$ the transformed rate is $\phi(\mu)$, the degree
is $i$, and its leading coefficient is
$(\mu\phi'(\mu)/\phi(\mu))^i>0$. This follows by expanding
$\phi(S)^j$ at $\mu$ in powers of $S-\mu$ on that block.
The function $\phi$ is strictly increasing with values below
$\sigma$ and fixes one when $\sigma>1$. Hence positivity and the
required lower bounds on rates survive. Lift this solution and add
$q$, which dominates all lifted terms on $J$.

\paragraph{Degree bound.}
Distinct rates separate by applying powers of $S-\lambda$ to annihilate
all but one. Thus each term solves the equations. Keep only rates leading
a coordinate. At rate $\rho$ divide by $\rho^j$, require nonnegativity
on coordinates led by $\rho$, zero on those led by smaller rates and
leave others free. The existing polynomial satisfies these constraints
on a tail, and each led coordinate has divergent sum. Its test
\eqref{eq:polyalt} therefore succeeds. Sum the witnesses at each rate
and restore the exponentials to obtain at most $k$ rates and degree $kl$.
\end{proof}

\subsection{A recurrence state and a finite test}\label{sec:runprofile}
Introduce the nonnegative variables $u=(x^+,x^-,s,\tau)$ and equations
\begin{equation}\label{eq:liftedeq}
 (A+BS)(x^+-x^-)-s-c\tau=0,\qquad (S-1)\tau=0 .
\end{equation}
A run has $\tau=1$. Split a signed entry into its positive and negative
parts and add one to both. Since the initial state is free, pass to
a common tail on which all eventually zero slacks vanish. Substitute
zero for these slack variables in~\eqref{eq:liftedeq}, keeping every
equation. In particular, each affected inequality now holds as an
equality. Strict inequalities retain their slacks. Guess the set of
zero slacks, write the resulting system as $P(S)u=0$ with $k$ columns,
and require every retained coordinate to be positive infinitely often. In this appendix $P(z)$ denotes this equation matrix.
We will obtain a solution strictly positive on one common tail.

\begin{lemma}[Projection onto the recurrence part]\label{lem:recproj}
Let $\delta$ be any nonzero maximal-rank minor of $P(z)$, using
one at rank zero. In polynomial time one can compute rational polynomial
matrices $R,Z$ of polynomial degree and bit size with
\begin{equation}\label{eq:runprojection}
       PR=P,\qquad \delta R=ZP,\qquad R^2=R .
\end{equation}
\end{lemma}
\begin{proof}
Take $R=Z=0$ at rank zero. Otherwise let $d$ be a positive common denominator.
Lemma~\ref{lem:rowbasis} gives $dP^\top=V\widehat E$ and
$\widehat E=U(dP^\top)$. Set $E=\widehat E/d$, keeping $U,V$ unchanged.
Then $P^\top=VE$ and $E=UP^\top=UVE$. Row independence gives $UV=I$.
Thus
$P=E^\top V^\top$ and $R=U^\top V^\top$ give $PR=P$ and $R^2=R$.
If the chosen minor uses rows $J$ and columns $I$ of $P$, then
$\delta=\det(E_{*,J}^\top)\det(V_{I,*})$. Writing $\Pi_J$ for row
selection gives
\[
 Z=\det(V_{I,*})\,U^\top\operatorname{adj}(E_{*,J}^\top)\Pi_J,
 \qquad ZP=\delta R .
\]
All sizes follow from the row basis and determinant bounds.
\end{proof}

Set $F=I-R$. On a solution, $w=R(S)u$ satisfies
$P(S)w=0$, $R(S)w=w$ and $\delta(S)w=0$.
The other part $F(S)u$ can be replaced by $F(S)f$ for an arbitrary
sequence $f$, since $PF=0$. The scale row of $F$ vanishes by
$(z-1)F_{\tau,*}=0$. Put $l_0=\deg\delta$. If $l_0=0$, reject the
pattern since $w=0$ forces $\tau=0$. Otherwise stack the blocks
$R,zR,\ldots,z^{l_0-1}R$ vertically into $\mathcal E(z)$. Then
\[
 a_j=(\mathcal E(S)u)_j=(w_j,\ldots,w_{j+l_0-1}),\qquad
 a_{j+1}=Ca_j,\qquad h=k l_0 ,
\]
where $C$ is the rational block companion matrix of $\delta$ of
size $h$. For a solution $v$ write $a(v)=(\mathcal E(S)v)_0$. Zero state
means $R(S)v=0$.

\paragraph{Certificate.}
Put $D_*=(k(1+4h)+h)\max(1,\deg P,\deg\mathcal E)$.
Guess a regular solution $y=\sum_{\rho} y^\rho$ of $P(S)y=0$,
where $y^\rho_j=\rho^j p_\rho(j)$, with at most $k$ positive
rates and degrees at most $D_*$. Require each retained coordinate to
have a positive leading coefficient and discard rates that lead no
coordinate. The scale has pair $(1,0)$. For real runs these are all
the requirements. For rational runs require at each rate at least
one of the following two conditions.
\begin{enumerate}[label=\textup{(\alph*)}]
\item $R(S)y^\rho=0$. We call this a free term.
\item $\rho$ is an eigenvalue of $C$ and every algebraic conjugate
$\lambda$ of $\rho$ satisfies $|\lambda|\le\rho$.
\end{enumerate}
For a run on some common grid require additionally that every leading
rate is at least one and that in case \textup{(b)} the minimal
polynomial is monic integral. Case \textup{(a)} needs no integrality
condition on the rate. In all cases normalize the positive constant
scale to one.

The distinction can be seen in $x'=y$, $y'=7x-2y$, $x\ge1$.
The positive root $-1+2\sqrt2$ has a conjugate of larger modulus.
Its nonzero recurrence term fails \textup{(b)}. A free term with
the same rate would be harmless because a polynomial operator can
enforce the equations after rational approximation.

\subsection{Necessity and the removal of smaller conjugates}\label{sec:phaseproof}
Lemma~\ref{lem:regular} gives necessity over $\R$. To handle arithmetic
runs we first protect the recurrence directions that a real
regularization could lose.

Take a rational run of~\eqref{eq:liftedeq} and pass to a tail on which
the generalized zero component of $a=a(u)$ has disappeared.
Then $W=\Span_\R\{C^j a:j\ge0\}$ is rational and $C$ is invertible
on $W$. For a common-grid run the orbit of $a$ also has a common
denominator because $\mathcal E$ is a fixed rational matrix polynomial.
After scaling the orbit into $\Z^h$, its integer span is a finitely
generated free abelian group preserved by $C$. An integer matrix
therefore represents $C|_W$ in a lattice basis. Its eigenvalues
are algebraic integers.

Let $\Pi_\lambda$ be the generalized spectral projector of $C$ at
$\lambda$, and set $W_\lambda=\Pi_\lambda W_\C$,
$a_\lambda=\Pi_\lambda a$. For each nonzero $W_\lambda$,
cyclicity gives the basis
\[
       a_\lambda,(C-\lambda I)a_\lambda,\ldots,
       (C-\lambda I)^{s_\lambda-1}a_\lambda
\]
up to the first vanishing power. Write $e_\lambda$ for the functional
that reads the first coefficient in this basis after projection.
On $W_\C$ it satisfies $e_\lambda C=\lambda e_\lambda$ and
$e_\lambda a=1$.

\paragraph{Preserving a generator of each chain.}
Use a complex copy $v^\omega$ for each distinct phase
$\omega=\lambda/|\lambda|$ on $W$, always including $v^1=y$ real.
Impose
\begin{align*}
 &y\ge0,\qquad -y\le\Re v^\omega,\Im v^\omega\le y
                   &&(\omega\ne1),\\
 &P(\omega S)v^\omega=0,\qquad
      b^\omega=\mathcal E(\omega S)v^\omega\in W_\C
                   &&(\text{all }\omega),\\
 &m_\lambda=e_\lambda b^{\lambda/|\lambda|}\in\R_{\ge0}
                   &&(W_\lambda\ne0).
\end{align*}
The bounds on the real and imaginary parts apply separately, and
$b^\omega$ abbreviates a polynomial expression in the copies.
These constraints have the solution $y_j=u_j$,
$v^\omega_j=\omega^{-j}u_j$, $m_{\lambda,j}=|\lambda|^j$.
For each additional phase use four nonnegative blocks
$y\pm\Re v^\omega,y\pm\Im v^\omega$ with each pair summing
to $2y$. Split complex equations into real and imaginary parts.
Including the scalar markers costs at most $k(1+4h)+h$ columns.
On a common tail substitute zero for every eventually zero auxiliary
coordinate, again retaining the equations. Apply Lemma~\ref{lem:regular}
and restore these coordinates as zero.
The new $y$ and all markers are strictly positive on a common tail.
Shift there and write $(r_i,d_i)$ for the leading pairs of $y$.
In the common-grid case each original retained coordinate has
divergent sum, so $r_i\ge1$.

For a nonzero eigenvalue $\lambda$ let $V_\lambda$ be the image under
$a(\cdot)$ of solutions $v_j=\lambda^j p(j)$ of $P(S)v=0$ with
degree at most $D_*$ and
\begin{equation}\label{eq:capmode}
            (|\lambda|,\deg p_i)\le_{\rm lex}(r_i,d_i)
                  \quad\text{whenever }p_i\ne0.
\end{equation}
Shifting preserves the bounds and $a(Sv)=Ca(v)$, so $V_\lambda$
is $C$-invariant. Since $(S-\lambda)^{D_*+1}v=0$, its state lies in
$\ker(C-\lambda I)^{D_*+1}\subseteq\im\Pi_\lambda$ for an eigenvalue,
and is zero off the spectrum. We claim
\begin{equation}\label{eq:keepW}
                            W_\lambda\subseteq V_\lambda .
\end{equation}
Indeed the coordinate bounds on $v^\omega$ enforce~\eqref{eq:capmode}
on every term of $\omega^j v^\omega_j$, since its bases before
remodulation were positive. The remodulated sequence solves $P(S)$
and its state at zero is $b^\omega_0$. At the matching phase
$\Pi_\lambda b^\omega_0$ lies in $V_\lambda\cap W_\lambda$
and its first chain coefficient is $m_{\lambda,0}>0$.
Successive powers of $C-\lambda I$ on this vector span $W_\lambda$
by triangularity. This proves~\eqref{eq:keepW}. In particular a
chain of length greater than one retains its generator, even if
several roots have the same modulus.

\paragraph{Removing a state at a slower positive root.}
The phase $\omega=1$ forces $a(y)\in W$. By spectral projection each $a(y^\rho)$
therefore belongs to $W_\rho$ or is zero. Discard terms leading no
coordinate. Suppose $a(y^\rho)\ne0$ and $\rho$ has a conjugate $\lambda$
with $|\lambda|>\rho$. As $C|_W$ has rational characteristic polynomial,
$\lambda$ also occurs on $W$. Project a rational basis of $W$ by $\Pi_\lambda$.
This projector lies in $\Q(\lambda)$ by splitting off the power of
$z-\lambda$ in the characteristic polynomial. For every projected vector,
\eqref{eq:keepW} supplies a lift at $\lambda$ subject to~\eqref{eq:capmode}.
Once the forbidden coefficient positions are fixed, these are linear
equations over $\Q(\lambda)$. Solvability over $\C$ implies solvability
over that field.

Transport the solutions by $\lambda\mapsto\rho$, keeping those same zero
positions. The transported projections span $W_\rho$, so a real combination
gives a lift $v$ of $a(y^\rho)$. Every nonzero coordinate of $v$ has
$r_i\ge|\lambda|>\rho$. Replacing $y^\rho$ by $y^\rho-v$ kills its state
and keeps every leading pair and coefficient. Repeat at all offending
rates. All remaining nonzero states satisfy \textup{(b)}, including
integrality for grid runs. The auxiliary phases and $W$ are used only
in this proof.

For example take $(S^2+2S-7)(u-v-z)=0$, $\alpha=-1+2\sqrt2$ and
$(u_j,v_j,z_j)=(5^j+2\alpha^j,5^j,\alpha^j)$. Deleting the entire
$\alpha$ term would erase $z$. Subtracting $(\alpha^j,0,0)$ makes
$u-v-z$ zero and leaves every leading coefficient intact.

\subsection{Rational realization and eventual signs}\label{sec:signproof}
Over $\R$ every affine test on the regular solution is itself regular
and hence eventually zero or of one strict sign. For finitely many tests
use a common tail on which all retained coordinates are positive.
For rational runs let $G_1(z),\ldots,G_s(z)$ be any finite family
of rational polynomial rows. In particular a rational affine test
on $(x_j,x_{j+1})$ is such a row on~\eqref{eq:liftedeq}, using
$\tau$ for the constant. We construct a rational solution for which
each $G_i(S)u$ has constant sign on a tail, allowing zero as a sign.
Include the retained coordinate rows in the family. Treat every term
of zero recurrence state as free and all remaining terms by \textup{(b)}.

\paragraph{Terms with nonzero recurrence state.}
Fix one term $y^\rho_j=\rho^j p(j)$ of type \textup{(b)}.
For each row $G$ let $q_G$ satisfy
\[
          (G(S)y^\rho)_j=\rho^j q_G(j),\qquad
          q_G(t)=\sum_\nu G_\nu\rho^\nu p(t+\nu).
\]
In the equations for $p$ impose the coefficient identities
$P(S)y^\rho=0$ and preserve every zero coefficient of every $q_G$.
These are homogeneous linear conditions over $K=\Q(\rho)$.
Choose a basis over $K$ of their solution space. In its real span
at the given embedding lies $p$. We can choose a polynomial
$\widetilde p$ in that basis with coefficients in $K$ arbitrarily
close to $p$ at the given embedding and simultaneously as small as
desired at all other embeddings. Indeed the image of $K$ is dense
in the product of its real and complex coordinates, taking one from
each complex conjugate pair. In a power basis this follows from the
invertible real form of the Vandermonde matrix applied to dense
rational coefficient vectors. Apply this observation to each basis
coefficient.

Replace the term by the coordinatewise field trace
\begin{equation}\label{eq:tracechoice}
     u^\rho_j=\Tr_{K/\Q}(\rho^j\widetilde p(j))
        =\sum_{\iota:K\hookrightarrow\C}
                    \iota(\rho)^j\iota(\widetilde p)(j).
\end{equation}
It solves the rational equations. If $q_G=0$, its response vanishes
identically. Otherwise let $d=\deg q_G$ and $a$ be its leading
coefficient. No conjugate term can have degree above $d$ in this
response, by the imposed zero equations. All bases have modulus at
most $\rho$. Make the error at the identity embedding and the sum
of the absolute leading coefficients at other embeddings together
less than $|a|/2$. Then $G(S)u^\rho$ has the sign of $a$ on a tail,
with magnitude bounded below by a positive multiple of $\rho^j j^d$
and above by another such multiple. Finitely many rows can be treated
simultaneously. This argument includes ties in modulus. For a
common-grid certificate, $\rho$ is an algebraic integer, so after
clearing the fixed denominators of $\widetilde p$ in a power basis,
all these trace values are integers.

For example, the two conjugates of $\sqrt2$ have equal modulus.
The trace of $(\sqrt2)^j$ vanishes at every odd index. Weighting by
$1+\sqrt2/2$ gives
\[
 \Tr_{\Q(\sqrt2)/\Q}\big((1+\sqrt2/2)(\sqrt2)^j\big)
             =2^{1+\lfloor j/2\rfloor},
\]
which is positive at every index and satisfies the same recurrence
$x_{j+2}=2x_j$.

\paragraph{Free terms and tests that vanish.}
Let $f$ be the sum of the free terms of the original realization.
Then $F(S)f=f$. First add $f$ unchanged to the trace terms.
If a row has nonzero response on $y$, its largest responding rate
still determines its eventual sign by the preceding bounds.
Distinct original rates cannot cancel at their leading pair. A row
with zero response vanishes separately on every term.

For a rational run choose a rational $0<\epsilon<1$ below all
original rates, avoiding the finitely many common zeros of each
nonzero polynomial row $G F$. Choose $v\in\Q^k$ such that
$G(\epsilon)F(\epsilon)v\ne0$ simultaneously for these rows.
This excludes only finitely many proper hyperplanes. Choose rational
vectors $b_j$ with
\[
          \norm{b_j-f_j-\epsilon^j v}_\infty\le\epsilon^{2j}
\]
and replace $f$ by $F(S)b$. The change in each response is
\[
            \epsilon^j G(\epsilon)F(\epsilon)v+O(\epsilon^{2j}).
\]
It is smaller than every nonzero leading response. When the original
response is zero, this new term fixes its sign if $GF\ne0$. If
$GF=0$, the response remains identically zero. Applying $F(S)$ does not affect the scale. The trace part gives
a positive rational constant scale. Divide by this constant, which
preserves every sign because constants in affine tests were encoded
using $\tau$. All retained coordinates are eventually positive and
every test has an eventual sign. Take one common tail, restore deleted
zero slacks, and recover $x=x^+-x^-$.

For the common-grid problem only positivity of the retained coordinates
is needed. Their leading rates are at least one, so their positive
margins on a tail have a common positive lower bound. Round $f_j$
on one sufficiently fine rational grid and apply $F(S)$. The error
is uniformly small because $F$ has finitely many fixed coefficients.
The output and all trace terms have a joint denominator. This proves
sufficiency in the third case. If the scale was left unnormalized,
it is now a positive rational constant, so division by it preserves
the respective arithmetic conclusion.

\subsection{Polynomial bit sizes}\label{sec:shortcert}
It remains to show that a short certificate exists whenever the
test succeeds. The approximations in~\eqref{eq:tracechoice} and the
rounded trajectory are used only for soundness. They need not be
written by the verifier.

Fix the retained coordinates, their ordered groups of equal leading
rates, their degrees, the position of rate one and the choice of
\textup{(a)} or \textup{(b)} where required. At a single rate
$\rho$ expand the polynomial equations in the time index.
Set entries above the designated degrees to zero in its own group,
and all entries in coordinates led by smaller rates to zero.
Require each designated leading coefficient to be at least one.
Independent positive rescaling of rate terms permits this normalization.
In case \textup{(a)} impose $R(S)y^\rho=0$. These are separate
linear systems of polynomial size with entries in $\Q[\rho]$ of
polynomial degree and coefficient bit length. The scale constraint
is simply the leading pair $(1,0)$, followed by a final rescaling.

In case \textup{(b)} choose a positive root of the characteristic
polynomial of $C$, factor over $\Q$ and check the modulus condition
on the roots of its irreducible factor. Test integrality of the monic
factor when requested. Factoring and root isolation are polynomial
time~\cite{lll,bpr}. A comparison of a complex modulus with a real
root uses a fixed number of algebraic parameters. The square of the
modulus is the product of the root and its complex conjugate.

For the other rates, split signs and add slacks. Feasibility in one
parameter is constant on open intervals cut out by the roots of
nonzero minors of the coefficient and augmented matrices. Indeed
ranks, consistency and signs of basic solutions are fixed there.
Include zero, one and all fixed rates in the cut set for all blocks.
Each minor has polynomial degree and bit length by determinant
expansion. There may be exponentially many cuts, but the distance
between any two distinct ones is at least $2^{-\poly(L)}$ by root
separation applied to a pair of defining polynomials. Keep rates at
cuts and choose the required number of ordered dyadic points of
polynomial bit length in each intervening interval. Above all cuts
use integers above the root bound.

At each chosen rate take a basic solution in its own number field.
Ratios of minors, reduction in the power basis and inversion by the
rational multiplication matrix give polynomial bit lengths. The
verifier guesses each rate by an irreducible polynomial and an
isolating interval, and each coefficient by its power-basis
coordinates. It checks order, linear identities, signs and the
applicable mode conditions independently. Neither a joint splitting
field nor a list of all cuts is needed. This completes the
$\NP$ upper bounds and the proof of Theorem~\ref{thm:infrun}.

\clearpage
\section{A three-clock construction}\label{sec:three}
We give a second implementation of the reduction from halting.
Its intermediate reachability problem has a fixed numerical
dimension and linear part. This construction uses neither the
four-clock schedule nor the trials of Section~\ref{sec:trials}.

\begin{theorem}\label{thm:three}
Consider a finite control graph with numerical states in $\Z^{13}$,
common updates $X'=(I+N)X+d_e$ and ten common coordinate
nonnegativity constraints at both endpoints. There are fixed
$N$ and fixed guards with $N^2=0$, $\rank N=3$, for which mutual
reachability of $(P,0)$ and $(Q,0)$ is undecidable. Both have
self-loops and there is an edge from $(Q,0)$ to $(P,0)$. The offsets
have entries in $\{-2,-1,0,1\}$.

Consequently integer termination for a single polyhedron with
arbitrary starts is undecidable even for matrix entries of absolute
value at most three and right-hand sides of absolute value at most
one. We may retain at most two integer successors per source.
Here the dimension may grow with the machine.
\end{theorem}

\begin{proof}
Use the same normalized two-counter machine as in
Section~\ref{sec:direct-integer}. Three clocks $(x_i,v_i)$ follow
the update in~\eqref{eq:integer-clock}, now with the sole position guard
$x_i\ge0$. The velocities are signed. The other nonnegative
coordinates are three quotas $y_i$ and two counter pairs $c_j,r_j$.
These thirteen coordinates constitute $X$. Only the three position
rows of $N$ are nonzero, with a 2 in the corresponding velocity
column.

\paragraph{The schedule.}
Start a machine instruction at capacity $n\ge6$ with clocks and
quotas
\begin{equation}\label{eq:three-start}
 \bigl((x_i,v_i)\bigr)_{i=0}^2=\bigl(H(n,n),H(n-2,0),(0,0)\bigr),
 \qquad (y_0,y_1,y_2)=(n,0,0).
\end{equation}
Use three slots in order. Each has four fixed active steps, any
number of active repetitions, one compulsory active exit step and
two spacer steps. Let $u$ count from zero in the slot, including
spacers. In the table $[d\mid a,b]$ means $a$ for $u<d$ and $b$
thereafter. The symbol $*$ denotes one on active steps and zero
on spacers.
\[
\begin{array}{c@{\qquad}ccc}
\toprule
\text{slot}&a_0&a_1&a_2\\
\midrule
0& * &[2\mid 1,-2]&[4\mid 0,1]\\
1&[2\mid 0,1]& * &[2\mid 1,-2]\\
2&[1\mid 1,-2]&[3\mid 0,1]& *\\
\bottomrule
\end{array}
\]
Only the first four steps need separate control for these thresholds.
On an active step of slot $i$, decrement $y_i$ and increment
$y_{(i+1)\bmod 3}$. On the first spacer of slot 2 increment $y_0$
once more. All other quota changes are zero.

On an infinite continuation, the argument of~\eqref{eq:deficit}
forces exactly $n$ active steps of slot 0. Its first spacer has
zero acceleration for clock 0. Clock 1 has just completed two
positive and $n$ negative steps, giving $H(n,n)$ and quota $n$.
This forces slot 1. Clock 2 has had $n-2$ positive steps in slot 0,
then two positive and $n$ negative steps in slot 1. Its quota is
$n$, so slot 2 is also forced. Meanwhile clock 0, from rest, takes
$n$ positive steps in slot 1, one more in slot 2 and then $n+1$
negative steps. Clock 1 has $n-1$ positive steps in slot 2.
This gives~\eqref{eq:three-start} at capacity $n+1$. Nonnegativity
throughout follows from the formula for $H$ and the discharge from
$H(n,n)$.

\paragraph{The instructions and endpoints.}
Give $P,Q$ waiting loops and $Q\to P$ zero offsets. On the only
other departure from $P$, prepare~\eqref{eq:three-start} at $n=6$
in twelve steps. Give clock 0 six positive then six negative steps.
Clock 1 takes positive steps only on the last four. All other
accelerations are zero. Add one to $y_0,r_0,r_1$ on each of the
last six steps.

One instruction uses all three slots. At entry $c_j+r_j=n$.
For an increment or a nonzero decrement change the pair oppositely
on the first active step of slot 0. The counter is at most $n-6$
at entry, so an increment has room. To claim zero, decrement the
complement on every active step of slot 0 and increment it on
every active step of slot 1. The forced lengths validate the claim.
On the second spacer of slot 2 increment both complements. Choose
the branch on the first edge and keep its interior private.
The final edge reaches the next instruction directly.

Only the final label can start a finishing sequence of three slots.
Set $a_0$ to zero in slots 1 and 2 and $a_1$ to zero in slot 2.
Omit all replenishment of $y_0$, drain both complements on the active
steps of slot 2, and omit the final complement bonuses. The deleted
accelerations only prepared a later instruction. This reaches
$(Q,0)$, since clearing has already set both counters to zero.

A true halting run therefore gives mutual reachability. Conversely,
on any path from $(P,0)$ to $(Q,0)$ one may append the latter
loop forever. The forced-length argument successively applies up
to the first visit to $Q$ and proves halting. This establishes the
first assertion. The endpoint cannot be replaced by the control
label alone.

\paragraph{A single polyhedron with small entries.}
Use all of~\eqref{eq:edgecode} with $Y=X$ for the base graph. Require nonnegativity of the ten indicated
coordinates and two extra budgets at both ends, and impose at
\emph{both} ends the nonnegativity and unit sum of the selectors.
We use deterministic budget changes. Let $S(X)$ be the sum of the
ten nonnegative base coordinates, excluding velocities. Let $e_j$
be the waiting loop at $P_j$. For $j=1,2$ impose
\begin{equation}\label{eq:three-budget}
 U'_j-U_j+3S(X)+3S(X')=-1+3s_{e_j}.
\end{equation}
Unless $e_j$ is taken with $S(X)=S(X')=0$, this budget drops by at
least one. On that loop $x_i=x'_i=0$ forces $v_i=0$ by
$x'_i=x_i+2v_i$. Thus an infinite path forces both exact visits
infinitely often. Conversely the two exact waits gain $(2,-1)$ and
$(-1,2)$. Take a halting path and its return without waits.
Let $C$ be the sum of $1+3S(X)+3S(X')$ over those edges. Each
budget loses $C$. Inserting $C$ waits at each endpoint restores both
budgets exactly. Large initial budgets cover every prefix, so the
path closes to an integer cycle.

Keep the equations in the displayed form, with separate source and
target columns. Splitting them into inequalities gives the claimed
coefficient bounds. Given the full source state $(X,U,s)$, $X'$ is fixed and
then~\eqref{eq:three-budget} fixes both budgets. Only the outgoing
selector at the destination remains to be chosen. Each of the
instruction and repetition choices is binary and they occur at
distinct vertices.
\end{proof}

\clearpage
\begingroup
\titlespacing*{\paragraph}{0pt}{1.65ex plus .45ex minus .15ex}{.7em}
\setlength{\parskip}{.10em}
\section{Periodic affine updates in polynomial space}\label{sec:periodic-guards}
We prove Proposition~\ref{prop:br-periodic} for \eqref{eq:br-periodic}.
The left side $G_j$ of each guard is tested at every time. Only the
offsets and the right sides depend on the phase. In this appendix
$n$ is the dimension of $T$, and \emph{short} has the meaning of
Section~\ref{sec:br-labels}.

\subsection{Separating the growing terms}\label{sec:br-spec}
\paragraph{Rational primary components.}
Write $\Q^n=\mathcal A\oplus\mathcal F$ for the rational primary
decomposition grouped as follows. The space $\mathcal A$ contains
the generalized eigenspaces for zero and the roots of unity.
All remaining primary blocks form $\mathcal F$. Denote the
projections by $P_{\mathcal A},P_{\mathcal F}$ and the projection
for a particular irreducible factor $f$ by $P_f$. We use the
same symbols after scalar extension. For each $f$ in $\mathcal F$,
\[
                  r_f=\max_{f(\lambda)=0}|\lambda|>1 .
\]
Indeed, the roots are algebraic integers. If every conjugate of
a nonzero root had modulus at most one, the minimal polynomials
of all its positive powers would have bounded degree and bounded
integer coefficients. Two powers would coincide.

By Jordan form and bounded forcing, $P_{\mathcal A}z_t$ grows at most
polynomially in $t$.
On $\mathcal F$ there is a unique rational $s$-periodic particular
solution $u_t$ of the projected update, since $T^s-I$ is invertible
there. Thus
\begin{equation}\label{eq:br-particular}
 P_{\mathcal F}z_t=u_t+T^t v,\qquad
 v=P_{\mathcal F}z_0-u_0\in\mathcal F .
\end{equation}
We use the rationality of $v$ without computing $u_0$.
For example, if $T=2$ and only the last offset is nonzero,
equal to one, then
$u_0=-1/(2^s-1)$, whose denominator has $s$ bits.

\paragraph{The leading term of a row.}
Let $P_\lambda$ be the complex generalized eigenprojection.
For each guard row $G_j$ write
\begin{equation}\label{eq:br-exp}
 G_j T^t v =
 \sum_{\lambda\in\mathrm{Spec}(T|_{\mathcal F})}
 \sum_{k=0}^{n-1}\binom tk \lambda^{t-k}
           G_j(T-\lambda I)^kP_\lambda v .
\end{equation}
Order the pairs $(|\lambda|,k)$ lexicographically.
Let $\sigma_j$ be the largest pair with a nonzero coefficient,
or $\bot$ if all vanish. We place $\bot$ below every pair.
For fixed $k$, Galois conjugation sends each coefficient to the
corresponding coefficient of the conjugate root, since $T,G_j,v$
are rational. Thus a nonempty leading pair has modulus strictly
greater than one, even if a factor has roots of different moduli.

\begin{lemma}\label{lem:br-positive}
If the guards hold eventually and $\sigma_j=(r,k)\ne\bot$,
then $r$ itself is a positive real eigenvalue and
$G_j(T-rI)^kP_r v>0$.
\end{lemma}
\begin{proof}
Divide the slack by $r^t\binom tk$ for $t\ge k$. The lower terms,
the periodic particular solution and threshold, and the component
in $\mathcal A$ contribute $o(1)$. The leading sum
\[
 D(t)=\sum_{|\lambda|=r}(\lambda/r)^t\lambda^{-k}
                      G_j(T-\lambda I)^kP_\lambda v
\]
is real and bounded, and its negative part tends to zero. The
Ces\`aro mean of $|D|^2$ is the sum of the squared moduli of its
coefficients, since distinct frequencies are orthogonal in this
mean. It is strictly positive. From
$D^2\le\|D\|_\infty(D+2\max\{-D,0\})$ the mean of $D$ is positive.
Only the frequency one contributes to that mean.
\end{proof}

\paragraph{Eliminating forbidden terms.}
For each row guess $\sigma_j=\bot$ or $(r,k)$ with $r>1$ a
positive eigenvalue and $0\le k<n$. Write $Z$ for the rows assigned $\bot$ and $E$ for the other
rows. Form the rational subspace
\begin{equation}\label{eq:br-V}
 V=\{w\in\mathcal F:
 G_jT^a f(T)^k P_f w=0
 \text{ whenever } (r_f,k)>\sigma_j,\ 0\le a,k<n\},
\end{equation}
where the conditions range over all rows and all irreducible
factors in $\mathcal F$. This space is $T$-invariant by
Cayley--Hamilton. Two properties of \eqref{eq:br-V} are essential.

\begin{enumerate}[label=\textup{(\roman*)}]
\item For the actual leading pairs of a run, $v\in V$.
If $(r_f,k)>\sigma_j$, every coefficient of order $\ell\ge k$
vanishes at a root of maximum modulus of $f$. Conjugation gives
the same vanishing at every root of $f$. On each root space,
$T^a f(T)^k$ is a combination of powers of $T-\lambda I$ of
orders at least $k$. This proves the required equalities.
\item Every $w\in V$ has no term above $\sigma_j$ in row $j$.
Indeed write $f(X)=(X-\lambda)b_\lambda(X)$. On the generalized
$\lambda$-space, $b_\lambda(T)$ is invertible with a polynomial
inverse. The root projection is also a polynomial in $T$ over
$\C$. Consequently
\[
        (T-\lambda I)^kP_\lambda=q(T) f(T)^k P_f
\]
for a complex polynomial $q$ of degree less than $n$, reducing
modulo the characteristic polynomial. Equation~\eqref{eq:br-V}
annihilates this term whenever $(r_f,k)>\sigma_j$.
In particular $G_j T^t V=0$ for $j\in Z$ and all $t\ge0$.
\end{enumerate}

For each distinct guessed $r$ test feasibility of
\begin{equation}\label{eq:br-real}
 w_r\in V_{\R}\cap\ker(T-rI)^n,\qquad
 G_j(T-rI)^k w_r\ge1\quad\text{for every }j\text{ with }\sigma_j=(r,k).
\end{equation}
These systems are necessary for the true pairs. Invariance puts
$P_rv$ in $V_\R$ and Lemma~\ref{lem:br-positive} allows one
positive rescaling for all rows using this $r$.

\begin{lemma}[An integer shift]\label{lem:br-shift}
Suppose \eqref{eq:br-real} is feasible for each guessed root.
It suffices to find an integer $z_0$ with
$P_{\mathcal F}z_0-u_0\in V$ such that the rows in $Z$ hold eventually.
\end{lemma}
\begin{proof}
If $E$ is empty there is nothing to prove. Put $w_*=\sum_r w_r$.
For each positive integer $L$ take $b_L\in V\cap\Z^n$ such that
$\|b_L-Lw_*\|\le C$ for one constant $C$. Round the coordinates
in a fixed lattice basis, which exists since $V$ is rational.
Replace $z_0$ by $z_0+b_L$. All rows of $Z$ are unchanged at
every time. For $j\in E$ with $\sigma_j=(r,k)$ put
\[
 C_j=(\|v\|+C)\sum_{|\lambda|=r}r^{-k}
                       \|G_j(T-\lambda I)^k P_\lambda\|.
\]
No higher term can occur by \eqref{eq:br-V}. At the leading pair,
$w_*$ contributes only the positive real frequency. For fixed $L$
the lower limit of the new slack divided by $r^t\binom tk$ is
at least $Lr^{-k}-C_j$. The error bound is independent of $L$.
Choose one integer $L$ larger than every $r^kC_j$, then take a
sufficiently late common time. All guards hold from then on.
\end{proof}

\subsection{A polynomial-space test for the remaining rows}\label{sec:br-space}
\begin{lemma}[Size of periodic solutions]\label{lem:br-height}
Let $D$ be a rational matrix with no root of unity as an eigenvalue.
Suppose $y_{i+1}=Dy_i+e_i$ has an $s$-periodic solution. Then
$\log_2(2+\max_i\|y_i\|)$ is bounded by an effective polynomial in
\[
 \operatorname{bits}(D)+\lceil\log_2(1+s)\rceil+
             \left\lceil\log_2(2+\max_i\|e_i\|)\right\rceil .
\]
Here $\operatorname{bits}(D)$ counts the whole matrix.
\end{lemma}
\begin{proof}
Triangularize $D$ by a complex unitary change of coordinates.
Work upwards from the last coordinate. In a scalar row
$a_{i+1}=\lambda a_i+c_i$, the term $c_i$ includes already bounded
coordinates. Periodicity gives
\[
 \max_i|a_i|\le
 \begin{cases}
 \max_i|c_i|\,/\,\big||\lambda|-1\big|,&|\lambda|\ne1,\\[2pt]
 s\max_i|c_i|\,/\,|\lambda^s-1|,&|\lambda|=1 .
 \end{cases}
\]
The first bound follows by taking maxima in the forward or backward
equation. For the second, iterate a full period from each index.

If $|\lambda|\ne1$, then $|\lambda|^2-1$ is a nonzero root of
$\det((1+X)I-D\otimes D)$. Clear denominators, remove all powers
of $X$ and use the reciprocal root bound. The coefficients have
polynomial bit length by the determinant bound. Dividing the
resulting lower bound by $1+|\lambda|$ suffices.

For $|\lambda|=1$ and $s\ge2$, the Baker--W\"ustholz estimate
in~\cite[Corollary~6]{br-ow}, with $\zeta=1$, gives
\[
       |\lambda^s-1|>s^{-(\operatorname{bits}(\lambda)+
                                      \operatorname{bits}(1))^{c_0}}
\]
for an absolute effective constant $c_0$. Here algebraic numbers
are encoded by a minimal polynomial and isolating data. Their
lengths are polynomial in $\operatorname{bits}(D)$ by factor
and root separation bounds~\cite{bpr,lll}. For $s=1$ use
$(I-D)^{-1}$ directly. Hence both scalar multipliers are at
most $2^{\poly(b)}$, where $b$ is the quantity in the statement.
In each row $\max_i |c_i|$ is bounded by $\max_i\|e_i\|$ plus
the dimension times $\|D\|$ times the largest bound already
obtained. Iterating through at most $b$ rows gives
$\max_i\|y_i\|\le2^{\poly(b)}$. This only bounds the norm.
\end{proof}

\begin{proof}[Proof of Proposition~\ref{prop:br-periodic}]
Fix guesses and $V$ as above. Choose a short full-row-rank integral
matrix $R$ with $\ker R=\mathcal A\oplus V$, and a short rational
right inverse $S$ with $RS=I$. Rational elimination and clearing
denominators row by row suffice. Put $D=RTS$. Invariance of
$\ker R$ gives $RT=DR$, and $D$ has no root of unity in its
spectrum. For a proposed $z_0$, define
\[
             y_0=Rz_0,\qquad y_{i+1}=Dy_i+Rd_i .
\]
Uniqueness of the periodic solution $Ru_i$ gives the equivalence
\begin{equation}\label{eq:br-close}
         y_s=y_0 \quad\Longleftrightarrow\quad
                           P_{\mathcal F}z_0-u_0\in V .
\end{equation}
Indeed $D^s-I$ is invertible and $Rz_0=Ru_0$ is equivalent
to $v\in V$ since $v\in\mathcal F$. With a zero-dimensional
quotient this test is vacuous.
For an integral candidate satisfying \eqref{eq:br-close},
$y_i=Rz_i$ is integral at every step. Lemma~\ref{lem:br-height}
therefore bounds its \emph{encoding length}. Guess a short
integer $y_0$ and check one period, rejecting immediately if
a value is nonintegral, exceeds the bound or fails closure.
Recover later phases by replay from the saved $y_0$.

\paragraph{The polynomial part.}
For $j\in Z$ put $L_j=G_jP_{\mathcal F}S$.
Since $G_jP_{\mathcal F}$ vanishes on $\ker R$,
$G_jP_{\mathcal F}=L_jR$. The remaining test is
\begin{equation}\label{eq:br-residual}
 Rz_0=y_0,\qquad
 G_jP_{\mathcal A}z_t+L_j y_{t\bmod s}\ge (g_{t\bmod s})_j
                  \quad\text{eventually for each }j\in Z .
\end{equation}
Let $p=\mathrm{lcm}(1,\ldots,2n^2)$ and $q=sp$.
A root of unity of order $m$ has degree $\varphi(m)\le n$,
and $\varphi(m)^2\ge m/2$ by the prime power formula.
Thus all these orders divide $p$, whose binary length is
polynomial. On $\mathcal A$ the affine map of $q$ steps, augmented
by one constant coordinate, has only zero and one as eigenvalues.
For each phase $0\le i<q$ the slack at $t=i+qk$ is a polynomial in
$k$ of degree at most $n$ once $k\ge n+1$. The nilpotent part has
then disappeared. Obtain its coefficients in the shifted binomial
basis by forward differences at $k=n+1,\ldots,2n+1$. The test is
that all coefficients vanish or the highest nonzero one is positive.
There are finitely many phases, so all successful tests have a common
eventual starting time.

These coefficients are short affine forms in $z_0$. To see this,
clear $P_{\mathcal A}$ with one positive integer $a$ and iterate
only $aP_{\mathcal A}z_t$, using
\[
     aP_{\mathcal A}z_{t+1}
       =T(aP_{\mathcal A}z_t)+aP_{\mathcal A}d_{t\bmod s}.
\]
For $h>0$ we have $T^hP_{\mathcal A}=(TP_{\mathcal A})^h$.
The left side has fixed denominator dividing $a$. On the right
the eigenvalues have modulus at most one. In a unitary triangular
form, an index chain in the power expansion has at most $n-1$
strict increases. This bounds the norm by
$(1+h)^{O(n)}(1+\|TP_{\mathcal A}\|)^{O(n)}$.
Summing the forced contributions costs at most another factor $h$.
All indices used above have polynomial bit length. This proves the
size claim without constructing the generally much larger $T^h$.
In particular, one can compute the needed slacks by advancing the
scaled projection and the quotient in parallel. The phase data are
recomputed on demand.

\paragraph{One candidate for all phases.}
If \eqref{eq:br-residual} is feasible, fix, for one solution, the
successful sign alternative for each row and phase. Clear denominators
in each affine form separately. A positive integer form must be at
least one. Together with $Rz_0=y_0$, this gives a finite family of
short linear constraints. Lemma~\ref{lem:br-small} gives a short
integer solution common to all phases. The machine guesses this
one $z_0$ before looping through the tests. The sign alternatives
need never be stored. The bound concerns the candidate before
Lemma~\ref{lem:br-shift} is applied.

\paragraph{Exact spectral computations.}
Factor the characteristic polynomial over $\Q$, identify the
cyclotomic factors using the order bound above and compute the
projections by elimination on the primary kernels~\cite{lll,bpr}. The powers in \eqref{eq:br-V} have polynomial
degree and short entries. For a companion matrix $C_f$ of $f$,
$r_f^2$ is the largest positive real eigenvalue of $C_f\otimes C_f$,
as a conjugate pair attains it. Thus the comparisons use only
univariate real algebraic numbers. Each system \eqref{eq:br-real}
uses a single real field $\Q(r)$. If feasible, intersect it with
a closed orthant containing a solution. A vertex of the resulting
pointed polyhedron is a short witness in that field. Indeed Cramer's
rule gives quotients of determinants of polynomial degree and
coefficient bit length in $r$. Reduction modulo the monic minimal
polynomial preserves polynomial bit length. Root isolation gives
exact sign tests. The different roots are checked separately.

The saved guesses, phase counters, projected iterates and finite
differences all take polynomial space. Lemma~\ref{lem:br-positive}
and \eqref{eq:br-close} prove necessity. Conversely,
\eqref{eq:br-residual} and Lemma~\ref{lem:br-shift} give all the
guards eventually. Neither the shift nor the discarded prefix
is needed by the machine. Nondeterministic polynomial space equals
$\PSPACE$~\cite{br-savitch}.
\end{proof}

\endgroup
\end{document}